\documentclass[a4paper,11pt]{article}
\pdfoutput=1
\usepackage{subcaption}
\usepackage{jcappub}
\usepackage[dvipsnames]{xcolor}
\usepackage{amsmath, soul}
\usepackage{booktabs}
\usepackage{cleveref}
\usepackage[normalem]{ulem}
\usepackage{makecell}
\usepackage{multirow}

\definecolor{blue-violet}{rgb}{0.54, 0.17, 0.89}

\title{Disentangling Active and Sterile Neutrinos in Cosmology}

\author[a,b,c]{Hanyu Cheng}
\author[d,e]{\!, Pietro Ghedini}
\author[d]{\!, Olga Mena}
\author[c]{\!, \newline Eleonora Di Valentino}
\author[f,g]{\!, Luca Visinelli}

\affiliation[a]{Tsung-Dao Lee Institute \& School of Physics and Astronomy, Shanghai Jiao Tong University, Shanghai 201210, China}
\affiliation[b]{Key Laboratory for Particle Astrophysics and Cosmology (MOE) \& Shanghai Key Laboratory for Particle Physics and Cosmology,\\
Shanghai Jiao Tong University, Shanghai 200240, China}
\affiliation[c]{School of Mathematical and Physical Sciences, University of Sheffield, Hounsfield Road, Sheffield S3 7RH, United Kingdom}
\affiliation[d]{Instituto de F\'isica Corpuscular (IFIC), CSIC-Universitat de Val\`encia, Spain}
\affiliation[e]{Departament de F\'isica Te\`orica, UV, Spain}
\affiliation[f]{Dipartimento di Fisica ``E.R.\ Caianiello'', Universit\`a degli Studi di Salerno,\\ Via Giovanni Paolo II, 132 - 84084 Fisciano (SA), Italy}

\affiliation[g]{Istituto Nazionale di Fisica Nucleare - Gruppo Collegato di Salerno - Sezione di Napoli,\\ Via Giovanni Paolo II, 132 - 84084 Fisciano (SA), Italy}

\emailAdd{chenghanyu@sjtu.edu.cn}
\emailAdd{pietro.ghedini@ific.uv.es}
\emailAdd{omena@ific.uv.es}
\emailAdd{e.divalentino@sheffield.ac.uk}
\emailAdd{lvisinelli@unisa.it}

\abstract{Recent cosmic microwave background (CMB) measurements favor values of the effective number of relativistic species, $N_{\rm eff}$, somewhat below the Standard Model prediction of $3.044$. Cosmological analyses of sterile neutrinos usually assume that active neutrinos retain their standard relic abundance, thereby imposing $N_{\rm eff}\geq3.044$. However, since $N_{\rm eff}$ measures an energy density, a reduced active neutrino abundance could accommodate additional relativistic species even for $N_{\rm eff}<3.044$. To our knowledge, this is the first systematic cosmological analysis allowing the abundances of active neutrinos and a massive sterile neutrino to vary independently, $N_{\rm eff}=N_{\rm eff}^{\rm active}+\Delta N_{\rm eff}$, for both thermal and Dodelson--Widrow-like distributions. We explore different assumptions about the active neutrino masses and their ordering. Using CMB, DESI DR2 and Pantheon+ measurements, with and without the SH0ES calibration, we find that constraints on the sterile abundance depend strongly on the assumptions made about the active sector. Nevertheless, the effective sterile neutrino mass remains tightly constrained, with 95\% CL upper bounds ranging from $0.039$ to $0.076\,\mathrm{eV}$ when combining CMB and DESI data. Our results demonstrate that a sizable sterile neutrino population can be accommodated even for $N_{\rm eff}<3.044$.}

\begin{document}
\maketitle
\flushbottom

%++++++++++++++++++++++++++++++++
\section{Introduction}
\label{sec:Introduction}

Neutrinos provide a direct connection between particle physics and cosmology, leaving observable signatures throughout the evolution of the Universe. While relativistic, they contribute to the radiation density and affect the cosmic microwave background (CMB) through their influence on the expansion rate and the evolution of gravitational potentials. Once non-relativistic, they contribute to the matter density, while their large velocity dispersion suppresses the growth of structure below their free-streaming scale. These effects make cosmological observations powerful probes of neutrino masses, relic abundances and additional light species~\cite{Lesgourgues:2006nd,Wong:2011ip,Archidiacono:2013fha,Lesgourgues:2014zoa,Lattanzi:2017ubx,DiValentino:2024xsv}. A substantial body of work has investigated constraints on neutrino masses, their ordering and 
relic abundances, including their dependence on the datasets, cosmological assumptions, redshift and scale~\cite{Giusarma:2014zza,Gerbino:2016ehw,Vagnozzi:2017ovm,Archidiacono:2020dvx,Lattanzi:2020iik,DiValentino:2021hoh,DiValentino:2021imh,Jimenez:2022dkn,Tanseri:2022zfe,diValentino:2022njd,DiValentino:2023fei,Safi:2024bta,Jiang:2024viw,RoyChoudhury:2024wri,Reboucas:2024smm,Loverde:2024nfi,Wang:2025ker,Ladeira:2026jne,Montandon:2026vuc}.

The relativistic energy density beyond photons is conventionally expressed in terms of the effective number of relativistic species, $N_{\rm eff}$. After electron--positron annihilation, and while the species contributing to $N_{\rm eff}$ remain relativistic, the total radiation density can be written as
\begin{equation}
    \rho_{\rm rad} = \rho_\gamma\left[1+\frac{7}{8}\left(\frac{4}{11}\right)^{4/3}N_{\rm eff}\right]\,.
\label{eq:rho_rad}
\end{equation}
In the standard thermal history, the three active neutrinos decouple from the electromagnetic plasma at temperatures of a few MeV. Their incomplete decoupling during electron--positron annihilation, together with flavor oscillations and finite-temperature quantum-electrodynamic corrections, leads to the reference prediction $N_\mathrm{eff}^\mathrm{SM}=3.044$~\cite{Akita:2020szl,Bennett:2020zkv,Cielo:2023bqp,Froustey:2020mcq,Escudero:2025kej,Bennett:2019ewm,Drewes:2024wbw,Binder:2024vmy}. Departures from this value can therefore probe additional relativistic species or modifications to the thermal history of the known particles. However, $N_{\rm eff}$ measures an energy density rather than a pure number of neutrino species: its interpretation depends on the temperatures and phase-space distributions of the particles contributing to it~\cite{Archidiacono:2013fha,Lesgourgues:2014zoa}. In light of recent CMB measurements favoring values of $N_{\rm eff}$ slightly below the Standard Model (SM) prediction~\cite{Planck:2018vyg, AtacamaCosmologyTelescope:2025nti, SPT-3G:2025bzu}, it is particularly interesting to investigate whether a reduced abundance of active neutrinos could accommodate additional relativistic species, even for $N_{\rm eff}<3.044$.

Among possible extensions of the neutrino sector, light sterile neutrinos have received considerable attention, with their cosmological implications explored across a wide range of masses, production mechanisms and cosmological models~\cite{Hannestad:2003ye, Acero:2008rh,Giusarma:2011ex, Hamann:2011ge, Giusarma:2014zza, Hagstotz:2020ukm,DiValentino:2021rjj,Dasgupta:2021ies,Archidiacono:2022ich,Pan:2023frx,Ladeira:2026pck,Silva:2026ine,Kashyap:2026zsn}. These states do not participate directly in SM weak interactions but may be produced through mixing with active neutrinos or through interactions in an extended particle sector. Their cosmological signatures depend on both their physical mass and their production history. A sterile species with a fully populated thermal distribution at the standard neutrino temperature contributes approximately one additional unit to $N_{\rm eff}$ and, once non-relativistic, adds to the hot dark matter density. This realization is strongly constrained by CMB and large-scale-structure observations~\cite{Planck:2018vyg,Hagstotz:2020ukm}. However, a reduced abundance can substantially weaken the cosmological impact of a given physical mass, making it necessary to distinguish constraints on fully thermalized sterile neutrinos from those on more general populations~\cite{Acero:2008rh,Archidiacono:2022ich,Ladeira:2026pck}.

Two widely used descriptions are a thermal relic with a temperature different from that of the standard neutrino background and a Dodelson--Widrow (DW)-like distribution with a suppressed occupation factor~\cite{Dodelson:1993je,Acero:2008rh,Planck:2018vyg}. In the former, the relativistic energy density and number density scale with the fourth and third powers of the temperature, respectively. In the latter, both are proportional to the normalization of the distribution. Consequently, the relation between the physical sterile neutrino mass and the effective mass controlling its late-time density differs between the two descriptions. Recent comparisons have shown that partially populated sterile species remain compatible with cosmological observations even when the fully thermalized limit is strongly disfavored~\cite{Ladeira:2026pck}. Complementary information from the first data release (DR1) of the Dark Energy Spectroscopic Instrument (DESI) Lyman-$\alpha$ forest further constrains the effective mass of thermal sterile relics, illustrating the sensitivity of small-scale structure to their abundance and free-streaming properties~\cite{Silva:2026ine}.

The interpretation of cosmological constraints on active neutrinos has also become increasingly important given the stringent bounds on the neutrino mass sum. Oscillation experiments require at least two massive neutrinos, with minimum mass sums of approximately $0.06\,{\rm eV}$ and $0.10\,{\rm eV}$ for normal and inverted ordering, respectively~\cite{Capozzi:2017ipn,Capozzi:2021fjo,Esteban:2024eli,Capozzi:2025wyn}. Even before DESI, combinations of CMB observations with Lyman-$\alpha$ forest measurements, galaxy BAO and redshift-space distortions had established stringent bounds on the total neutrino mass~\cite{Couchot:2017pvz,Palanque-Delabrouille:2019iyz,eBOSS:2020yzd,DiValentino:2021hoh}. Within the standard cosmological constant plus cold dark matter ($\Lambda$CDM) model, recent combinations of CMB and low-redshift measurements yield upper limits approaching, and for some dataset choices falling below, these thresholds~\cite{Wang:2024hen,Jiang:2024viw,DESI:2025zgx,Elbers:2025vlz,Jimenez:2026ycn}. Hints of a preference for formally negative neutrino mass sums had already emerged in pre-DESI analyses~\cite{eBOSS:2020yzd}, and recent analyses extending an effective neutrino-mass parameter into the unphysical negative region have further revealed a preference for cosmological signatures opposite to those associated with increasing neutrino masses~\cite{Craig:2024tky,Green:2024xbb,Naredo-Tuero:2024sgf,Elbers:2024sha,Graham:2025dqn,Giare:2026ndf}. The significance and interpretation of this behavior depend on the datasets, likelihoods, prior choices, neutrino-mass parametrization and cosmological assumptions~\cite{Gariazzo:2018pei,Vagnozzi:2018pwo,diValentino:2022njd,Naredo-Tuero:2024sgf,Sharma:2025iux,Cozzumbo:2025ewt,Gorbunov:2026sly,Giare:2026ndf,Cheng:2026ncb}. Departures from standard growth of structure can relax the mass bounds~\cite{Giare:2025ath}, modifications to the late-time expansion history can shift the effective-mass posterior towards positive values~\cite{Elbers:2024sha,Kibris:2026cqq,Yang:2026yaq}, and coupled quintessence can alleviate the tension with oscillation measurements through combined changes to geometry, growth and CMB lensing~\cite{Li:2026mbh}. Neutrino decays and annihilations can also modify the relation between the neutrino masses and their late-time energy density~\cite{Beacom:2004yd,FrancoAbellan:2026ori,Hannestad:2026hed}.

Besides the cosmological background and perturbation dynamics, these inferences depend on the assumed relic neutrino distribution~\cite{Figueroa:2026jah}. The extent to which cosmological observations establish a thermal neutrino distribution has long been investigated~\cite{Cuoco:2005qr}. Subsequent studies have demonstrated that non-thermal momentum distributions can weaken cosmological mass bounds~\cite{Oldengott:2019lke}, and that a lower neutrino temperature accompanied by an additional radiation component permits substantially larger physical masses~\cite{GAMBITCosmologyWorkgroup:2020htv}. More generally, analyses allowing flexible neutrino distributions have shown that CMB observations primarily constrain the relativistic and non-relativistic energy densities, with limited sensitivity to the detailed distribution shape~\cite{Alvey:2021sji}. The importance of relic momentum distributions extends beyond the neutrino sector to light massive relics~\cite{DePorzio:2020wcz, Xu:2021rwg} and thermal and non-thermal axion populations~\cite{Caloni:2022uya, DEramo:2024jhn, Barbieri:2026ewj, Impavido:2026baf}. The conversion of these constraints into limits on physical masses therefore requires an assumption about the neutrino number density: reducing this density can accommodate larger masses while preserving a sufficiently small late-time neutrino energy density.

A related assumption in conventional sterile neutrino analyses is that the active neutrinos retain their standard relic abundance. Fixing their contribution to $N_{\rm eff}^{\rm active}=3.044$ implies that any sterile population necessarily raises the total relativistic energy density above the standard prediction. This lower bound is not innocuous: CMB measurements from {\it Planck} and the Atacama Cosmology Telescope (ACT) individually, as well as the combination of {\it Planck}, ACT and the South Pole Telescope (SPT) adopted in this work, yield values of $N_{\rm eff}$ somewhat below the standard prediction, with the preference for lower values reaching slightly more than two standard deviations for ACT alone~\cite{Planck:2018vyg, AtacamaCosmologyTelescope:2025nti, SPT-3G:2025bzu}. Moreover, the existence of three active species does not by itself establish their cosmological abundance. For example, MeV-scale reheating can lead to incomplete thermalization of the active sector and modify the production of sterile neutrinos~\cite{deSalas:2015glj,Hasegawa:2020ctq,Barbieri:2025moq}. Such scenarios motivate considering a substandard active contribution, although a specific production mechanism generally relates the distributions and abundances of the two sectors. The consistency of any such mechanism with primordial nucleosynthesis must also account for the role of electron neutrinos in neutron--proton conversion, in addition to the total radiation density~\cite{deSalas:2015glj,Alvey:2021sji,Barbieri:2025moq}. Here we remain agnostic about the mechanism and do not impose nucleosynthesis constraints, which depend on how and when the active population is depleted. Our results should therefore be read as the constraints that CMB and late-time observations alone place on the two populations.

Allowing the active contribution to vary opens the possibility that a sterile population compensates for a deficit in active radiation. A total $N_{\rm eff}$ close to or even below its standard value can then coexist with a sizable sterile neutrino population. This compensation has previously been explored both phenomenologically for active neutrinos supplemented by dark radiation~\cite{Alvey:2021sji} and within particle physics scenarios predicting interactions between active neutrinos and new light states~\cite{Farzan:2015pca, Escudero:2022gez, Benso:2024qrg}. Here, we investigate this possibility in the presence of a massive sterile neutrino population, allowing the additional component to contribute both to the relativistic energy density in the early Universe and to the matter density at late times. Although active and sterile populations can be difficult to distinguish while both are relativistic and free streaming, their subsequent evolution depends on their masses and momentum distributions. This motivates examining the active and sterile abundances jointly, rather than interpreting a constraint on the total radiation density as a direct bound on the sterile population alone.

To our knowledge, this is the first systematic cosmological analysis in which the abundances of the active neutrinos and a massive sterile neutrino are allowed to vary independently for both thermal and DW-like distributions. To this end, we separate the active and sterile contributions according to
\begin{equation}
    N_{\rm eff} = N_{\rm eff}^{\rm active} + \Delta N_{\rm eff}\,,
    \label{eq:Neff_split}
\end{equation}
where $\Delta N_{\rm eff}\geq0$ denotes the sterile contribution, rather than the departure of the total $N_{\rm eff}$ from $3.044$. We consider two phenomenological descriptions, applied to the sterile population and, when massive, to the active neutrinos: thermal distributions with variable temperatures, and DW-like distributions with variable occupation factors at the standard neutrino temperature. We follow their cosmological evolution using the non-cold relic implementation in \texttt{CLASS}~\cite{Lesgourgues:2011re,Blas:2011rf,Lesgourgues:2011rh}. For each description, we compare a free active radiation background with the standard fixed contribution. We consider massless active neutrinos as a reference case and then include their masses, examining both normal and inverted orderings, with the mass sum either allowed to vary or fixed at the corresponding minimum value.

We confront these scenarios with CMB temperature and polarization measurements from {\it Planck}~\cite{Planck:2018vyg,Planck:2019nip}, including the \texttt{SRoll2} large-scale E-mode polarization likelihood based on \textit{Planck} High Frequency Instrument maps~\cite{Delouis:2019bub,Pagano:2019tci}, together with the sixth data release (DR6) of ACT~\cite{AtacamaCosmologyTelescope:2025blo} and the first SPT-3G data release (D1)~\cite{SPT-3G:2025bzu,Balkenhol:2024sbv}. We also include the joint {\it Planck} and ACT CMB lensing information~\cite{Carron:2022eyg,ACT:2023kun,ACT:2023dou,ACT:2023ubw}, DESI DR2 baryon acoustic oscillation measurements~\cite{DESI:2025zgx} and the Pantheon+ Type Ia supernova sample~\cite{Scolnic:2021amr,Brout:2022vxf}. We separately investigate the impact of including the distance-ladder calibration from the Supernovae $H_0$ for the Equation of State (SH0ES) project~\cite{Riess:2021jrx}. This allows us to assess whether the additional freedom in the neutrino sector can alleviate the Hubble tension~\cite{DiValentino:2021izs,Abdalla:2022yfr,Kamionkowski:2022pkx,Verde:2023lmm,DiValentino:2024yew,CosmoVerseNetwork:2025alb,H0DN:2025lyy}. Our aim is to determine how strongly current constraints on sterile neutrino abundance and mass depend on the assumed active background, and which combinations of active and sterile properties can be distinguished by present observations.

The paper is organized as follows. Section~\ref{model} introduces the neutrino distributions and their parametrization. Section~\ref{sec:methods} describes the cosmological scenarios, datasets and inference methodology. We present our results in section~\ref{results}, and summarize our conclusions in section~\ref{conclusions}.

\section{Sterile Neutrino Modeling}\label{model}

We model the neutrino sector with four components: three active neutrinos plus a massive sterile neutrino, whose physical mass ranges from the sub-eV scale up to a few eV. Their total contribution to the radiation density while relativistic is expressed through $N_\mathrm{eff}$, as defined in eq.~\eqref{eq:rho_rad}. For the SM, with three active neutrinos, we adopt the reference prediction $N_\mathrm{eff}^\mathrm{SM}=3.044$~\cite{Akita:2020szl, Bennett:2020zkv, Cielo:2023bqp, Froustey:2020mcq, Escudero:2025kej, Bennett:2019ewm, Drewes:2024wbw, Binder:2024vmy}.

When including new physics in the neutrino sector (or in the radiation sector more generally), departures from the reference value are commonly parametrized by $\Delta N_\mathrm{eff}=N_\mathrm{eff}-N_\mathrm{eff}^\mathrm{SM}$. This coincides with the contribution of the new species only if the active neutrinos retain their standard abundance. In this work, we instead use $\Delta N_\mathrm{eff}$ to denote the contribution of the massive sterile neutrino alone, as in eq.~\eqref{eq:Neff_split}, where we separate the contribution of the active neutrinos, $N_\mathrm{eff}^\mathrm{active}$, from that of the sterile species. This definition allows us to disentangle the different effects of the two neutrino components.

We describe each neutrino species by a rescaled Fermi--Dirac distribution with a temperature $T$, generally expressed in terms of the photon temperature, $T_\gamma$,
\begin{equation}
    f(p)=\chi\frac{1}{e^{p/T}+1}\,,
    \label{eq:FD}
\end{equation}
where $\chi$ is a normalization factor that allows for a suppressed occupation relative to a thermal distribution. For a decoupled relic, $T$ redshifts as the inverse of the scale factor. For the standard massive neutrino distribution adopted in \texttt{CLASS}~\cite{Lesgourgues:2011re,Blas:2011rf}, we have $\chi=1$ and $T/T_\gamma=0.71611$.\footnote{In the instantaneous-decoupling limit, $T_\nu/T_\gamma=(4/11)^{1/3}\simeq0.71377$. The effective temperature ratio adopted in \texttt{CLASS} accounts approximately for standard non-thermal corrections~\cite{Lesgourgues:2011re,Blas:2011rf}. Since one unit of $N_\mathrm{eff}$ corresponds to a fully occupied species at $T/T_\gamma\simeq0.71377$, a fully occupied species at $T/T_\gamma=0.71611$ contributes $(0.71611/0.71377)^4\simeq1.013$ to $N_\mathrm{eff}$, a $1.3\%$ correction to its relativistic energy density. We neglect this small normalization correction in the analytic relations of this section, while the values of $\Delta N_\mathrm{eff}$, $m_\mathrm{sterile}^\mathrm{eff}$, $N_\mathrm{eff}^\mathrm{active}$ and $N_\mathrm{eff}$ reported in Sec.~\ref{results} are evaluated consistently with the \texttt{CLASS} normalization.}

The addition of the sterile component affects both the early and late Universe. While relativistic, it increases the radiation density proportionally to $\Delta N_\mathrm{eff}$ and consequently increases the expansion rate at fixed active neutrino contribution and fixed remaining cosmological parameters. Once non-relativistic, it contributes to the matter density, while its large velocity dispersion suppresses the growth of structure on scales smaller than its free-streaming length.

Following the convention established by the {\it Planck} collaboration~\cite{Planck:2013pxb,Planck:2015fie,Planck:2018vyg}, we introduce a phenomenological effective sterile neutrino mass, $m_\mathrm{sterile}^\mathrm{eff}$, which characterizes its present-day physical energy density, $\Omega_{\nu,\mathrm{sterile}}h^2$. The relic momentum distribution determines which power of $\Delta N_\mathrm{eff}$ relates the effective mass to the physical mass. We consider two phenomenological descriptions of the sterile component: a thermal relic with an independently varying temperature and a DW-like distribution~\cite{Dodelson:1993je}. In each scenario, the same description is applied to the massive active neutrinos when their abundance is allowed to vary, as detailed in Sec.~\ref{sec:scenarios}.

\subsection{Scenario A: Thermal Relic with a Variable Temperature}

In this scenario, the sterile neutrino is fully thermalized in the early Universe and decouples at a different temperature from the standard active neutrinos. If it decouples earlier, subsequent entropy released into the plasma after the sterile species has decoupled heats the plasma but not the sterile species, leaving it colder. In the limit of instantaneous decoupling and assuming the standard thermal history, entropy conservation gives $T_\mathrm{sterile}/T_\nu=\left[10.75/g_{*s}(T_\mathrm{dec})\right]^{1/3}$, where $g_{*s}(T_\mathrm{dec})$ is the effective number of entropic degrees of freedom in the coupled plasma when the sterile species decouples~\cite{Hannestad:2003ye, Acero:2008rh}. Here, $T_\nu=(4/11)^{1/3}T_\gamma$ is the standard reference neutrino temperature, rather than the freely varied active neutrino temperature. While earlier decoupling motivates temperature suppression, our phenomenological parametrization also allows temperatures above the standard value. The sterile neutrino follows a thermal Fermi--Dirac distribution, given by eq.~\eqref{eq:FD}, with $\chi_\mathrm{sterile}=1$ and an independently varied temperature $T_\mathrm{sterile}$, so that the thermal shape of the spectrum is retained but is rescaled in momentum. In this scenario, the relation between the effective and physical mass is~\cite{Acero:2008rh, Planck:2013pxb, Planck:2018vyg}
\begin{equation}
    m_\mathrm{sterile}^\mathrm{eff} = (\Delta N_\mathrm{eff})^{3/4}\,m_\mathrm{sterile}^\mathrm{physical}\,, \quad \mathrm{with} \quad \Delta N_\mathrm{eff}=\left(\frac{T_\mathrm{sterile}}{T_{\nu}}\right)^4\,.
\label{eq:m_dNeff_tr}
\end{equation}

\subsection{Scenario B: Dodelson--Widrow-like distribution}

Alternatively, the sterile neutrino may share the same temperature as the active neutrinos, $T_\mathrm{sterile} = T_\mathrm{active}$, but have a suppressed phase-space distribution function. This approximately describes production through the DW mechanism~\cite{Dodelson:1993je}, where sterile neutrinos are produced via active--sterile oscillations without reaching full thermalization.

Given that $\chi_\mathrm{sterile} = 1$ represents a fully thermal distribution, we restrict the normalization factor in eq.~\eqref{eq:FD} to $0\leq\chi_{\mathrm{sterile}}\leq1$. Consequently, the sterile neutrino momentum distribution is identical to that of the active neutrinos, with a potentially different overall amplitude of the corresponding spectrum. At fixed temperature, the relativistic energy density is proportional to the degeneracy parameter. The active and sterile neutrino temperatures are fixed to the standard value adopted in \texttt{CLASS}, $T/T_\gamma=0.71611$. Within the normalization approximation described above, the relation between the effective and physical mass becomes
\begin{equation}
    m_\mathrm{sterile}^\mathrm{eff} = \Delta N_\mathrm{eff} \, m_\mathrm{sterile}^\mathrm{physical}\,, \quad \mathrm{with} \quad \Delta N_\mathrm{eff}=\chi_\mathrm{sterile}\,.
    \label{eq:m_dNeff_dw_like}
\end{equation}

\subsection{Relation between the two scenarios}
\label{sec:relation_scenarios}

For identical values of $(\Delta N_\mathrm{eff}, m_\mathrm{sterile}^\mathrm{eff})$, holding the active neutrino sector and the remaining cosmological parameters fixed, the two scenarios lead to the same background and linear perturbation evolution~\cite{Acero:2008rh,Planck:2013pxb}, assuming identical adiabatic initial conditions. The evolution of the sterile species described by eq.~\eqref{eq:FD} depends only on the combinations $\chi_\mathrm{sterile}\,T_\mathrm{sterile}^4$ and $m_\mathrm{sterile}^\mathrm{physical}/T_\mathrm{sterile}$, which are invariant under the following transformation, with $\lambda>0$:
\begin{equation}
    (T_\mathrm{sterile}, m_\mathrm{sterile}^\mathrm{physical}, \chi_\mathrm{sterile}) \to (\lambda T_\mathrm{sterile}, \lambda m_\mathrm{sterile}^\mathrm{physical}, \lambda^{-4}\chi_\mathrm{sterile} )\,.
\end{equation}

The difference between the two descriptions lies in how the phenomenological parameters map onto the physical mass and the parameters of the relic distribution. Within the normalization approximation discussed above, at fixed $(\Delta N_\mathrm{eff}, m_\mathrm{sterile}^\mathrm{eff})$, the physical mass in Scenario B is $(\Delta N_\mathrm{eff})^{-1/4}$ times that in Scenario A, and is larger for $0<\Delta N_\mathrm{eff}<1$. To get a better understanding of the physical differences between the two realizations, we sample directly over $(T_\mathrm{sterile}, m_\mathrm{sterile}^\mathrm{physical})$ or $(\chi_\mathrm{sterile}, m_\mathrm{sterile}^\mathrm{physical})$ instead of sampling over $(\Delta N_\mathrm{eff}, m_\mathrm{sterile}^\mathrm{eff})$.

Since the relations in eqs.~\eqref{eq:m_dNeff_tr} and~\eqref{eq:m_dNeff_dw_like} are nonlinear, flat priors on the sampled parameters do not correspond to flat priors in the $(\Delta N_\mathrm{eff},m_\mathrm{sterile}^\mathrm{eff})$ parameter space. In particular, accounting for the Jacobian of the transformation, the induced joint prior is proportional to $(\Delta N_\mathrm{eff})^{-3/2}$ in Scenario A and $(\Delta N_\mathrm{eff})^{-1}$ in Scenario B, within their respective prior boundaries. Marginalizing over the prior range of the effective sterile neutrino mass at fixed $\Delta N_\mathrm{eff}$, the induced prior on $\Delta N_\mathrm{eff}$ is proportional to $(\Delta N_\mathrm{eff})^{-3/4}$ in Scenario A, whereas it is flat in Scenario B. Consequently, the two parametrizations assign different prior weights to the same regions of the phenomenological parameter space, with a stronger concentration towards small sterile abundances in Scenario A. Differences between the marginalized constraints on the sterile sector can arise from the adopted prior measures and boundaries, despite the equivalence of the two descriptions when the active-neutrino sector and the remaining cosmological parameters are held fixed. These prior-volume effects should be taken into account when interpreting and comparing the results, as also discussed in ref.~\cite{Ladeira:2026pck}.

\section{Methodology and Data}
\label{sec:methods}

\subsection{Cosmological scenarios}
\label{sec:scenarios}

The aim of this work is to assess which regions of parameter space are allowed by current cosmological data for the two sterile neutrino descriptions introduced above. In \textbf{Scenario A}, the sterile neutrino is treated as a thermal relic with a variable temperature, while in \textbf{Scenario B}, it is described by a DW-like suppressed distribution with the standard neutrino temperature. In both scenarios, we allow for a massive sterile neutrino and consider either massless or massive active neutrinos, denoting the corresponding cases by \textbf{1} and \textbf{2}, respectively.

\textbf{\emph{(1) Massless active neutrinos}$\,-\,$} We first consider a minimal setup in which the active neutrino sector is treated as massless radiation, with a contribution $N_\mathrm{ur}$ to $N_\mathrm{eff}$, and the sterile neutrino is the only massive neutrino species. We consider either a free (Case \textbf{1.1}) or a fixed (Case \textbf{1.2}) active radiation background. In the latter case, $N_\mathrm{ur}=3.044$, so that $N_\mathrm{eff}\geq3.044$.

\textbf{\emph{(2) Massive active neutrinos}$\,-\,$} We then account for three active neutrino masses, considering both the inverted (IO) and normal (NO) mass orderings. Their relic abundance is described as in the corresponding sterile neutrino scenario, through a common temperature $T_\mathrm{active}$ in Scenario A and a common normalization factor $\chi_\mathrm{active}$ in Scenario B. In addition, we include a small residual massless contribution $N_\mathrm{ur}=0.00441$, which ensures that the standard active neutrino distributions give $N_\mathrm{eff}^\mathrm{active}=3.044$ with the normalization adopted in \texttt{CLASS}. We consider either a free (\textbf{2.1}) or a fixed (\textbf{2.2}) active neutrino background. While the sum is sampled in these two cases, we also consider the case in which this sum is fixed and the active neutrino abundance is free (\textbf{2.3}), setting $\sum m_{\mathrm{active}}=0.06\,\mathrm{eV}$ for NO and $\sum m_{\mathrm{active}}=0.1\,\mathrm{eV}$ for IO.

\begin{table}[ht]
\centering
\begin{tabular}{cc}
\toprule
\textbf{Case} & \textbf{Scenarios A and B} \\
\midrule
\textbf{1.1} and \textbf{1.2} & $N_\mathrm{ur}$ \\[1ex]
\textbf{2.1} and \textbf{2.3}
  & $N_\mathrm{ur}+3\,\chi_\mathrm{active}\left(\frac{T_\mathrm{active}}{T_\nu}\right)^4$ \\[2ex]
\textbf{2.2} & $3.044$ \\
\bottomrule
\end{tabular}
\caption{Summary of the active neutrino contribution, $N_\mathrm{eff}^\mathrm{active}$, to the effective number of relativistic species, $N_\mathrm{eff}=N_\mathrm{eff}^\mathrm{active}+\Delta N_\mathrm{eff}$. Here $N_\mathrm{ur}$ is the contribution of massless species, which is free in Case \textbf{1.1}, fixed to $3.044$ in Case \textbf{1.2} and fixed to $0.00441$ in the massive active-neutrino cases. The reference temperature is $T_\nu=(4/11)^{1/3}T_\gamma$. In Case \textbf{2.1} and Case \textbf{2.3}, $\chi_\mathrm{active}=1$ in Scenario A and $T_\mathrm{active}=0.71611\,T_\gamma$ in Scenario B, so that $N_\mathrm{eff}^\mathrm{active}\simeq N_\mathrm{ur}+3.0395\,\chi_\mathrm{active}$ in the latter, to match the \texttt{CLASS} normalization. In Case \textbf{2.2}, the active neutrino abundance is fixed to its standard value, $N_\mathrm{eff}^\mathrm{active}=3.044$. The sterile contribution $\Delta N_\mathrm{eff}$ is determined by the parametrization adopted in Scenario A or B, as described in eqs.~\eqref{eq:m_dNeff_tr} and~\eqref{eq:m_dNeff_dw_like} for Scenarios A and B, respectively.}
\label{tab:neff_active_summary}
\end{table}

These sub-cases differ in their treatment of the active neutrino sector, leading to different expressions for $N_\mathrm{eff}^\mathrm{active}$ entering eq.~\eqref{eq:Neff_split}, while the parametrization for $\Delta N_\mathrm{eff}$ is fixed by choosing either Scenario A or Scenario B. We summarize the expressions for $N_\mathrm{eff}^\mathrm{active}$ in table~\ref{tab:neff_active_summary}, referring to table~\ref{tab:scenariopriors} for the parameter values and prior ranges adopted.

The allowed range of $N_\mathrm{eff}^\mathrm{active}$ differs between the scenarios. In Scenario B, the prior $\chi_\mathrm{active}\leq1$ restricts the active contribution in Case \textbf{2.1} and Case \textbf{2.3} to $N_\mathrm{eff}^\mathrm{active}\leq3.044$, whereas in Case \textbf{1.1} of both scenarios and in Case \textbf{2.1} and Case \textbf{2.3} of Scenario A, the active contribution can exceed the standard value.

\subsection{Inference and measurements}
\label{sec:inference}

To compute the relevant cosmological quantities, we use the publicly available Boltzmann solver \texttt{CLASS}~\cite{Lesgourgues:2011re,Blas:2011rf}, interfaced with the Markov Chain Monte Carlo (MCMC) framework \texttt{Cobaya}~\cite{Torrado:2020dgo}. We assess the convergence of the chains using the Gelman--Rubin criterion~\cite{Gelman:1992zz}, imposing $R-1<0.01$. Lastly, we obtain and analyze the posterior distributions using the \texttt{GetDist} package~\cite{Lewis:2019xzd}.

The set of parameters that we sample or keep fixed depends on the specific case considered, but we always include the baseline set of six parameters describing the $\Lambda$CDM model, $\boldsymbol{\theta_{\Lambda\mathrm{CDM}}}=\{\ln(10^{10}A_\mathrm{s}),n_\mathrm{s},100\theta_\mathrm{s},\Omega_\mathrm{b}h^2,\Omega_\mathrm{c}h^2,\tau_\mathrm{reio}\}$, corresponding to the amplitude and spectral index of primordial scalar perturbations, the angular size of the sound horizon, the physical baryon and cold dark matter densities, and the optical depth to reionization, respectively. We present the prior ranges in table~\ref{tab:commonpriors} while table~\ref{tab:scenariopriors} summarizes the sampled and fixed neutrino sector parameters for the different cases introduced in Sec.~\ref{sec:scenarios}.

\begin{table}[t]
\centering
\begin{tabular}{cc}
\toprule
\textbf{Parameter} & \textbf{Prior} \\
\midrule
{\boldmath $\ln(10^{10}A_\mathrm{s})$} & $\mathcal{U}[1.61,3.91]$ \\
{\boldmath $n_\mathrm{s}$} & $\mathcal{U}[0.8,1.2]$ \\
{\boldmath $100\,\theta_\mathrm{s}$} & $\mathcal{U}[0.5,10]$ \\
{\boldmath $\Omega_\mathrm{b}h^2$} & $\mathcal{U}[0.005,0.1]$ \\
{\boldmath $\Omega_\mathrm{c}h^2$} & $\mathcal{U}[0.001,0.99]$ \\
{\boldmath $\tau_\mathrm{reio}$} & $\mathcal{U}[0.01,0.8]$ \\
\bottomrule
\end{tabular}
\caption{Uniform priors imposed on the six parameters corresponding to $\Lambda$CDM, $\boldsymbol{\theta_{\Lambda\mathrm{CDM}}}$, common to all analyses performed.}
\label{tab:commonpriors}
\end{table}

\begin{table}[ht]
\centering\footnotesize
\begin{tabular}{ccccccc}
\toprule
\multicolumn{2}{c}{\textbf{Parameter}} & \multicolumn{5}{c}{\textbf{Case}} \\
\texttt{CLASS} & This work & \textbf{1.1} & \textbf{1.2} & \textbf{2.1} & \textbf{2.2} & \textbf{2.3} \\
\midrule
\multicolumn{2}{c}{\textbf{\texttt{N\_ncdm}}} & \multicolumn{2}{c}{1} & \multicolumn{3}{c}{4} \\
\texttt{N\_ur} & {\boldmath $N_\mathrm{ur}$} & $\mathcal{U}[0,4]$ & 3.044 & \multicolumn{3}{c}{0.00441} \\
\multirow{2}{*}{\texttt{m\_ncdm}} & {\boldmath $\sum m_\mathrm{active}$} [eV] & \multicolumn{2}{c}{0} & \multicolumn{2}{c}{\makecell{$\mathcal{U}[0.06,3]$ (NO) \\ $\mathcal{U}[0.1, 3]$ (IO)}} & \makecell{0.06 (NO) \\ 0.1 (IO)} \\
& {\boldmath $m_\mathrm{sterile}^\mathrm{physical}$} [eV] & \multicolumn{5}{c}{$\mathcal{U}[0,3]$} \\
\midrule
\multicolumn{7}{c}{\textbf{Scenario A}} \\\midrule
\multirow{2}{*}{\texttt{T\_ncdm}} & {\boldmath $T_\mathrm{active}$} & \multicolumn{2}{c}{--} & $\mathcal{U}[0,3]$ & 0.71611 & $\mathcal{U}[0,3]$ \\
& {\boldmath $T_\mathrm{sterile}$} & \multicolumn{5}{c}{$\mathcal{U}[0,3]$} \\
\multirow{2}{*}{\texttt{deg\_ncdm}} & {\boldmath $\chi_\mathrm{active}$} & \multicolumn{2}{c}{--} & \multicolumn{3}{c}{1} \\
& {\boldmath $\chi_\mathrm{sterile}$} & \multicolumn{5}{c}{1} \\
\midrule
\multicolumn{7}{c}{\textbf{Scenario B}} \\\midrule
\multirow{2}{*}{\texttt{T\_ncdm}} & {\boldmath $T_\mathrm{active}$} & \multicolumn{2}{c}{--} & \multicolumn{3}{c}{0.71611} \\
& {\boldmath $T_\mathrm{sterile}$} & \multicolumn{5}{c}{0.71611} \\
\multirow{2}{*}{\texttt{deg\_ncdm}} & {\boldmath $\chi_\mathrm{active}$} & \multicolumn{2}{c}{--} & $\mathcal{U}[0,1]$ & 1 & $\mathcal{U}[0,1]$ \\
& {\boldmath $\chi_\mathrm{sterile}$} & \multicolumn{5}{c}{$\mathcal{U}[0,1]$} \\
\bottomrule
\end{tabular}
\caption{Uniform priors on the neutrino sector parameters for all cases. Single values indicate fixed parameters, while a dash indicates a parameter that is not applicable. Cases \textbf{1.x} have massless active neutrinos, while Cases \textbf{2.x} include active neutrino masses, with either NO or IO cases. \textbf{x.1}: free active radiation; \textbf{x.2}: fixed active radiation; \textbf{2.3}: fixed sum of active neutrino masses and free active radiation. In \textbf{Scenario A}, the sterile neutrino is a thermal relic with sampled temperature $T_\mathrm{sterile}$, while the degeneracy parameter is kept fixed to 1; in \textbf{Scenario B}, it has a DW-like suppression, parametrized by a sampled degeneracy $\chi_\mathrm{sterile}$, and the standard temperature $T_\mathrm{sterile}=0.71611$. Temperatures are in units of $T_\gamma$. For clarity, we also show the names of the parameters as they appear in \texttt{CLASS}. Lastly, for massive active neutrinos, we use \texttt{N\_ur}=0.00441 rather than $0.044$, because the adopted effective temperature already accounts for most of the correction from non-instantaneous decoupling. This residual contribution gives $N_\mathrm{eff}^\mathrm{active}\simeq3.044$ when the three active species have their standard distributions.}
\label{tab:scenariopriors}
\end{table}

We use recent cosmological datasets to constrain the different scenarios considered in this work, specifically:
\begin{itemize}
    \item \textbf{CMB measurements}: at large angular scales ($2\leq\ell\leq29$), we consider the {\it Planck} 2018 \texttt{Commander} likelihood~\cite{Planck:2018vyg,Planck:2019nip} for temperature and the \texttt{SRoll2} likelihood~\cite{Pagano:2019tci,Delouis:2019bub} for E-mode polarization. At higher multipoles, the {\it Planck} data enter through the \texttt{Plik-lite} likelihood. We combine these with the \texttt{lite} likelihoods for both ACT DR6~\cite{AtacamaCosmologyTelescope:2025blo} and SPT-3G D1~\cite{SPT-3G:2025bzu,Balkenhol:2024sbv}, following the prescriptions of refs.~\cite{AtacamaCosmologyTelescope:2025blo,SPT-3G:2025bzu}. We additionally include the joint {\it Planck}+ACT DR6 lensing likelihood~\cite{ACT:2023kun,ACT:2023dou,ACT:2023ubw,Carron:2022eyg}. We refer to this combination of datasets as \textbf{\emph{SPA}}. 
    \item \textbf{BAO measurements}: we consider the baryon acoustic oscillation (BAO) measurements from the second data release of the DESI collaboration~\cite{DESI:2025zgx} to probe the late-time Universe. We refer to this dataset as \textbf{\emph{DESI}}.
    \item \textbf{SNIa measurements}: lastly, we consider Type Ia supernova measurements as a complementary late-time probe. Specifically, we consider the Pantheon+ (PP) collection~\cite{Scolnic:2021amr, Brout:2022vxf}, both without and with the SH0ES distance-ladder calibration~\cite{Riess:2021jrx}. We refer to the former as \textbf{\emph{PP}} and to the latter as \textbf{\emph{PP + SH0ES}}.
\end{itemize}

\section{Results}\label{results}

Before presenting the detailed results, we summarize our main findings. A total $N_\mathrm{eff}$ close to or even below the SM prediction can accommodate a sizable sterile neutrino population, provided that the active neutrino contribution is allowed to vary. We find that cosmological constraints on the sterile abundance depend strongly on the assumptions made about the active sector. For instance, with SPA + DESI and massless active neutrinos in Scenario B, relaxing the assumption of a standard active neutrino abundance weakens the 95\% CL upper bound on $\Delta N_\mathrm{eff}$ from $0.0878$, Case \textbf{1.2} to $0.777$, Case \textbf{1.1}. Nevertheless, the effective sterile neutrino mass remains tightly constrained, with 95\% CL upper bounds ranging from $0.039$ to $0.076\,\mathrm{eV}$ across both scenarios when combining SPA and DESI. When massive active neutrinos are considered, the freedom to reduce their abundance only modestly relaxes the bounds on $\sum m_\mathrm{active}$, although in Scenario B it can weaken the cosmological preference for normal ordering. Finally, the inclusion of SH0ES favors a higher radiation density, accommodated primarily by the active sector in Scenario A when its abundance is free, while in Scenario B it can favor a light and more abundant sterile population. Neither scenario fully resolves the $H_0$ tension. We refer the reader to Secs.~\ref{subsec:scenarioA_results} and~\ref{subsec:scenarioB_results} for a detailed discussion of these results and their physical interpretation, and to Sec.~\ref{sec:relation_scenarios} for the role of the adopted priors.

In this section, we present the results obtained for the data combinations SPA, SPA + DESI, SPA + DESI + PP and SPA + DESI + PP + SH0ES, as described in Section~\ref{sec:inference}. While the tables report the 95\% CL constraints on the full set of sampled parameters, the marginalized posterior distributions show the 68\% and 95\% CL contours for a subset of parameters selected to highlight the relevant features for each model. We also present constraints for some key derived parameters. For parameters whose marginalized posterior distributions extend to the upper prior boundary and for which a one-sided lower bound can be derived, we quote the one-sided 95\% CL lower limits given by the fifth percentile of the weighted marginalized posterior distribution.

\subsection{Scenario A: Thermal Relic with a Variable Temperature}
\label{subsec:scenarioA_results}

\begin{figure}[htb!]
    \centering
    \includegraphics[width=\linewidth]{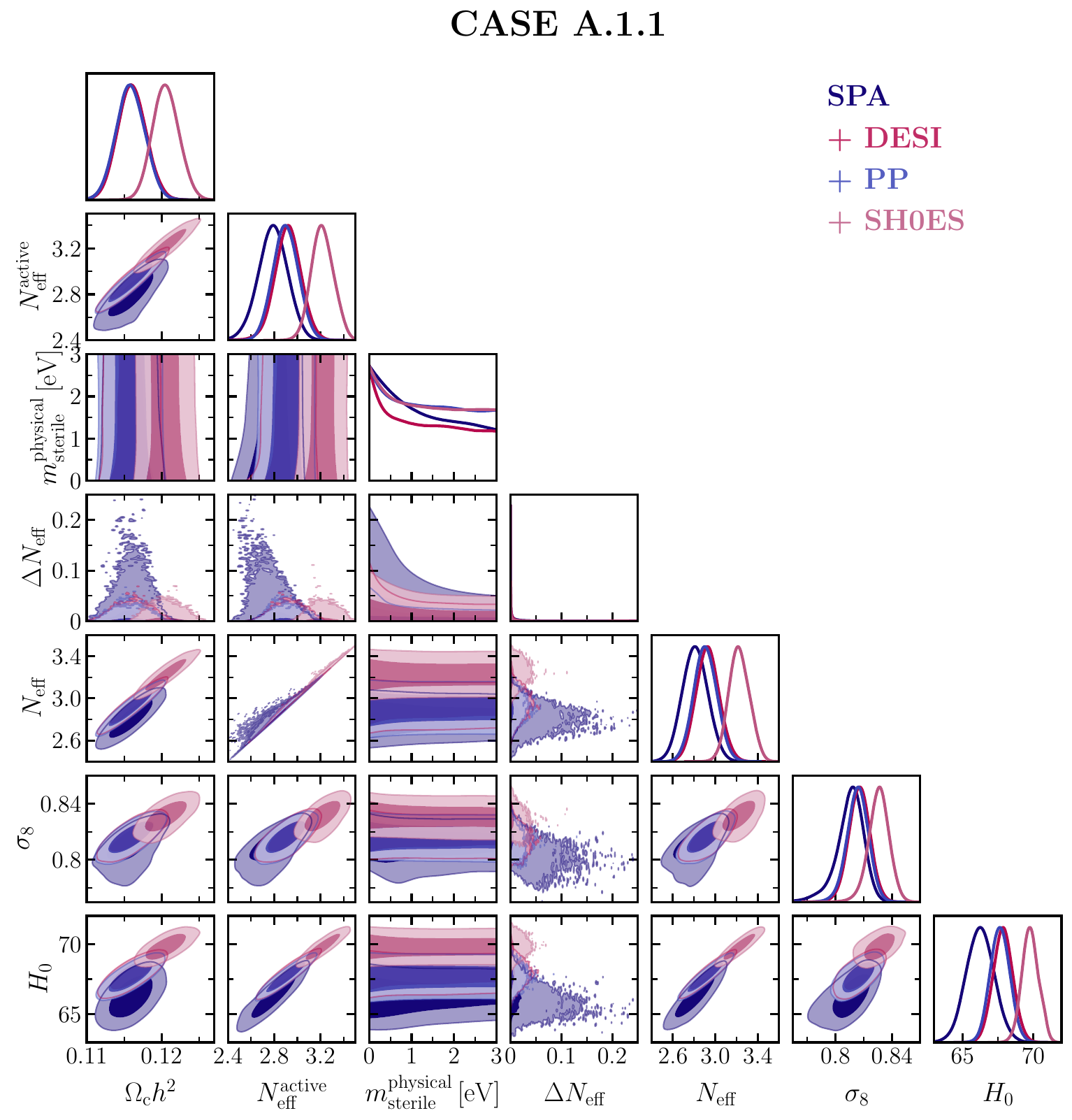}
    \caption{Marginalized posterior distributions and 68\% and 95\% CL contours for selected parameters in Case \textbf{1.1} of Scenario A.}
    \label{fig:caseA11}
\end{figure}

\begin{figure}[htb!]
    \centering
    \includegraphics[width=\linewidth]{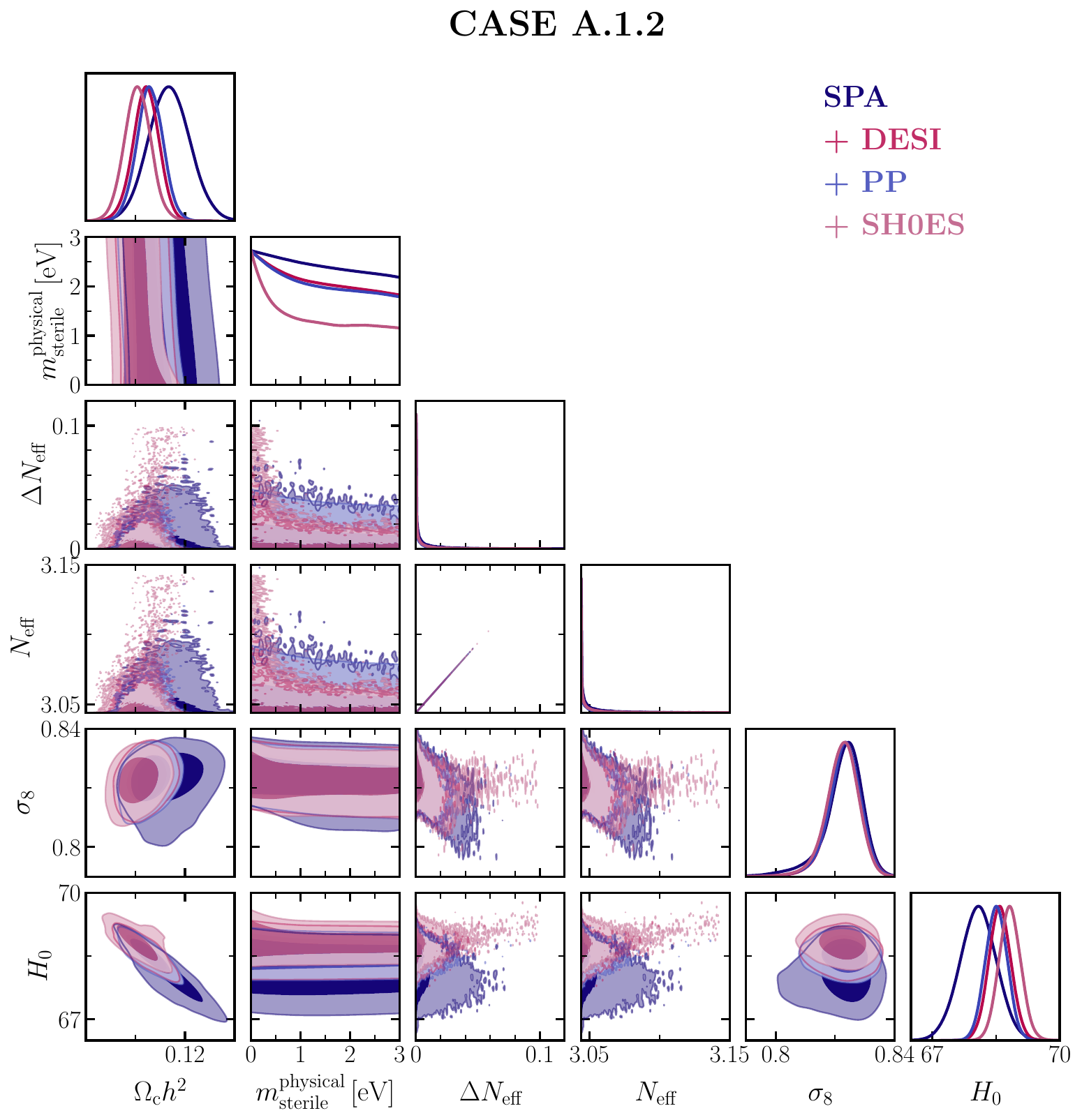}
    \caption{Marginalized posterior distributions and 68\% and 95\% CL contours for selected parameters in Case \textbf{1.2} of Scenario A.}
    \label{fig:caseA12}
\end{figure}

\begin{figure}[htb!]
    \centering
    \includegraphics[width=\linewidth]{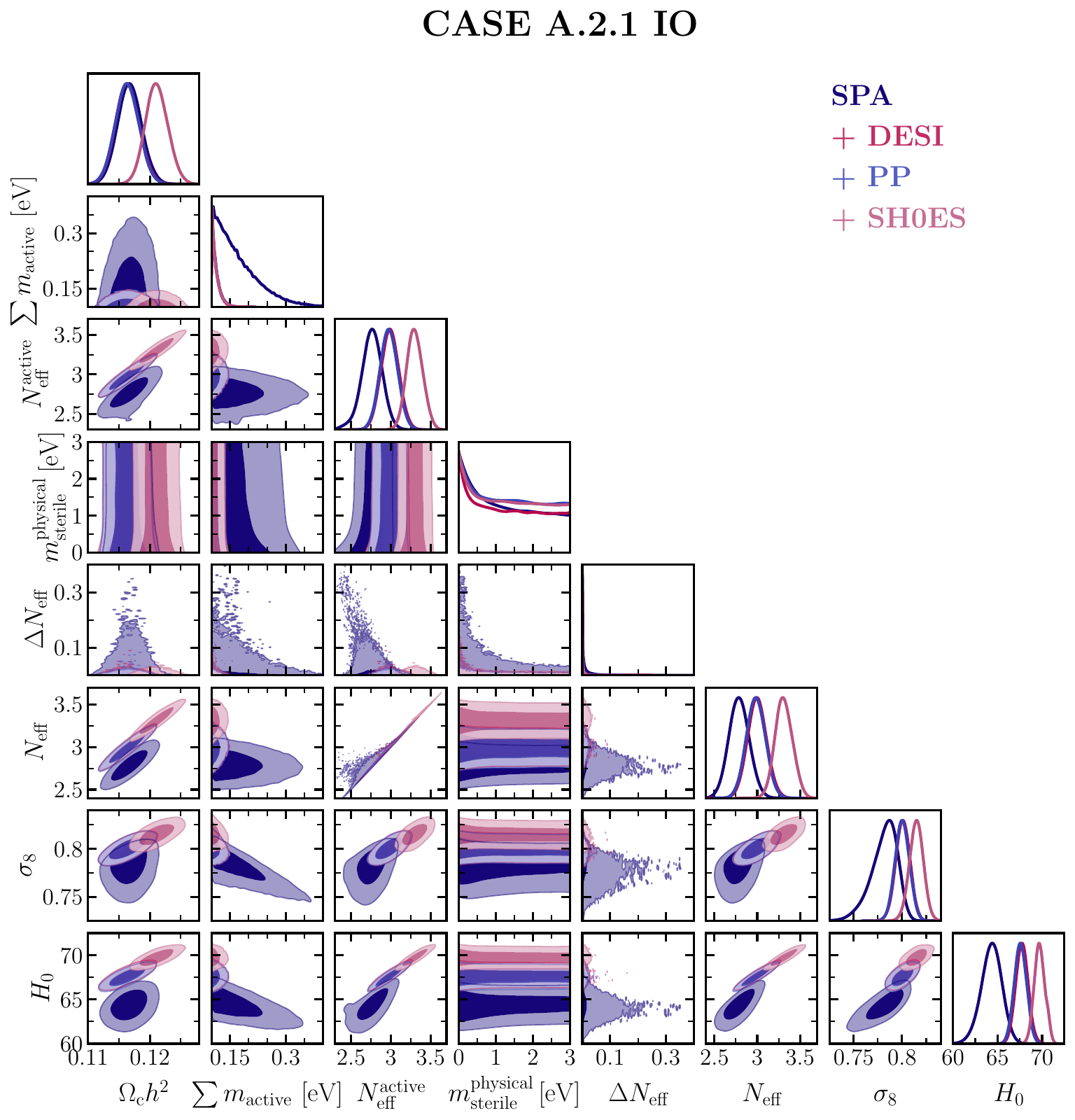}
    \caption{Marginalized posterior distributions and 68\% and 95\% CL contours for selected parameters in Case \textbf{2.1} of Scenario A, assuming IO for the active neutrino mass spectrum.}
    \label{fig:caseA21IO}
\end{figure}

\begin{figure}[htb!]
    \centering
    \includegraphics[width=\linewidth]{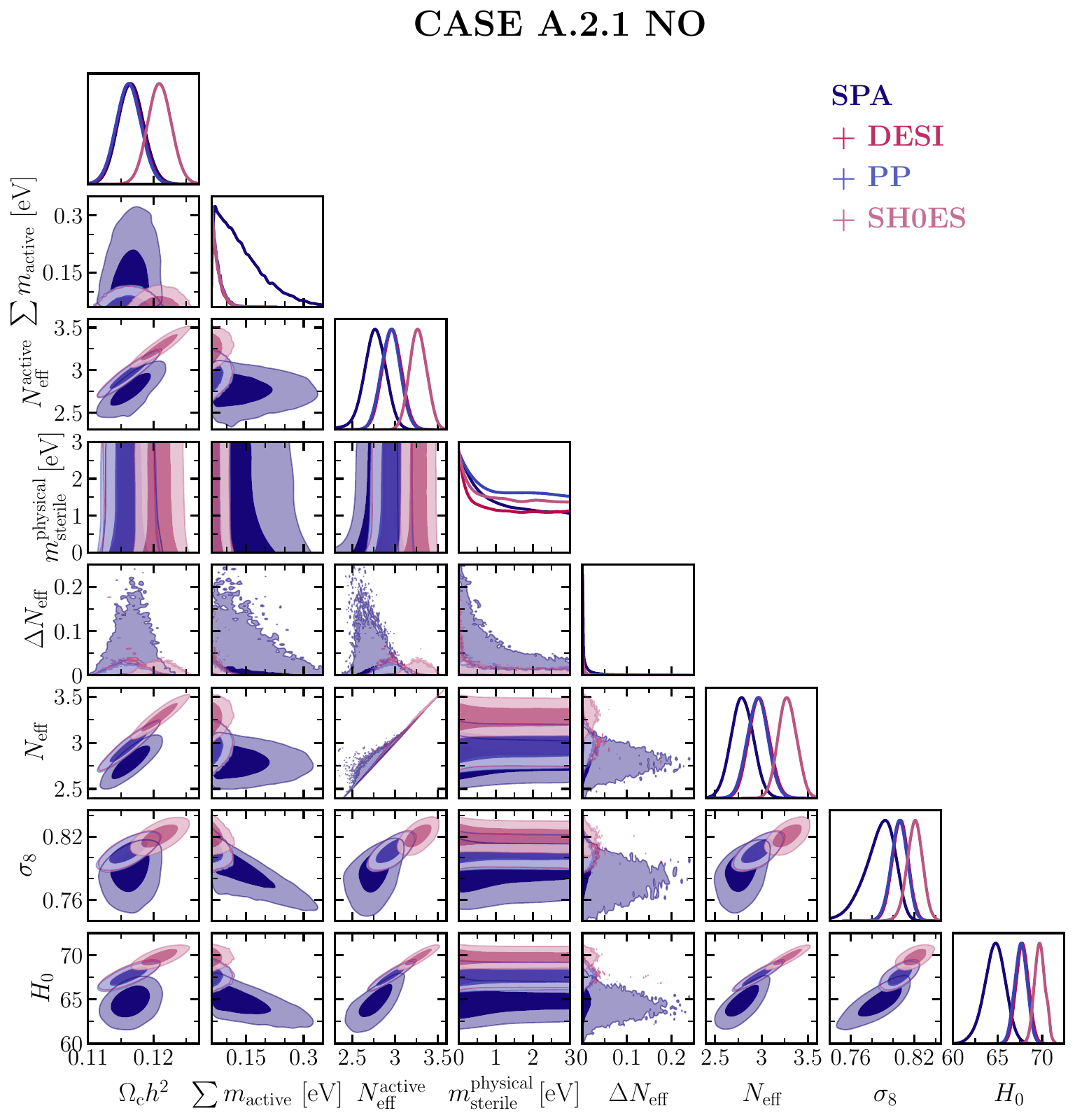}
    \caption{Marginalized posterior distributions and 68\% and 95\% CL contours for selected parameters in Case \textbf{2.1} of Scenario A, assuming NO for the active neutrino mass spectrum.}
    \label{fig:caseA21NO}
\end{figure}

\begin{figure}[htb!]
    \centering
    \includegraphics[width=\linewidth]{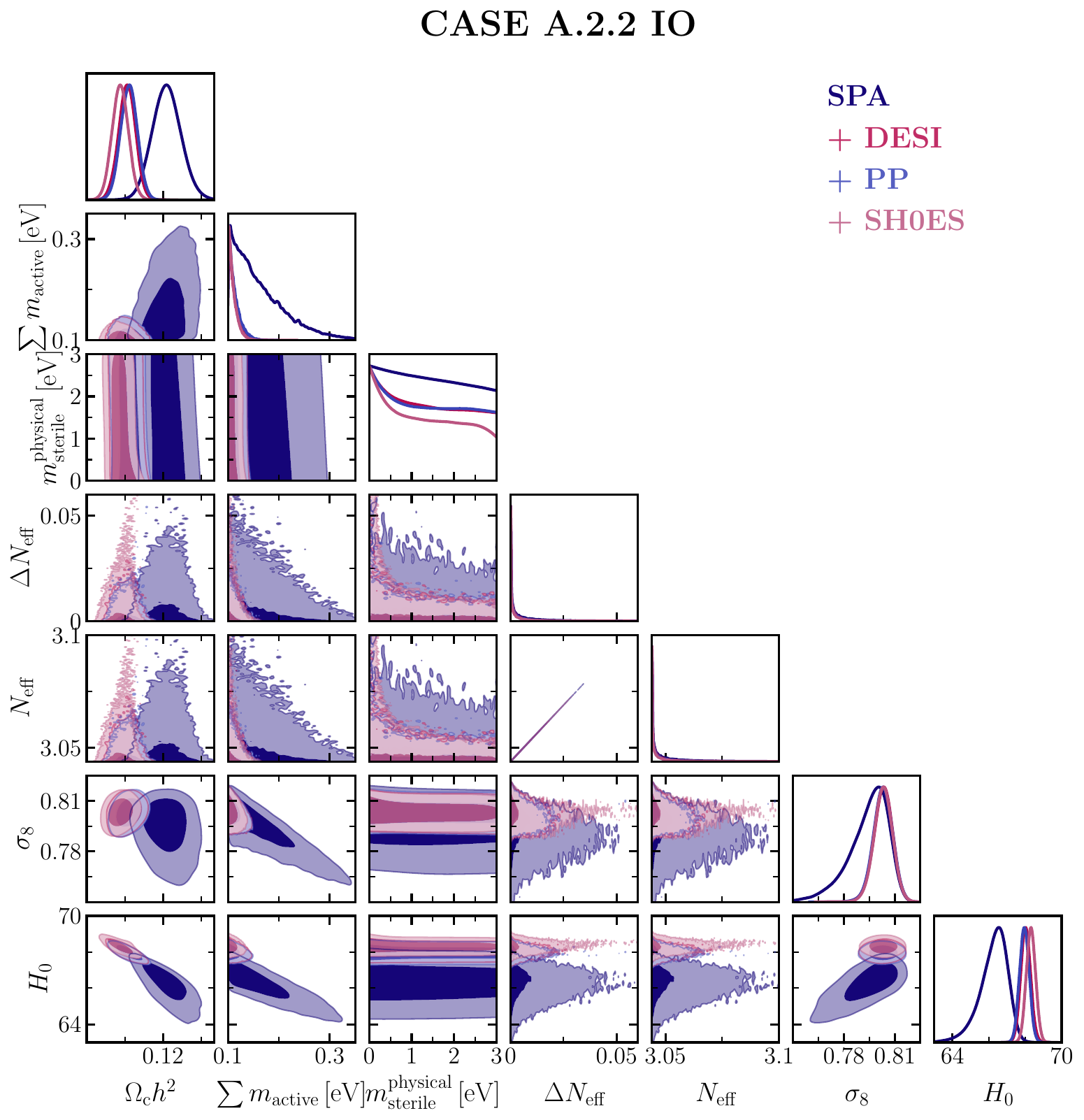}
    \caption{Marginalized posterior distributions and 68\% and 95\% CL contours for selected parameters in Case \textbf{2.2} of Scenario A, assuming IO for the active neutrino mass spectrum.}
    \label{fig:caseA22IO}
\end{figure}

\begin{figure}[htb!]
    \centering
    \includegraphics[width=\linewidth]{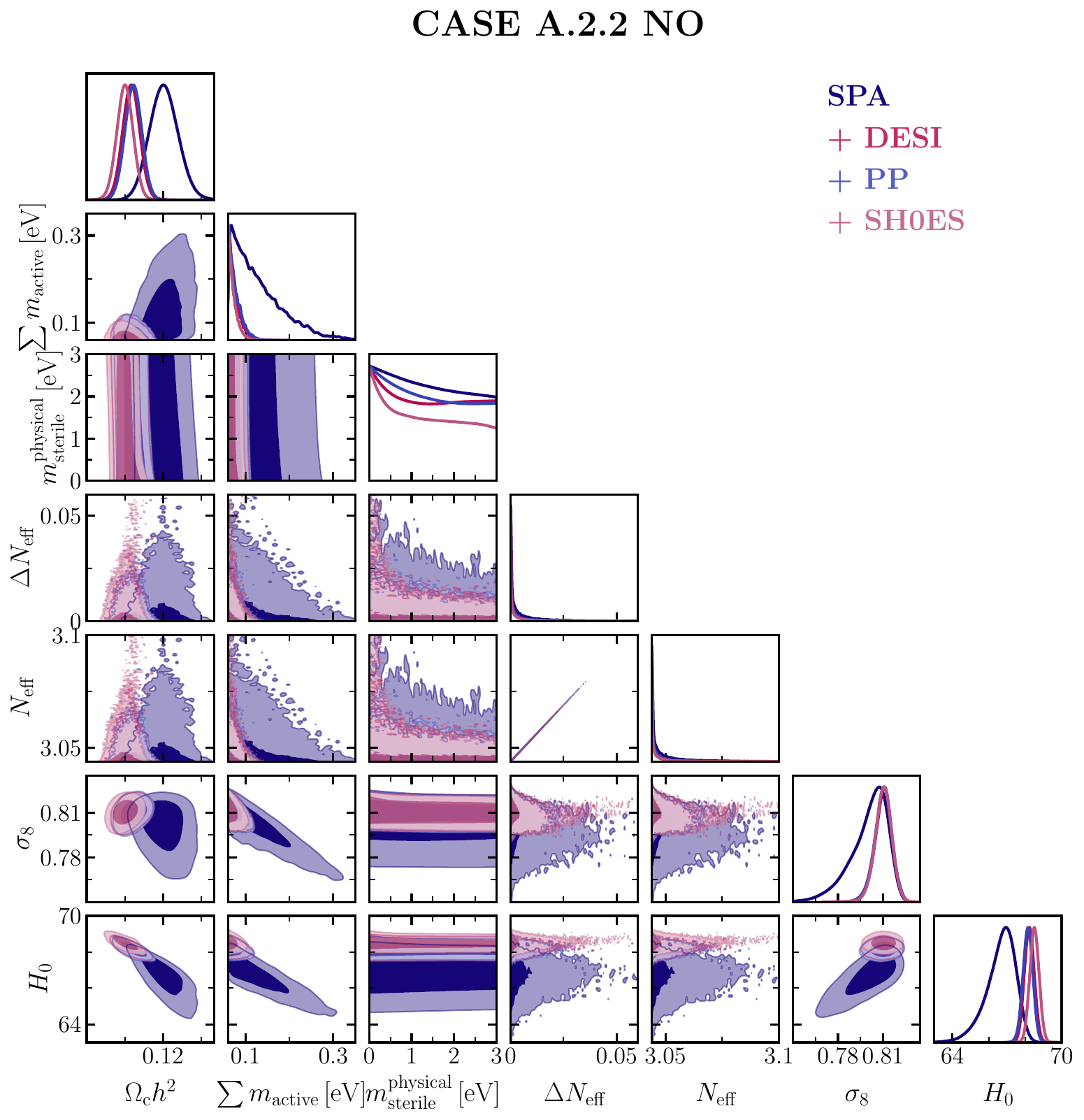}
    \caption{Marginalized posterior distributions and 68\% and 95\% CL contours for selected parameters in Case \textbf{2.2} of Scenario A, assuming NO for the active neutrino mass spectrum.}
    \label{fig:caseA22NO}
\end{figure}

\begin{figure}[htb!]
    \centering
    \includegraphics[width=\linewidth]{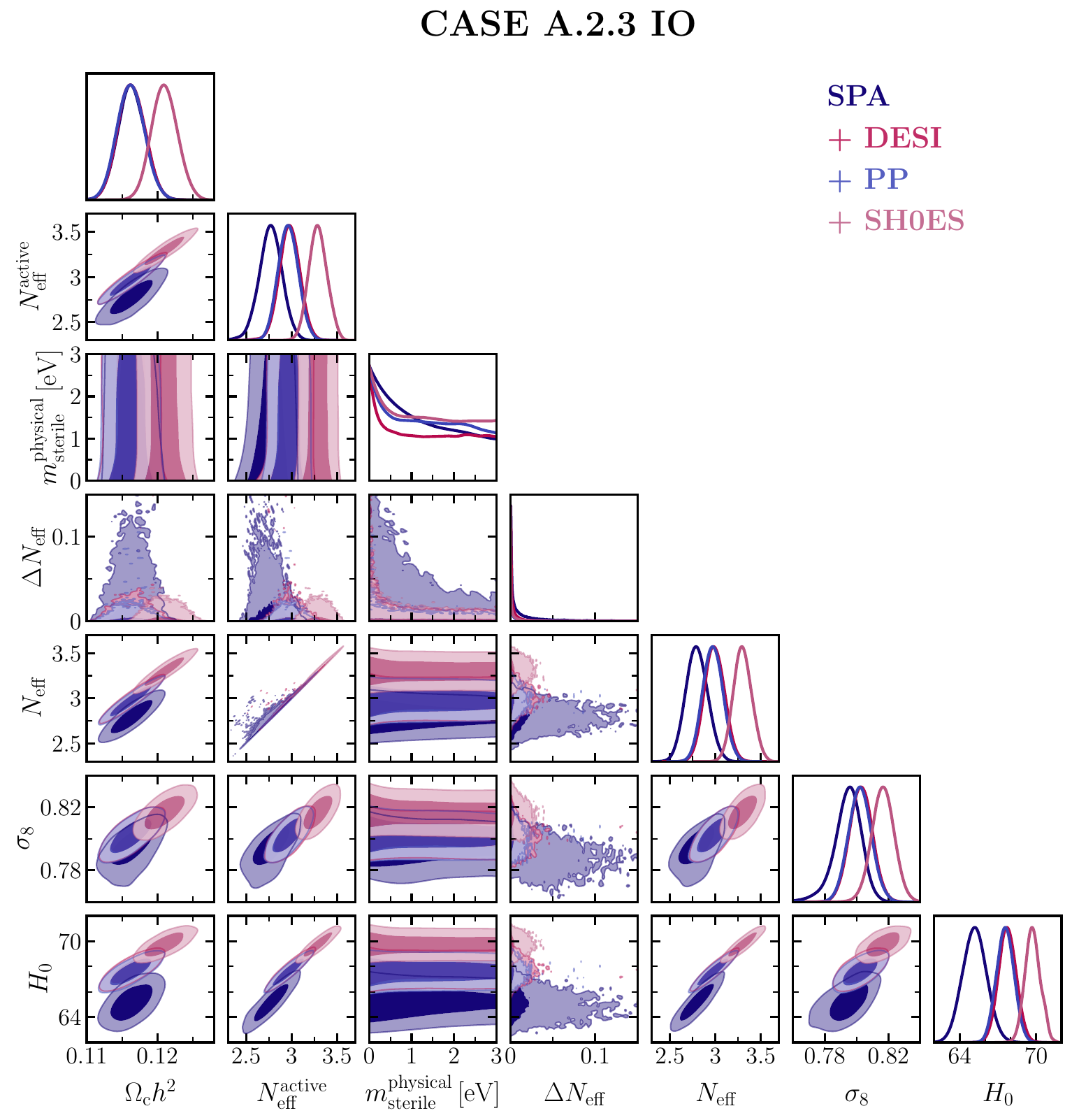}
    \caption{Marginalized posterior distributions and 68\% and 95\% CL contours for selected parameters in Case \textbf{2.3} of Scenario A, assuming IO for the active neutrino mass spectrum.}
    \label{fig:caseA23IO}
\end{figure}

\begin{figure}[htb!]
    \centering
    \includegraphics[width=\linewidth]{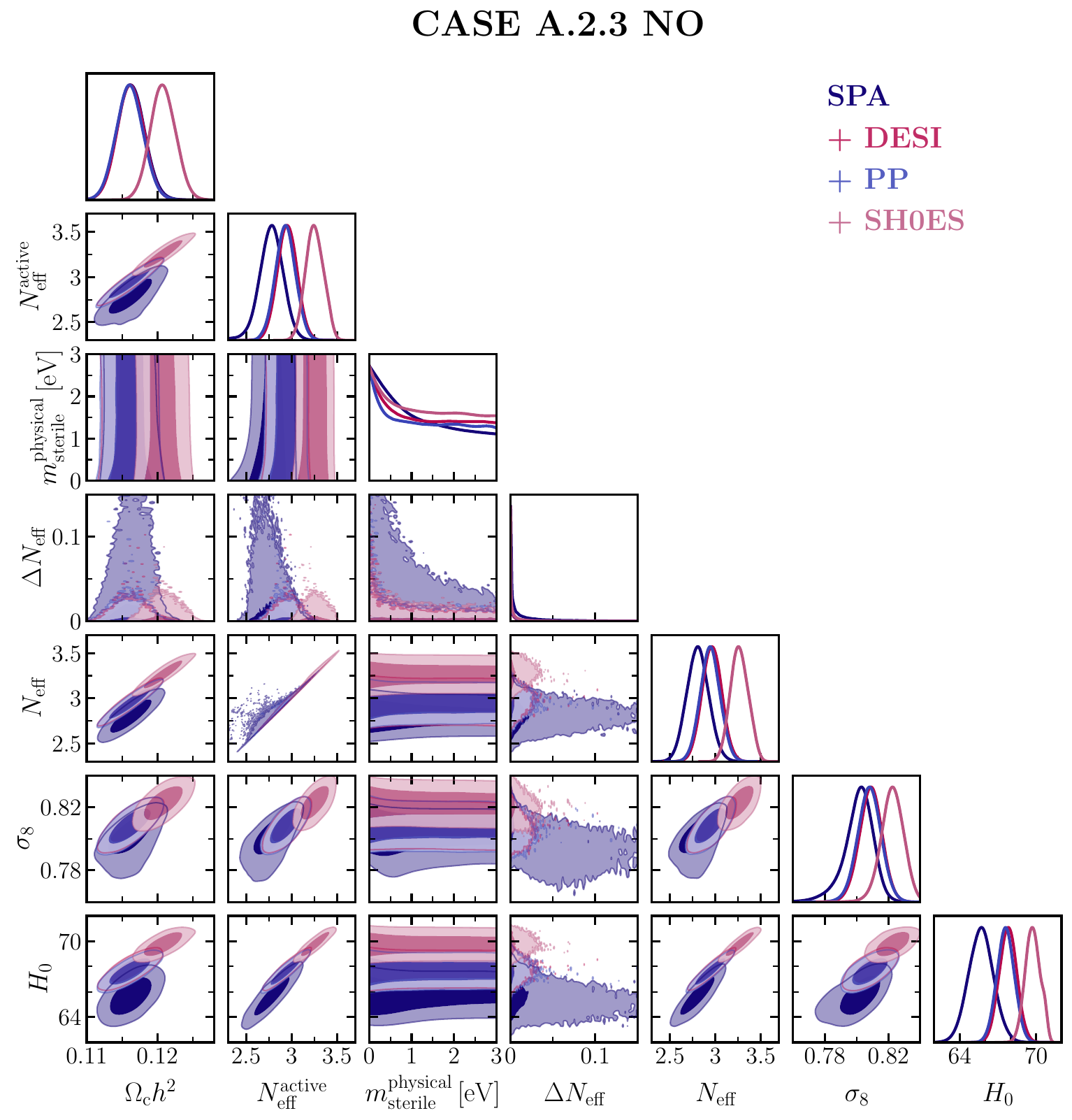}
    \caption{Marginalized posterior distributions and 68\% and 95\% CL contours for selected parameters in Case \textbf{2.3} of Scenario A, assuming NO for the active neutrino mass spectrum.}
    \label{fig:caseA23NO}
\end{figure}

Figures~\ref{fig:caseA11} to~\ref{fig:caseA23NO} and tables~\ref{tab:caseA1} to~\ref{tab:caseA23} show the results for Scenario A in all the cases described in Section~\ref{sec:scenarios}. Unless otherwise specified, all the reported bounds are at the 95\% CL.

\paragraph{Case 1.1: massless active neutrinos, free active radiation.}

While CMB measurements alone give the least restrictive constraints on the sterile sector parameters, $\Delta N_\mathrm{eff}$ and $m_\mathrm{sterile}^\mathrm{eff}$, including DESI BAO data tightens them significantly, with comparatively smaller effects from Pantheon+, with or without the SH0ES calibration. Since $\Delta N_\mathrm{eff}=(T_\mathrm{sterile}/T_\nu)^4$, the small allowed values imply that any thermal sterile state must be significantly colder than the standard neutrino background, disfavoring a fully thermalized sterile species at the standard neutrino temperature, $\Delta N_\mathrm{eff}\simeq1$. The interpretation of these bounds should also account for the temperature prior, which assigns greater weight to small values of $\Delta N_\mathrm{eff}$.

Regarding the active sector, we find that our results for $N_\mathrm{eff}^\mathrm{active}$ are always in reasonable agreement with the standard value $N_\mathrm{eff}^\mathrm{SM}=3.044$, although CMB data alone tend to favor lower values. The addition of SH0ES instead favors a higher value of $N_\mathrm{eff}^\mathrm{active}$, given its positive correlation with $H_0$. The increase in the total $N_\mathrm{eff}$ is primarily due to the active sector, rather than by a larger contribution from the sterile species. Indeed, the constraint on the sterile contribution remains stringent, $\Delta N_\mathrm{eff}<0.0340$.

The $N_\mathrm{eff}^\mathrm{active}$--$H_0$ degeneracy is related to the fact that extra radiation increases $H(z)$ before recombination, reducing the sound horizon and consequently favoring a higher value of $H_0$ at fixed angular acoustic scale. The increase in radiation also shifts matter--radiation equality. To compensate for this effect, $\Omega_\mathrm{c}h^2$ has to increase as well. The increase in $\sigma_8$ that we observe when including SH0ES is partly associated with the larger value of $n_\mathrm{s}$, which, through the enhancement of the primordial power spectrum on small scales, partially compensates for the increased damping relative to the sound horizon due to the extra radiation.

Finally, while the physical mass of the sterile neutrino is always unconstrained within the imposed prior range, the effective mass is constrained to be small, $m_\mathrm{sterile}^\mathrm{eff}<0.144\,\mathrm{eV}$ in the least restrictive case. This is because, even for large physical masses within the adopted prior range, a sufficiently cold relic (i.e., small $\Delta N_\mathrm{eff}$), can have a small effective mass and a negligible contribution to the cosmological energy density.

\paragraph{Case 1.2: massless active neutrinos, fixed active radiation.}

With the active radiation fixed to its standard value, the only possible source of extra radiation is the sterile species, $\Delta N_\mathrm{eff}\geq0$. Combining CMB measurements from {\it Planck}, ACT and SPT, one obtains a value for $N_\mathrm{eff}$ below the standard prediction, $N_\mathrm{eff}=2.81\pm0.12$ at $68\%$~CL~\cite{SPT-3G:2025bzu}. This leaves little room for extra radiation, explaining why the CMB constraints on the sterile abundance are now tighter, since the active sector can no longer compensate for an additional sterile contribution as in the previous case. Indeed, for the same dataset combination (SPA), the upper bound on $\Delta N_\mathrm{eff}$ tightens from 0.116 in Case \textbf{1.1} to 0.0426 in Case \textbf{1.2}.

As in Case \textbf{1.1}, the inclusion of DESI significantly improves the constraints, with relatively small changes upon adding Pantheon+. The inclusion of SH0ES partially reverses this trend for $\Delta N_\mathrm{eff}$, relaxing its upper bound from $0.0254$ to $0.0407$, while slightly tightening the constraint on $m_\mathrm{sterile}^\mathrm{eff}$. Given that $N_\mathrm{eff}\geq3.044$ and that the sterile contribution is tightly constrained, adding SH0ES has a relatively small impact on the remaining posteriors. In general, the allowed range along the $N_\mathrm{eff}$--$H_0$ degeneracy is now reduced. Consequently, the constraints on $H_0$ remain relatively stable across datasets, with little room for alleviating the $H_0$ tension. In particular, adding SH0ES shifts the central value of $H_0$ by only $0.32\,\mathrm{km\,s^{-1}\,Mpc^{-1}}$, compared with $2.1\,\mathrm{km\,s^{-1}\,Mpc^{-1}}$ in Case \textbf{1.1}. The uncertainties on $H_0$ are reduced by a factor of approximately two to three with respect to the previous case.

Interestingly, we find a change in the sign of the correlation in the $\Omega_\mathrm{c}h^2$--$H_0$ plane with respect to Case \textbf{1.1}. When the active radiation density is allowed to vary, an increase in the radiation content favors a corresponding increase in the physical matter density to keep matter--radiation equality approximately fixed. At the same time, the reduction in the sound horizon favors a higher value of $H_0$ to preserve the angular acoustic scale, explaining the positive correlation observed in Case \textbf{1.1}. In the present case, the active radiation density is fixed and the sterile contribution is tightly constrained. Consequently, matter--radiation equality places a tighter constraint on the physical matter density $\Omega_\mathrm{m}h^2$, while the precise measurement of the angular acoustic scale favors the familiar $\Lambda$CDM degeneracy direction, approximately described by $\Omega_\mathrm{m}h^3\simeq\mathrm{const.}$~\cite{Planck:2018vyg}. Along this direction, an increase in $H_0$ is accompanied by a decrease in $\Omega_\mathrm{m}h^2$ and, given the tight constraints on the physical baryon density and the small sterile contribution, in $\Omega_\mathrm{c}h^2$, explaining the negative correlation observed in this case.

\begin{table}[t]
\centering\footnotesize\addtolength{\tabcolsep}{+0.5pt}
\def\arraystretch{1.25}
\resizebox{\textwidth}{!}{
\begin{tabular}{ccccc}
\multicolumn{5}{c}{\textbf{Case \textbf{A.1.1}}} \\ \hline
 & \textbf{SPA} & \textbf{SPA + DESI} & \makecell{\textbf{SPA + DESI +}\\\textbf{PP}} & \makecell{\textbf{SPA + DESI +}\\\textbf{PP + SH0ES}} \\ \hline
{\boldmath$\ln(10^{10} A_\mathrm{s})$} & $3.039^{+0.025}_{-0.023}$ & $3.052^{+0.024}_{-0.022}$ & $3.050^{+0.023}_{-0.022}$ & $3.065^{+0.023}_{-0.021}$\\
{\boldmath$n_\mathrm{s}$} & $0.959\pm0.013$ & $0.968^{+0.011}_{-0.010}$ & $0.967\pm0.010$ & $0.9806^{+0.0091}_{-0.0092}$\\
{\boldmath$100\theta_\mathrm{s}$} & $1.04212^{+0.00065}_{-0.00063}$ & $1.04201^{+0.00064}_{-0.00063}$ & $1.04205^{+0.00063}_{-0.00064}$ & $1.04159^{+0.00077}_{-0.00081}$\\
{\boldmath$\Omega_\mathrm{b} h^2$} & $0.02221^{+0.00029}_{-0.00028}$ & $0.02237\pm0.00025$ & $0.02235\pm0.00025$ & $0.02264\pm0.00022$\\
{\boldmath$\Omega_\mathrm{c} h^2$} & $0.1159\pm0.0038$ & $0.1160^{+0.0038}_{-0.0037}$ & $0.1159\pm0.0037$ & $0.1206^{+0.0035}_{-0.0034}$\\
{\boldmath$\tau_\mathrm{reio}$} & $0.057^{+0.012}_{-0.010}$ & $0.062^{+0.012}_{-0.011}$ & $0.061^{+0.012}_{-0.011}$ & $0.063^{+0.012}_{-0.011}$\\
{\boldmath$m_\mathrm{sterile}^\mathrm{physical}\,[\mathrm{eV}]$} & --- & --- & --- & --- \\
{\boldmath$m_\mathrm{sterile}^\mathrm{eff}\,[\mathrm{eV}]$} & $< 0.144$ & $< 0.0663$ & $< 0.0724$ & $< 0.0879$\\
{\boldmath$T_\mathrm{sterile}$} & $< 0.416$ & $< 0.309$ & $< 0.295$ & $< 0.306$\\
{\boldmath$N_\mathrm{eff}^\mathrm{active}$} & $2.79^{+0.25}_{-0.26}$ & $2.92^{+0.22}_{-0.23}$ & $2.90\pm0.21$ & $3.22^{+0.19}_{-0.18}$\\
{\boldmath$\Delta N_\mathrm{eff}$} & $< 0.116$ & $< 0.0352$ & $< 0.0290$ & $< 0.0340$\\
{\boldmath$N_\mathrm{eff}$} & $2.81^{+0.24}_{-0.23}$ & $2.93^{+0.22}_{-0.21}$ & $2.91\pm0.21$ & $3.23^{+0.19}_{-0.18}$\\
{\boldmath$\Omega_\mathrm{m}$} & $0.316^{+0.017}_{-0.015}$ & $0.3010^{+0.0076}_{-0.0075}$ & $0.3024\pm0.0074$ & $0.2944^{+0.0068}_{-0.0066}$\\
{\boldmath$H_0\,[\mathrm{km\,s^{-1}\,Mpc^{-1}}]$} & $66.2^{+2.0}_{-1.9}$ & $67.9\pm1.4$ & $67.7^{+1.4}_{-1.3}$ & $69.8^{+1.1}_{-1.2}$\\
{\boldmath$\sigma_8$} & $0.810^{+0.019}_{-0.021}$ & $0.817\pm0.015$ & $0.816^{+0.015}_{-0.016}$ & $0.831^{+0.014}_{-0.015}$\\ \hline\hline
\multicolumn{5}{c}{\textbf{Case \textbf{A.1.2}}} \\ \hline
{\boldmath$\ln(10^{10} A_\mathrm{s})$} & $3.052^{+0.022}_{-0.020}$ & $3.057^{+0.022}_{-0.020}$ & $3.056^{+0.022}_{-0.020}$ & $3.059^{+0.022}_{-0.020}$\\
{\boldmath$n_\mathrm{s}$} & $0.9704^{+0.0069}_{-0.0068}$ & $0.9732\pm0.0058$ & $0.9727^{+0.0059}_{-0.0058}$ & $0.9741^{+0.0060}_{-0.0058}$\\
{\boldmath$100\theta_\mathrm{s}$} & $1.04167^{+0.00045}_{-0.00046}$ & $1.04176^{+0.00043}_{-0.00045}$ & $1.04175\pm0.00044$ & $1.04181\pm0.00043$\\
{\boldmath$\Omega_\mathrm{b} h^2$} & $0.02243\pm0.00019$ & $0.02247^{+0.00018}_{-0.00017}$ & $0.02246\pm0.00018$ & $0.02252\pm0.00018$\\
{\boldmath$\Omega_\mathrm{c} h^2$} & $0.1192^{+0.0021}_{-0.0020}$ & $0.1180\pm0.0013$ & $0.1182\pm0.0013$ & $0.1176^{+0.0014}_{-0.0013}$\\
{\boldmath$\tau_\mathrm{reio}$} & $0.059^{+0.012}_{-0.011}$ & $0.062^{+0.012}_{-0.011}$ & $0.061^{+0.012}_{-0.011}$ & $0.063^{+0.012}_{-0.011}$ \\
{\boldmath$m_\mathrm{sterile}^\mathrm{physical}\,[\mathrm{eV}]$} & --- & --- & --- & --- \\
{\boldmath$m_\mathrm{sterile}^\mathrm{eff}\,[\mathrm{eV}]$} & $< 0.131$ & $< 0.0727$ & $< 0.0807$ & $< 0.0722$\\
{\boldmath$T_\mathrm{sterile}$} & $< 0.324$ & $< 0.279$ & $< 0.285$ & $< 0.321$\\
{\boldmath$\Delta N_\mathrm{eff}$} & $< 0.0426$ & $< 0.0233$ & $< 0.0254$ & $< 0.0407$ \\
{\boldmath$N_\mathrm{eff}$} & $< 3.09$ & $< 3.07$ & $< 3.07$ & $< 3.08$ \\
{\boldmath$\Omega_\mathrm{m}$} & $0.306^{+0.013}_{-0.011}$ & $0.2990^{+0.0069}_{-0.0068}$ & $0.3002^{+0.0067}_{-0.0065}$ & $0.2962^{+0.0065}_{-0.0064}$\\
{\boldmath$H_0\,[\mathrm{km\,s^{-1}\,Mpc^{-1}}]$} & $68.08^{+0.83}_{-0.86}$ & $68.59\pm0.52$ & $68.51\pm0.50$ & $68.83^{+0.51}_{-0.50}$\\
{\boldmath$\sigma_8$} & $0.823^{+0.013}_{-0.015}$ & $0.823\pm0.011$ & $0.823\pm0.011$ & $0.822\pm0.011$\\ \hline
\end{tabular}}
\caption{Marginalized 95\% CL constraints on the sampled parameters and selected derived parameters for Case \textbf{1.1} and Case \textbf{1.2} of Scenario A. Temperatures are expressed in units of $T_\gamma$. The symbol `---' denotes the absence of a 95\% CL bound within the adopted prior range.}
\label{tab:caseA1}
\end{table}

\paragraph{Case 2.1: massive active neutrinos, free active radiation.}

Allowing the active neutrinos to have non-zero masses introduces an additional degeneracy among the cosmological parameters, specifically in the $\sum m_\mathrm{active}$--$H_0$ plane, which can be significantly reduced by including DESI. This is particularly evident when considering the sum of the active neutrino masses, for which the upper bounds improve by approximately $2$--$2.6$ for IO and NO, respectively, when considering SPA + DESI rather than SPA alone. Specifically, $\sum m_\mathrm{active}<0.288\to0.134$\,eV for IO and $\sum m_\mathrm{active}<0.268\to0.102$\,eV for NO. The degeneracy between the active neutrino mass sum and $H_0$ allows for lower values of $H_0$ in the CMB-only case than in the massless active neutrino cases. A larger $\sum m_\mathrm{active}$ increases the late time matter density and modifies the expansion history, which can be compensated by a lower $H_0$ to keep $\theta_\mathrm{s}$ fixed.

Massive neutrinos also affect the growth of cosmological perturbations. The free-streaming suppression of the matter power spectrum, due to their large thermal velocities, contributes to the lower value of $\sigma_8$. This suppression can be partially compensated by an increase in $\ln(10^{10}A_\mathrm{s})$, accompanied by an increase in $\tau_\mathrm{reio}$ to preserve the combination $A_\mathrm{s}e^{-2\tau_\mathrm{reio}}$, which is tightly constrained by the high-multipole CMB power spectra.

The inclusion of SH0ES has the same effect described in Case \textbf{1.1} regarding the active sector contribution to the total $N_\mathrm{eff}$, leading to a slightly higher value of $T_\mathrm{active}$ than the standard value adopted in \texttt{CLASS}, $T_\mathrm{active}/T_\gamma=0.71611$. The opposite behavior is observed when considering CMB measurements alone, for which we find a lower value of $T_\mathrm{active}$. While the standard value lies at the upper edge of the 95\% CL interval for CMB measurements alone, it lies outside the 95\% CL intervals for both mass orderings when SH0ES is included. Conversely, both SPA + DESI and SPA + DESI + PP are fully consistent with the standard value. This suggests that the shifts in the active radiation density are driven primarily by the different observational preferences of the datasets, rather than by robust evidence for a non-standard active neutrino sector.

To conclude, the constraints on the sterile neutrino sector remain comparable to those of Case \textbf{1.1} and become somewhat tighter when DESI is included. In particular, for SPA + DESI, we obtain $\Delta N_\mathrm{eff}<0.0226$ ($0.0268$) and $m_\mathrm{sterile}^\mathrm{eff}<0.0462$\,eV ($0.0556$\,eV) for IO (NO), compared with $\Delta N_\mathrm{eff}<0.0352$ and $m_\mathrm{sterile}^\mathrm{eff}<0.0663\,\mathrm{eV}$ in Case \textbf{1.1}. Allowing the active neutrino masses to vary does not substantially weaken the cosmological constraints on additional sterile radiation.

\begin{table}[thb!]
\centering\footnotesize\addtolength{\tabcolsep}{+0.5pt}
\def\arraystretch{1.25}
\resizebox{\textwidth}{!}{
\begin{tabular}{ccccc}
\multicolumn{5}{c}{\textbf{Case \textbf{A.2.1} IO}} \\ \hline
 & \textbf{SPA} & \textbf{SPA + DESI} & \makecell{\textbf{SPA + DESI +}\\\textbf{PP}} & \makecell{\textbf{SPA + DESI +}\\\textbf{PP + SH0ES}} \\
\hline
{\boldmath$\ln(10^{10} A_\mathrm{s})$} & $3.047^{+0.027}_{-0.025}$ & $3.068^{+0.026}_{-0.024}$ & $3.067^{+0.026}_{-0.024}$ & $3.084^{+0.026}_{-0.024}$\\
{\boldmath$n_\mathrm{s}$} & $0.955\pm0.013$ & $0.973\pm0.011$ & $0.972^{+0.010}_{-0.011}$ & $0.9860^{+0.0095}_{-0.0092}$\\
{\boldmath$100\theta_\mathrm{s}$} & $1.04210^{+0.00064}_{-0.00063}$ & $1.04194^{+0.00063}_{-0.00062}$ & $1.04195^{+0.00062}_{-0.00061}$ & $1.04149^{+0.00073}_{-0.00078}$\\
{\boldmath$\Omega_\mathrm{b} h^2$} & $0.02214\pm0.00029$ & $0.02245\pm0.00025$ & $0.02243\pm0.00025$ & $0.02273^{+0.00023}_{-0.00022}$\\
{\boldmath$\Omega_\mathrm{c} h^2$} & $0.1167^{+0.0039}_{-0.0037}$ & $0.1164^{+0.0038}_{-0.0037}$ & $0.1163^{+0.0038}_{-0.0037}$ & $0.1211^{+0.0037}_{-0.0035}$\\
{\boldmath$\tau_\mathrm{reio}$} & $0.059^{+0.012}_{-0.011}$ & $0.068^{+0.013}_{-0.012}$ & $0.067^{+0.013}_{-0.012}$ & $0.070^{+0.014}_{-0.012}$\\
{\boldmath$\sum m_\mathrm{active}\,[\mathrm{eV}]$} & $< 0.288$ & $< 0.134$ & $< 0.136$ & $< 0.135$\\
{\boldmath$m_\mathrm{sterile}^\mathrm{physical}\,[\mathrm{eV}]$} & --- & --- & --- & --- \\
{\boldmath$m_\mathrm{sterile}^\mathrm{eff}\,[\mathrm{eV}]$} & $< 0.124$ & $< 0.0462$ & $< 0.0496$ & $< 0.0572$\\
{\boldmath$T_{\mathrm{active}}$} & $0.699\pm0.017$ & $0.713\pm0.013$ & $0.712\pm0.013$ & $0.731\pm0.011$\\
{\boldmath$T_{\mathrm{sterile}}$} & $< 0.445$ & $< 0.277$ & $< 0.265$ & $< 0.282$\\
{\boldmath$N_\mathrm{eff}^\mathrm{active}$} & $2.76\pm0.27$ & $2.99\pm0.22$ & $2.98^{+0.22}_{-0.21}$ & $3.30^{+0.20}_{-0.19}$\\
{\boldmath$\Delta N_\mathrm{eff}$} & $< 0.150$ & $< 0.0226$ & $< 0.0189$ & $< 0.0243$\\
{\boldmath$N_\mathrm{eff}$} & $2.79^{+0.24}_{-0.23}$ & $2.99\pm0.22$ & $2.98^{+0.22}_{-0.21}$ & $3.31^{+0.20}_{-0.19}$\\
{\boldmath$\Omega_\mathrm{m}$} & $0.341^{+0.026}_{-0.023}$ & $0.3055^{+0.0078}_{-0.0076}$ & $0.3068^{+0.0077}_{-0.0075}$ & $0.2987^{+0.0068}_{-0.0067}$\\
{\boldmath$H_0\,[\mathrm{km\,s^{-1}\,Mpc^{-1}}]$} & $64.3^{+2.2}_{-2.4}$ & $67.7\pm1.4$ & $67.6^{+1.4}_{-1.3}$ & $69.7\pm1.2$\\
{\boldmath$\sigma_8$} & $0.781^{+0.024}_{-0.028}$ & $0.801^{+0.014}_{-0.015}$ & $0.800\pm0.014$ & $0.815^{+0.014}_{-0.015}$\\
\hline
\hline
\multicolumn{5}{c}{\textbf{Case \textbf{A.2.1} NO}} \\ \hline
{\boldmath$\ln(10^{10} A_\mathrm{s})$} & $3.045^{+0.027}_{-0.025}$ & $3.062^{+0.025}_{-0.023}$ & $3.060^{+0.025}_{-0.023}$ & $3.076^{+0.025}_{-0.023}$\\
{\boldmath$n_\mathrm{s}$} & $0.956\pm0.013$ & $0.971\pm0.011$ & $0.970^{+0.010}_{-0.011}$ & $0.9841^{+0.0094}_{-0.0093}$\\
{\boldmath$100\theta_\mathrm{s}$} & $1.04210^{+0.00064}_{-0.00063}$ & $1.04196\pm0.00062$ & $1.04198^{+0.00064}_{-0.00063}$ & $1.04151^{+0.00068}_{-0.00075}$\\
{\boldmath$\Omega_\mathrm{b} h^2$} & $0.02215\pm0.00029$ & $0.02243\pm0.00025$ & $0.02240\pm0.00025$ & $0.02270\pm0.00023$\\
{\boldmath$\Omega_\mathrm{c} h^2$} & $0.1166^{+0.0039}_{-0.0037}$ & $0.1163^{+0.0038}_{-0.0037}$ & $0.1162\pm0.0038$ & $0.1209^{+0.0036}_{-0.0035}$\\
{\boldmath$\tau_\mathrm{reio}$} & $0.058^{+0.012}_{-0.011}$ & $0.065^{+0.013}_{-0.011}$ & $0.065^{+0.013}_{-0.011}$ & $0.067^{+0.013}_{-0.012}$\\
{\boldmath$\sum m_\mathrm{active}\,[\mathrm{eV}]$} & $< 0.268$ & $< 0.102$ & $< 0.105$ & $< 0.104$\\
{\boldmath$m_\mathrm{sterile}^\mathrm{physical}\,[\mathrm{eV}]$} & --- & --- & --- & --- \\
{\boldmath$m_\mathrm{sterile}^\mathrm{eff}\,[\mathrm{eV}]$} & $< 0.134$ & $< 0.0556$ & $< 0.0587$ & $< 0.0658$\\
{\boldmath$T_{\mathrm{active}}$} & $0.699\pm0.017$ & $0.711\pm0.013$ & $0.711\pm0.013$ & $0.729\pm0.011$\\
{\boldmath$T_{\mathrm{sterile}}$} & $< 0.441$ & $< 0.289$ & $< 0.268$ & $< 0.287$\\
{\boldmath$N_\mathrm{eff}^\mathrm{active}$} & $2.76^{+0.28}_{-0.27}$ & $2.96\pm0.22$ & $2.95\pm0.22$ & $3.27^{+0.20}_{-0.19}$\\
{\boldmath$\Delta N_\mathrm{eff}$} & $< 0.145$ & $< 0.0268$ & $< 0.0198$ & $< 0.0260$\\
{\boldmath$N_\mathrm{eff}$} & $2.79^{+0.24}_{-0.23}$ & $2.97^{+0.22}_{-0.21}$ & $2.96\pm0.22$ & $3.28^{+0.20}_{-0.19}$\\
{\boldmath$\Omega_\mathrm{m}$} & $0.336^{+0.027}_{-0.024}$ & $0.3040^{+0.0078}_{-0.0077}$ & $0.3052^{+0.0077}_{-0.0074}$ & $0.2973^{+0.0069}_{-0.0067}$\\
{\boldmath$H_0\,[\mathrm{km\,s^{-1}\,Mpc^{-1}}]$} & $64.7^{+2.3}_{-2.6}$ & $67.8^{+1.4}_{-1.3}$ & $67.6^{+1.3}_{-1.4}$ & $69.8^{+1.1}_{-1.2}$\\
{\boldmath$\sigma_8$} & $0.787^{+0.026}_{-0.030}$ & $0.807\pm0.015$ & $0.806^{+0.015}_{-0.016}$ & $0.820^{+0.014}_{-0.015}$\\
\hline
\end{tabular}}
\caption{Marginalized 95\% CL constraints on the full set of parameters sampled in the MCMC for Case \textbf{2.1} of Scenario A, assuming both the IO and NO cases. We also present constraints on selected derived parameters of interest. Temperatures are expressed in units of $T_\gamma$. The symbol `---' denotes the absence of a 95\% CL bound within the adopted prior range.}
\label{tab:caseA21}
\end{table}

\paragraph{Case 2.2: massive active neutrinos, fixed active radiation.}

As in the massless case, fixing the active radiation contribution generally leads to tighter constraints on the sterile abundance. In particular, this case provides the strongest constraints on $N_\mathrm{eff}$, reaching $N_\mathrm{eff}<3.06$, allowing little room for additional radiation components given that $N_\mathrm{eff}\geq3.044$. For SPA + DESI, we obtain $\Delta N_\mathrm{eff}<0.0166$ ($0.0184$) for IO (NO), with the most stringent bound, $\Delta N_\mathrm{eff}<0.0165$, obtained for SPA + DESI + PP assuming IO.
 
Including SH0ES has a limited impact on $H_0$ in this case, as previously seen in Case \textbf{1.2}. Since the active radiation contribution is fixed and the sterile contribution is tightly constrained, there is little freedom to accommodate a larger value of $H_0$ through the $N_\mathrm{eff}$--$H_0$ degeneracy. An important remaining degeneracy is that between $H_0$ and $\sum m_\mathrm{active}$, which is significantly reduced after adding DESI data. The inclusion of DESI shifts the posterior towards lower values of $\Omega_\mathrm{m}$ and $\Omega_\mathrm{c}h^2$ and higher values of $H_0$, consistent with the negative correlation in the $\Omega_\mathrm{c}h^2$--$H_0$ plane, as discussed in Case \textbf{1.2}. As a consequence, the SH0ES calibration has little room to further increase $H_0$, shifting its central value by only $0.36\,\mathrm{km\,s^{-1}\,Mpc^{-1}}$ for both mass orderings, compared with $2.1$--$2.2\,\mathrm{km\,s^{-1}\,Mpc^{-1}}$ in Case \textbf{2.1}.

Overall, while the constraints on the sterile abundance are sensitive to whether the active radiation contribution is fixed or free, as already highlighted in the massless active neutrino case, the bounds on the sum of the active neutrino masses have a very weak dependence on this assumption. For instance, for SPA + DESI, fixing the active radiation contribution changes the upper bounds on $\sum m_\mathrm{active}$ from $0.134$ to $0.136\,\mathrm{eV}$ for IO and from $0.102$ to $0.103\,\mathrm{eV}$ for NO. This is consistent with the fact that, when the active neutrino temperature is allowed to vary in Case \textbf{2.1}, the inclusion of DESI favors values close to the standard temperature, leaving little room for a substantial reduction in the active neutrino number density.

\begin{table}[t]
\centering\footnotesize\addtolength{\tabcolsep}{+0.5pt}
\def\arraystretch{1.25}
\resizebox{\textwidth}{!}{
\begin{tabular}{ccccc}
\multicolumn{5}{c}{\textbf{Case \textbf{A.2.2} IO}} \\ \hline
 & \textbf{SPA} & \textbf{SPA + DESI} & \makecell{\textbf{SPA + DESI +}\\\textbf{PP}} & \makecell{\textbf{SPA + DESI +}\\\textbf{PP + SH0ES}} \\
\hline
{\boldmath$\ln(10^{10} A_\mathrm{s})$} & $3.061^{+0.024}_{-0.022}$ & $3.071^{+0.024}_{-0.022}$ & $3.070^{+0.024}_{-0.022}$ & $3.074^{+0.025}_{-0.023}$\\
{\boldmath$n_\mathrm{s}$} & $0.9681^{+0.0070}_{-0.0071}$ & $0.9751\pm0.0058$ & $0.9745^{+0.0058}_{-0.0059}$ & $0.9762^{+0.0059}_{-0.0058}$\\
{\boldmath$100\theta_\mathrm{s}$} & $1.04161^{+0.00046}_{-0.00047}$ & $1.04183^{+0.00043}_{-0.00044}$ & $1.04182^{+0.00044}_{-0.00045}$ & $1.04189\pm0.00044$\\
{\boldmath$\Omega_\mathrm{b} h^2$} & $0.02238^{+0.00020}_{-0.00019}$ & $0.02249\pm0.00018$ & $0.02249\pm0.00018$ & $0.02254\pm0.00018$\\
{\boldmath$\Omega_\mathrm{c} h^2$} & $0.1203^{+0.0023}_{-0.0022}$ & $0.1172\pm0.0013$ & $0.1173\pm0.0013$ & $0.1166\pm0.0013$\\
{\boldmath$\tau_\mathrm{reio}$} & $0.061^{+0.013}_{-0.011}$ & $0.068^{+0.013}_{-0.012}$ & $0.067^{+0.013}_{-0.012}$ & $0.070^{+0.014}_{-0.012}$\\
{\boldmath$\sum m_\mathrm{active}\,[\mathrm{eV}]$} & $< 0.274$ & $< 0.136$ & $< 0.136$ & $< 0.128$\\
{\boldmath$m_\mathrm{sterile}^\mathrm{physical}\,[\mathrm{eV}]$} & --- & --- & --- & --- \\
{\boldmath$m_\mathrm{sterile}^\mathrm{eff}\,[\mathrm{eV}]$} & $< 0.105$ & $< 0.0491$ & $< 0.0531$ & $< 0.0489$ \\
{\boldmath$T_{\mathrm{sterile}}$} & $< 0.304$ & $< 0.256$ & $< 0.256$ & $< 0.286$\\
{\boldmath$\Delta N_\mathrm{eff}$} & $< 0.0330$ & $< 0.0166$ & $< 0.0165$ & $< 0.0258$\\
{\boldmath$N_\mathrm{eff}$} & $< 3.08$ & $< 3.06$ & $< 3.06$ & $< 3.07$\\
{\boldmath$\Omega_\mathrm{m}$} & $0.330^{+0.023}_{-0.019}$ & $0.3047^{+0.0070}_{-0.0071}$ & $0.3057^{+0.0070}_{-0.0069}$ & $0.3011^{+0.0066}_{-0.0065}$\\
{\boldmath$H_0\,[\mathrm{km\,s^{-1}\,Mpc^{-1}}]$} & $66.2^{+1.4}_{-1.6}$ & $68.02^{+0.54}_{-0.53}$ & $67.95^{+0.52}_{-0.51}$ & $68.31^{+0.50}_{-0.49}$\\
{\boldmath$\sigma_8$} & $0.794^{+0.020}_{-0.025}$ & $0.803^{+0.011}_{-0.012}$ & $0.803^{+0.011}_{-0.012}$ & $0.803\pm0.011$\\
\hline
\hline
\multicolumn{5}{c}{\textbf{Case \textbf{A.2.2} NO}} \\ \hline
{\boldmath$\ln(10^{10} A_\mathrm{s})$} & $3.059^{+0.024}_{-0.021}$ & $3.065^{+0.024}_{-0.022}$ & $3.065^{+0.024}_{-0.021}$ & $3.068^{+0.024}_{-0.022}$\\
{\boldmath$n_\mathrm{s}$} & $0.9686^{+0.0072}_{-0.0070}$ & $0.9743^{+0.0056}_{-0.0057}$ & $0.9739^{+0.0057}_{-0.0058}$ & $0.9753\pm0.0059$\\
{\boldmath$100\theta_\mathrm{s}$} & $1.04162^{+0.00046}_{-0.00047}$ & $1.04180^{+0.00043}_{-0.00045}$ & $1.04179\pm0.00045$ & $1.04185^{+0.00044}_{-0.00045}$\\
{\boldmath$\Omega_\mathrm{b} h^2$} & $0.02239\pm0.00020$ & $0.02249\pm0.00018$ & $0.02248\pm0.00018$ & $0.02254\pm0.00018$\\
{\boldmath$\Omega_\mathrm{c} h^2$} & $0.1201^{+0.0023}_{-0.0021}$ & $0.1175\pm0.0013$ & $0.1177\pm0.0013$ & $0.1170\pm0.0013$\\
{\boldmath$\tau_\mathrm{reio}$} & $0.060^{+0.013}_{-0.011}$ & $0.066^{+0.013}_{-0.012}$ & $0.065^{+0.013}_{-0.012}$ & $0.067^{+0.013}_{-0.012}$\\
{\boldmath$\sum m_\mathrm{active}\,[\mathrm{eV}]$} & $< 0.246$ & $< 0.103$ & $< 0.106$ & $< 0.0943$\\
{\boldmath$m_\mathrm{sterile}^\mathrm{physical}\,[\mathrm{eV}]$} & --- & --- & --- & --- \\
{\boldmath$m_\mathrm{sterile}^\mathrm{eff}\,[\mathrm{eV}]$} & $< 0.0995$ & $< 0.0556$ & $< 0.0593$ & $< 0.0561$\\
{\boldmath$T_{\mathrm{sterile}}$} & $< 0.304$ & $< 0.263$ & $< 0.266$ & $< 0.285$\\
{\boldmath$\Delta N_\mathrm{eff}$} & $< 0.0330$ & $< 0.0184$ & $< 0.0192$ & $< 0.0255$\\
{\boldmath$N_\mathrm{eff}$} & $< 3.08$ & $< 3.06$ & $< 3.06$ & $< 3.07$ \\
{\boldmath$\Omega_\mathrm{m}$} & $0.325^{+0.023}_{-0.020}$ & $0.3028^{+0.0069}_{-0.0068}$ & $0.3039^{+0.0071}_{-0.0067}$ & $0.2993^{+0.0066}_{-0.0065}$\\
{\boldmath$H_0\,[\mathrm{km\,s^{-1}\,Mpc^{-1}}]$} & $66.6^{+1.4}_{-1.7}$ & $68.22^{+0.53}_{-0.52}$ & $68.14^{+0.52}_{-0.55}$ & $68.50\pm0.50$\\
{\boldmath$\sigma_8$} & $0.801^{+0.020}_{-0.026}$ & $0.810^{+0.011}_{-0.012}$ & $0.810\pm0.012$ & $0.810^{+0.011}_{-0.012}$\\
\hline
\end{tabular}}
\caption{Marginalized 95\% CL constraints on the full set of parameters sampled in the MCMC for Case \textbf{2.2} of Scenario A, assuming both IO and NO cases. We also present constraints on selected derived parameters of interest. Temperatures are expressed in units of $T_\gamma$. The symbol `---' denotes the absence of a 95\% CL bound within the adopted prior range.}
\label{tab:caseA22}
\end{table}

\paragraph{Case 2.3: Massive active neutrinos, fixed active mass.}

Comparing these results with those obtained in Case \textbf{2.1}, we find that allowing $\sum m_\mathrm{active}$ to vary or keeping it fixed has little impact on the constraints derived for the parameters of the sterile sector, as the results obtained in this case ($\sum m_\mathrm{active}$ fixed) are consistent with those obtained in Case \textbf{2.1} ($\sum m_\mathrm{active}$ free).

As in Case \textbf{1.1} and Case \textbf{2.1}, we recover the positive correlation between $H_0$ and $\Omega_\mathrm{c}h^2$, since the active radiation is again allowed to vary. The $H_0$ and $\sigma_8$ values are slightly higher than in Case \textbf{2.1} for CMB measurements alone, while the differences become much smaller once DESI is included. This can be understood in terms of the degeneracy between $\sum m_\mathrm{active}$ and the other parameters. When the neutrino masses are allowed to vary, compensations along the degeneracy directions are possible. Fixing the mass sum to its minimum value therefore favors a higher value of $H_0$, due to their anti-correlation, and an increase in $\sigma_8$, due to a reduced suppression of the growth of structure.

\begin{table}[t]
\centering\footnotesize\addtolength{\tabcolsep}{+0.5pt}
\def\arraystretch{1.25}
\resizebox{\textwidth}{!}{
\begin{tabular}{ccccc}
\multicolumn{5}{c}{\textbf{Case \textbf{A.2.3} IO}} \\ \hline
 & \textbf{SPA} & \textbf{SPA + DESI} & \makecell{\textbf{SPA + DESI +}\\\textbf{PP}} & \makecell{\textbf{SPA + DESI +}\\\textbf{PP + SH0ES}} \\
\hline
{\boldmath$\ln(10^{10} A_\mathrm{s})$} & $3.043^{+0.025}_{-0.023}$ & $3.066^{+0.025}_{-0.024}$ & $3.065^{+0.025}_{-0.023}$ & $3.081^{+0.025}_{-0.023}$\\
{\boldmath$n_\mathrm{s}$} & $0.957\pm0.013$ & $0.972\pm0.010$ & $0.971^{+0.011}_{-0.010}$ & $0.9855^{+0.0096}_{-0.0093}$\\
{\boldmath$100\theta_\mathrm{s}$} & $1.04210^{+0.00064}_{-0.00063}$ & $1.04194^{+0.00062}_{-0.00061}$ & $1.04197\pm0.00062$ & $1.04151^{+0.00075}_{-0.00080}$\\
{\boldmath$\Omega_\mathrm{b} h^2$} & $0.02217^{+0.00029}_{-0.00028}$ & $0.02245\pm0.00025$ & $0.02243^{+0.00025}_{-0.00026}$ & $0.02272\pm0.00023$\\
{\boldmath$\Omega_\mathrm{c} h^2$} & $0.1163^{+0.0038}_{-0.0037}$ & $0.1164^{+0.0038}_{-0.0036}$ & $0.1162^{+0.0039}_{-0.0037}$ & $0.1210^{+0.0037}_{-0.0035}$\\
{\boldmath$\tau_\mathrm{reio}$} & $0.058^{+0.012}_{-0.011}$ & $0.067^{+0.013}_{-0.012}$ & $0.066^{+0.012}_{-0.011}$ & $0.069^{+0.013}_{-0.012}$\\
{\boldmath$m_\mathrm{sterile}^\mathrm{physical}\,[\mathrm{eV}]$} & --- & --- & --- & --- \\
{\boldmath$m_\mathrm{sterile}^\mathrm{eff}\,[\mathrm{eV}]$} & $< 0.126$ & $< 0.0528$ & $< 0.0498$ & $< 0.0622$\\
{\boldmath$T_{\mathrm{active}}$} & $0.699^{+0.015}_{-0.016}$ & $0.712^{+0.013}_{-0.014}$ & $0.712\pm0.013$ & $0.730\pm0.011$\\
{\boldmath$T_{\mathrm{sterile}}$} & $< 0.411$ & $< 0.293$ & $< 0.267$ & $< 0.279$\\
{\boldmath$N_\mathrm{eff}^\mathrm{active}$} & $2.77\pm0.25$ & $2.98\pm0.22$ & $2.96^{+0.22}_{-0.21}$ & $3.29^{+0.20}_{-0.19}$\\
{\boldmath$\Delta N_\mathrm{eff}$} & $< 0.110$ & $< 0.0286$ & $< 0.0197$ & $< 0.0234$ \\
{\boldmath$N_\mathrm{eff}$} & $2.80^{+0.24}_{-0.23}$ & $2.99^{+0.22}_{-0.21}$ & $2.97^{+0.22}_{-0.21}$ & $3.30^{+0.20}_{-0.19}$\\
{\boldmath$\Omega_\mathrm{m}$} & $0.329^{+0.017}_{-0.015}$ & $0.3050^{+0.0076}_{-0.0075}$ & $0.3062^{+0.0074}_{-0.0073}$ & $0.2982^{+0.0068}_{-0.0067}$\\
{\boldmath$H_0\,[\mathrm{km\,s^{-1}\,Mpc^{-1}}]$} & $65.2^{+1.9}_{-1.8}$ & $67.8\pm1.4$ & $67.6^{+1.4}_{-1.3}$ & $69.7\pm1.2$\\
{\boldmath$\sigma_8$} & $0.794^{+0.017}_{-0.018}$ & $0.803\pm0.014$ & $0.802\pm0.014$ & $0.817\pm0.014$\\
\hline
\hline
\multicolumn{5}{c}{\textbf{Case \textbf{A.2.3} NO}} \\ \hline
{\boldmath$\ln(10^{10} A_\mathrm{s})$} & $3.041^{+0.025}_{-0.023}$ & $3.059^{+0.024}_{-0.022}$ & $3.058^{+0.025}_{-0.023}$ & $3.073^{+0.024}_{-0.022}$\\
{\boldmath$n_\mathrm{s}$} & $0.958\pm0.013$ & $0.970\pm0.010$ & $0.969\pm0.010$ & $0.9831^{+0.0090}_{-0.0091}$\\
{\boldmath$100\theta_\mathrm{s}$} & $1.04210\pm0.00065$ & $1.04197^{+0.00063}_{-0.00060}$ & $1.04200\pm0.00062$ & $1.04151^{+0.00067}_{-0.00071}$\\
{\boldmath$\Omega_\mathrm{b} h^2$} & $0.02219^{+0.00029}_{-0.00028}$ & $0.02241^{+0.00024}_{-0.00025}$ & $0.02239\pm0.00025$ & $0.02268\pm0.00022$\\
{\boldmath$\Omega_\mathrm{c} h^2$} & $0.1163^{+0.0038}_{-0.0037}$ & $0.1162\pm0.0037$ & $0.1161^{+0.0038}_{-0.0037}$ & $0.1208\pm0.0035$\\
{\boldmath$\tau_\mathrm{reio}$} & $0.057^{+0.012}_{-0.011}$ & $0.064^{+0.013}_{-0.011}$ & $0.064^{+0.012}_{-0.011}$ & $0.066^{+0.013}_{-0.012}$\\
{\boldmath$m_\mathrm{sterile}^\mathrm{physical}\,[\mathrm{eV}]$} & --- & --- & --- & --- \\
{\boldmath$m_\mathrm{sterile}^\mathrm{eff}\,[\mathrm{eV}]$} & $< 0.137$ & $< 0.0558$ & $< 0.0593$ & $< 0.0696$\\
{\boldmath$T_{\mathrm{active}}$} & $0.700\pm0.017$ & $0.711\pm0.013$ & $0.710\pm0.013$ & $0.728^{+0.010}_{-0.011}$\\
{\boldmath$T_{\mathrm{sterile}}$} & $< 0.439$ & $< 0.279$ & $< 0.289$ & $< 0.291$\\
{\boldmath$N_\mathrm{eff}^\mathrm{active}$} & $2.78^{+0.27}_{-0.26}$ & $2.95\pm0.21$ & $2.93^{+0.22}_{-0.21}$ & $3.25\pm0.19$\\
{\boldmath$\Delta N_\mathrm{eff}$} & $< 0.143$ & $< 0.0235$ & $< 0.0268$ & $< 0.0276$\\
{\boldmath$N_\mathrm{eff}$} & $2.81^{+0.24}_{-0.23}$ & $2.96\pm0.21$ & $2.94^{+0.22}_{-0.21}$ & $3.26\pm0.19$\\
{\boldmath$\Omega_\mathrm{m}$} & $0.323^{+0.017}_{-0.016}$ & $0.3033\pm0.0074$ & $0.3046^{+0.0076}_{-0.0073}$ & $0.2967^{+0.0068}_{-0.0066}$\\
{\boldmath$H_0\,[\mathrm{km\,s^{-1}\,Mpc^{-1}}]$} & $65.7\pm1.9$ & $67.8^{+1.4}_{-1.3}$ & $67.6\pm1.3$ & $69.7^{+1.2}_{-1.1}$\\
{\boldmath$\sigma_8$} & $0.801^{+0.018}_{-0.020}$ & $0.809\pm0.014$ & $0.808^{+0.014}_{-0.015}$ & $0.822^{+0.014}_{-0.015}$\\
\hline
\end{tabular}}
\caption{Marginalized 95\% CL constraints on the full set of parameters sampled in the MCMC for Case \textbf{2.3} of Scenario A, assuming both IO and NO cases. We also present constraints on selected derived parameters of interest. Temperatures are expressed in units of $T_\gamma$. The symbol `---' denotes the absence of a 95\% CL bound within the adopted prior range.}
\label{tab:caseA23}
\end{table}

\paragraph{Summary of Scenario A.}

We find no evidence for a thermal sterile neutrino across all the cases considered in this scenario, with the least restrictive bound being $\Delta N_\mathrm{eff}<0.150$ (for SPA in Case \textbf{2.1}, assuming IO). This implies that any additional thermal sterile species must be significantly colder than standard active neutrinos, excluding the possibility of a fully thermalized sterile species at the standard neutrino temperature ($\Delta N_\mathrm{eff}\simeq1$). Such a suppressed temperature could arise, for example, if the sterile species decoupled sufficiently early in the thermal history of the Universe.

When including DESI, the constraints tighten significantly in all cases. This is particularly important when $\sum m_\mathrm{active}$ is allowed to vary, since it helps to break the geometrical degeneracy with $H_0$. This highlights the importance of combining early- and late-time probes when constraining a cosmological model. The inclusion of supernova data, by comparison, does not provide any significant further improvement in the constraints derived.

The impact of SH0ES strongly depends on the assumptions made about the active radiation component. When it is left free, the effect is an increase in $N_\mathrm{eff}^\mathrm{active}$, accompanied by an increase in $H_0$. When it is fixed, the effect of the SH0ES calibration is smaller and the inferred $H_0$ values remain relatively stable upon its inclusion. Consequently, the inclusion of extra sterile radiation does not significantly help alleviate the $H_0$ tension if we assume it to be thermal, given that the higher values of $N_\mathrm{eff}$ obtained in the cases in which the tension is alleviated are accommodated primarily by the active sector, while the constraints on $\Delta N_\mathrm{eff}$ remain tight.

Finally, the inclusion of DESI data favors lower values of the matter density parameter, $\Omega_\mathrm{m}$, as can also be seen in Tables~\ref{tab:caseA1}, Case \textbf{1.2}, and~\ref{tab:caseA22}.
Overall, Scenario A shows that the conclusion that an additional thermal sterile species must have a strongly suppressed abundance is robust against changes in the assumptions about the active neutrino masses and active radiation density. The main distinction between the different cases lies in the freedom of the active sector to modify the early Universe expansion rate, which determines the extent to which cosmological data can accommodate the SH0ES measurement and alleviate the $H_0$ tension.

\subsection{Scenario B: Dodelson--Widrow-like distribution}
\label{subsec:scenarioB_results}

\begin{figure}[htb!]
    \centering
    \includegraphics[width=\textwidth]{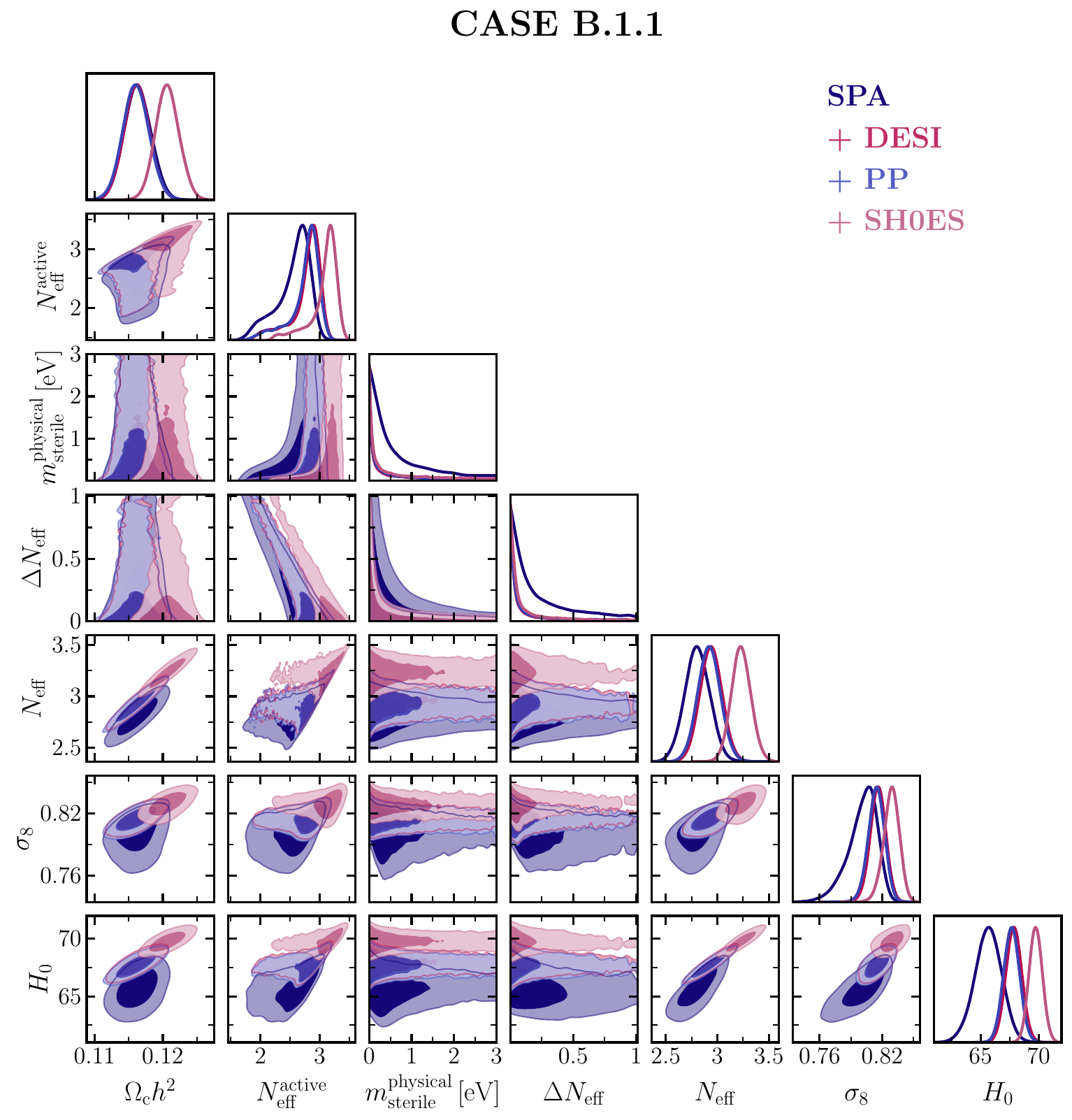}
    \caption{Marginalized posterior distributions and 68\% and 95\% CL contours for selected parameters in Case \textbf{1.1} of Scenario B.}
    \label{fig:scenarioB_B1}
\end{figure}

\begin{figure}[htb!]
    \centering
    \includegraphics[width=\textwidth]{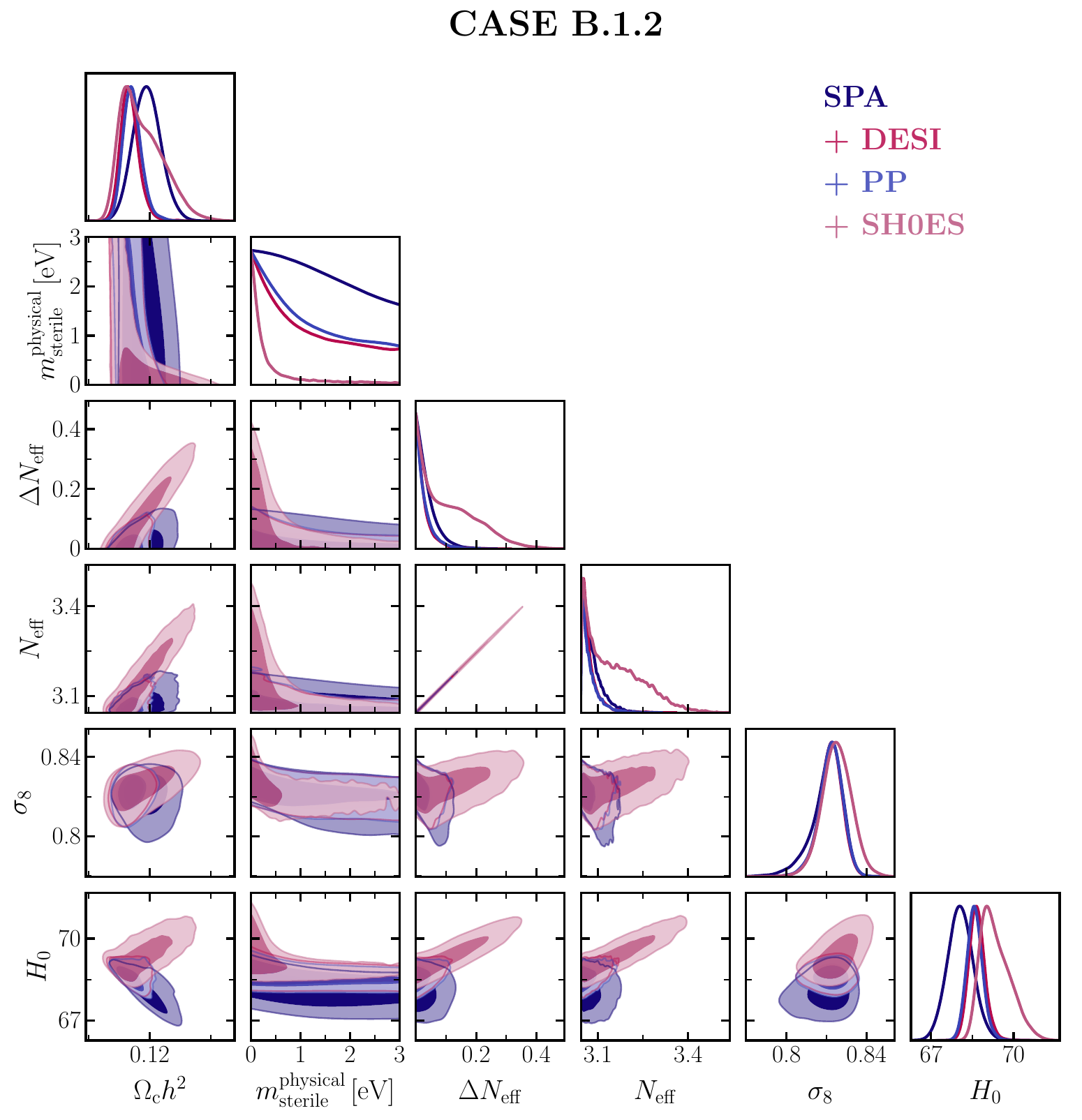}
    \caption{Marginalized posterior distributions and 68\% and 95\% CL contours for selected parameters in Case \textbf{1.2} of Scenario B.}
    \label{fig:scenarioB_B2}
\end{figure}

\begin{figure}[htb!]
    \centering
    \includegraphics[width=\textwidth]{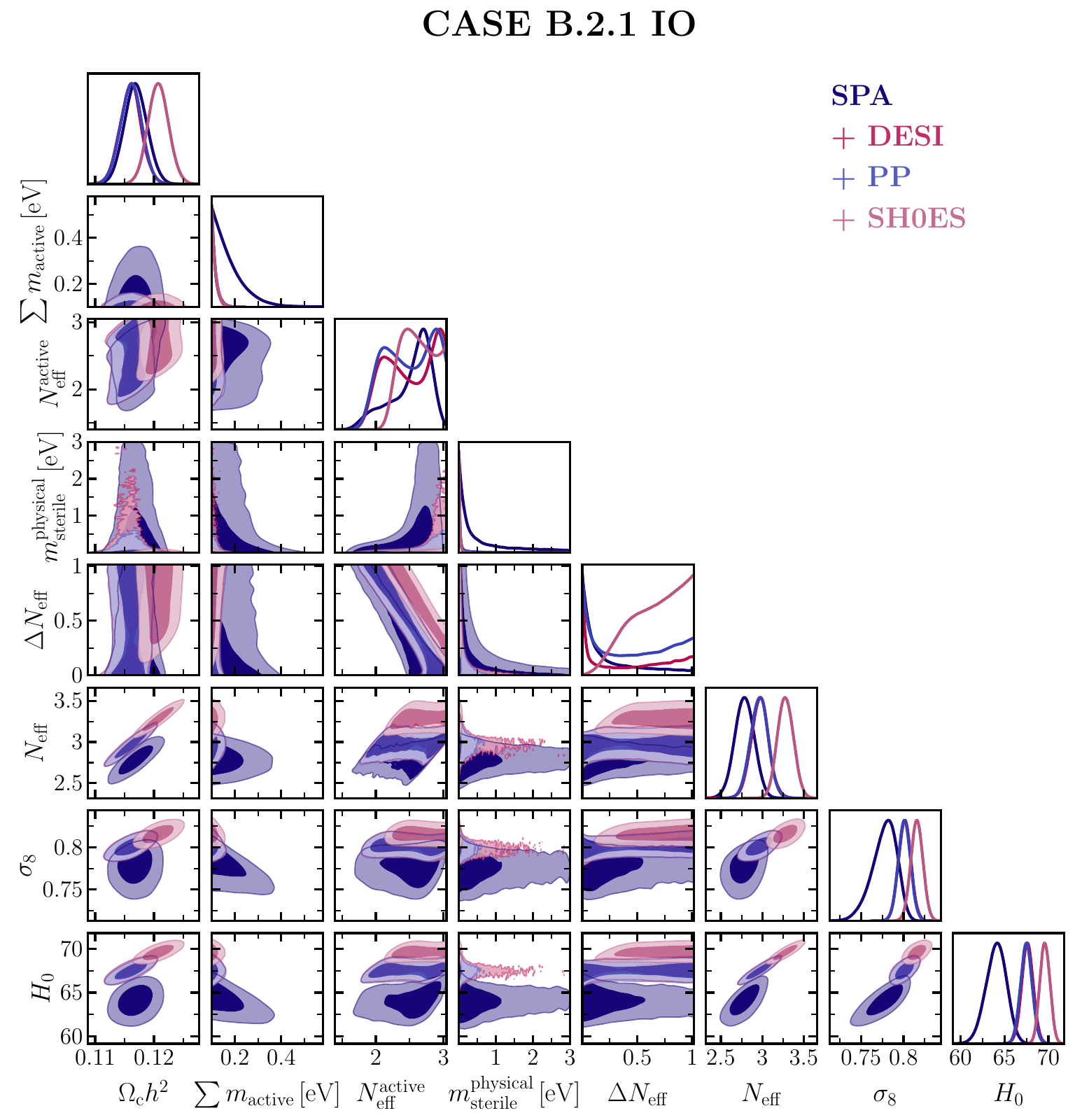}
    \caption{Marginalized posterior distributions and 68\% and 95\% CL contours for selected parameters in Case \textbf{2.1} of Scenario B, assuming IO for the active neutrino mass spectrum.}
    \label{fig:scenarioB_case1_IO}
\end{figure}

\begin{figure}[htb!]
    \centering
    \includegraphics[width=\textwidth]{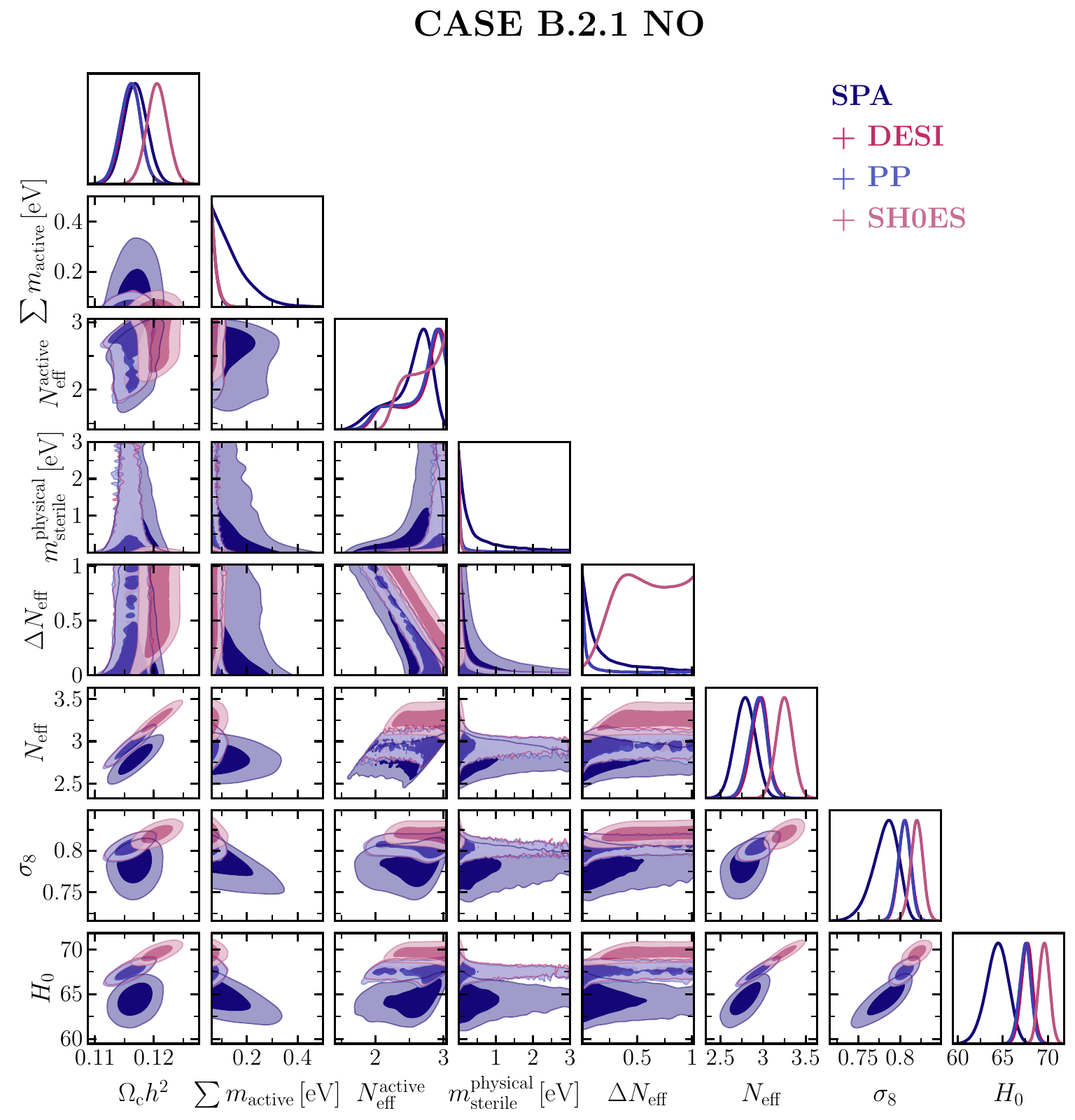}
    \caption{Marginalized posterior distributions and 68\% and 95\% CL contours for selected parameters in Case \textbf{2.1} of Scenario B, assuming NO for the active neutrino mass spectrum.}
    \label{fig:scenarioB_case1_NO}
\end{figure}

\begin{figure}[htb!]
    \centering
    \includegraphics[width=\textwidth]{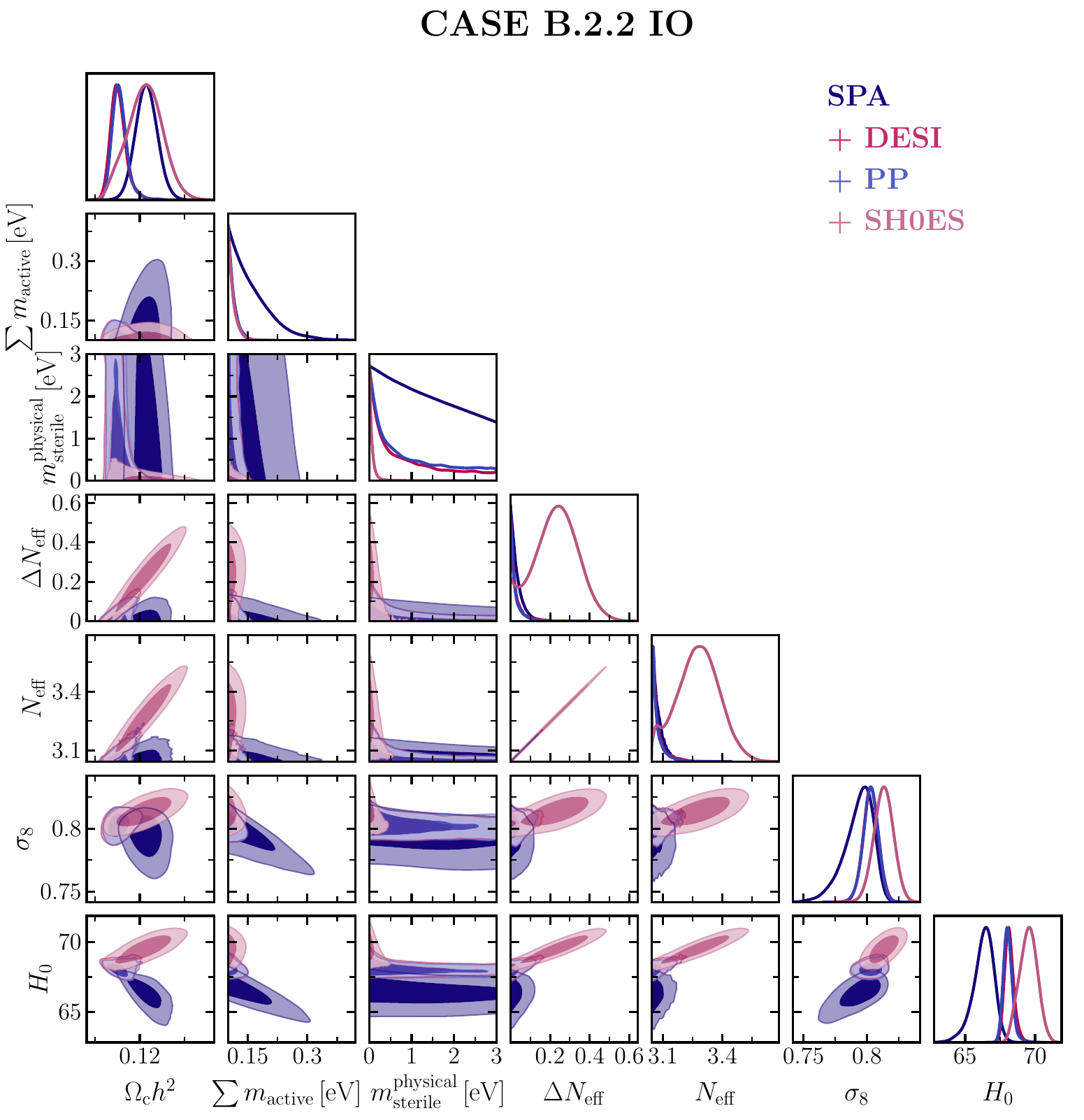}
    \caption{Marginalized posterior distributions and 68\% and 95\% CL contours for selected parameters in Case \textbf{2.2} of Scenario B, assuming IO for the active neutrino mass spectrum.}
    \label{fig:scenarioB_case2_IO}
\end{figure}

\begin{figure}[htb!]
    \centering
    \includegraphics[width=\textwidth]{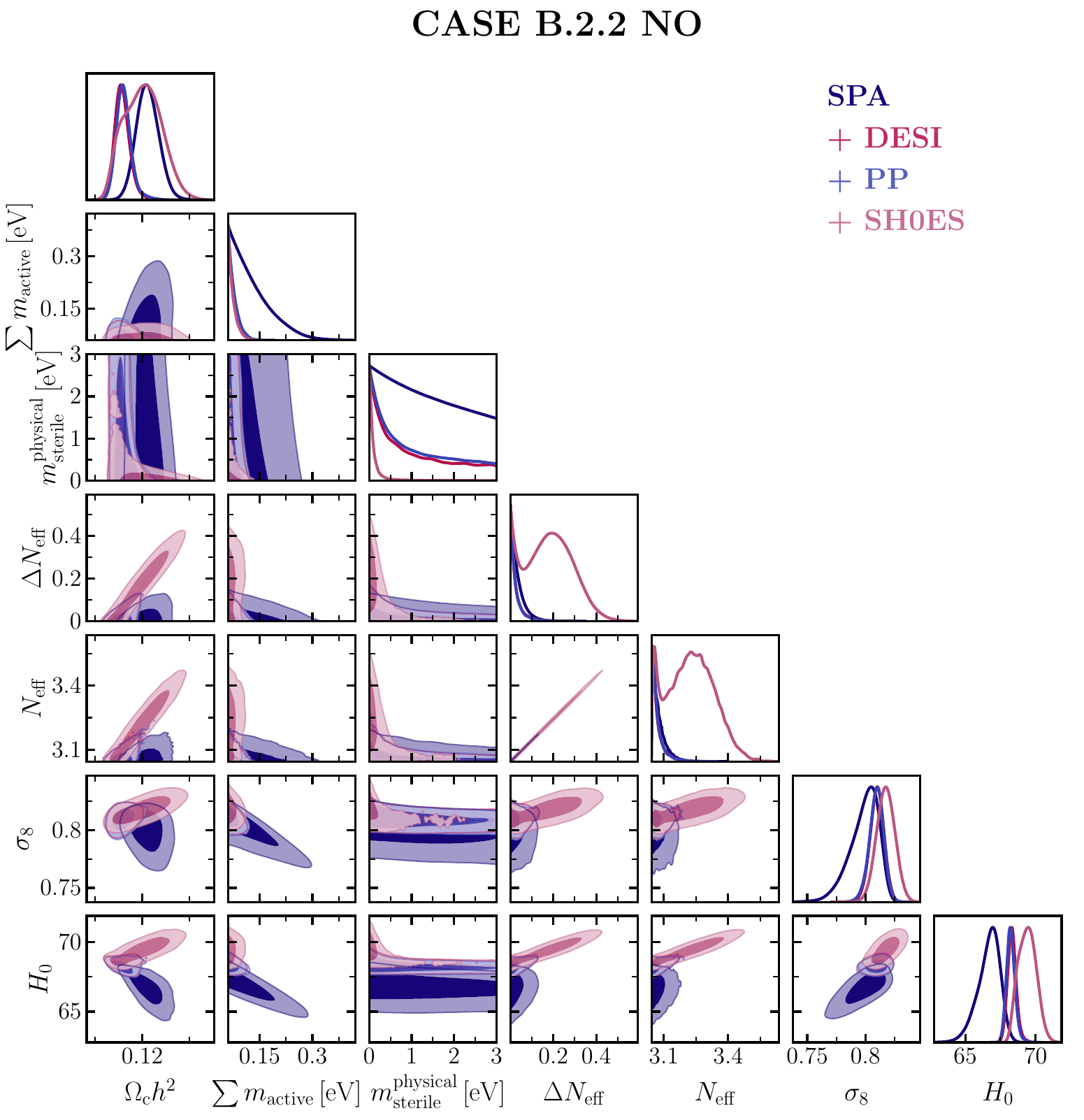}
    \caption{Marginalized posterior distributions and 68\% and 95\% CL contours for selected parameters in Case \textbf{2.2} of Scenario B, assuming NO for the active neutrino mass spectrum.}
    \label{fig:scenarioB_case2_NO}
\end{figure}

\begin{figure}[htb!]
    \centering
    \includegraphics[width=\textwidth]{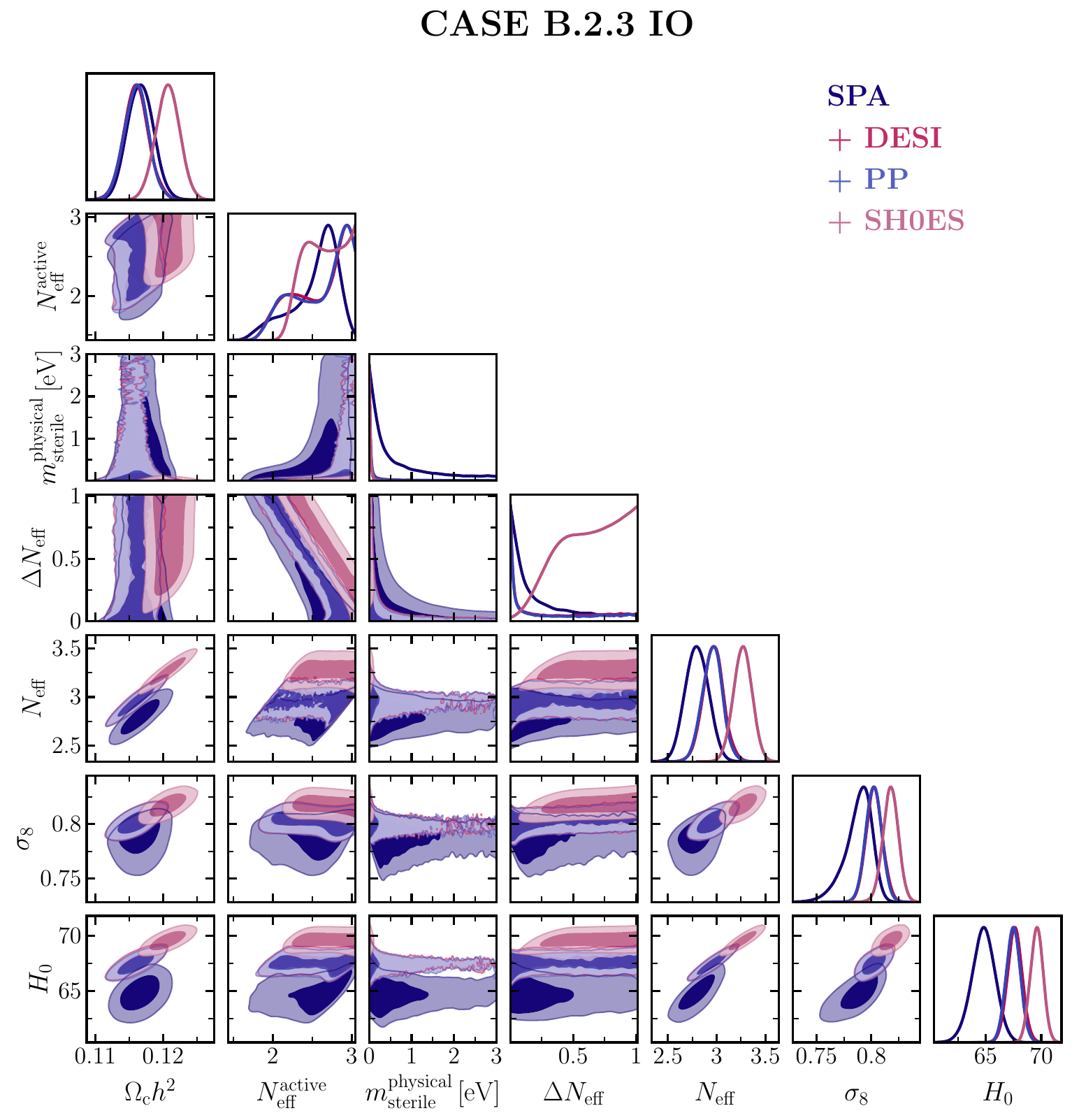}
    \caption{Marginalized posterior distributions and 68\% and 95\% CL contours for selected parameters in Case \textbf{2.3} of Scenario B, assuming IO for the active neutrino mass spectrum.}
    \label{fig:scenarioB_case3_IO}
\end{figure}

\begin{figure}[htb!]
    \centering
    \includegraphics[width=\textwidth]{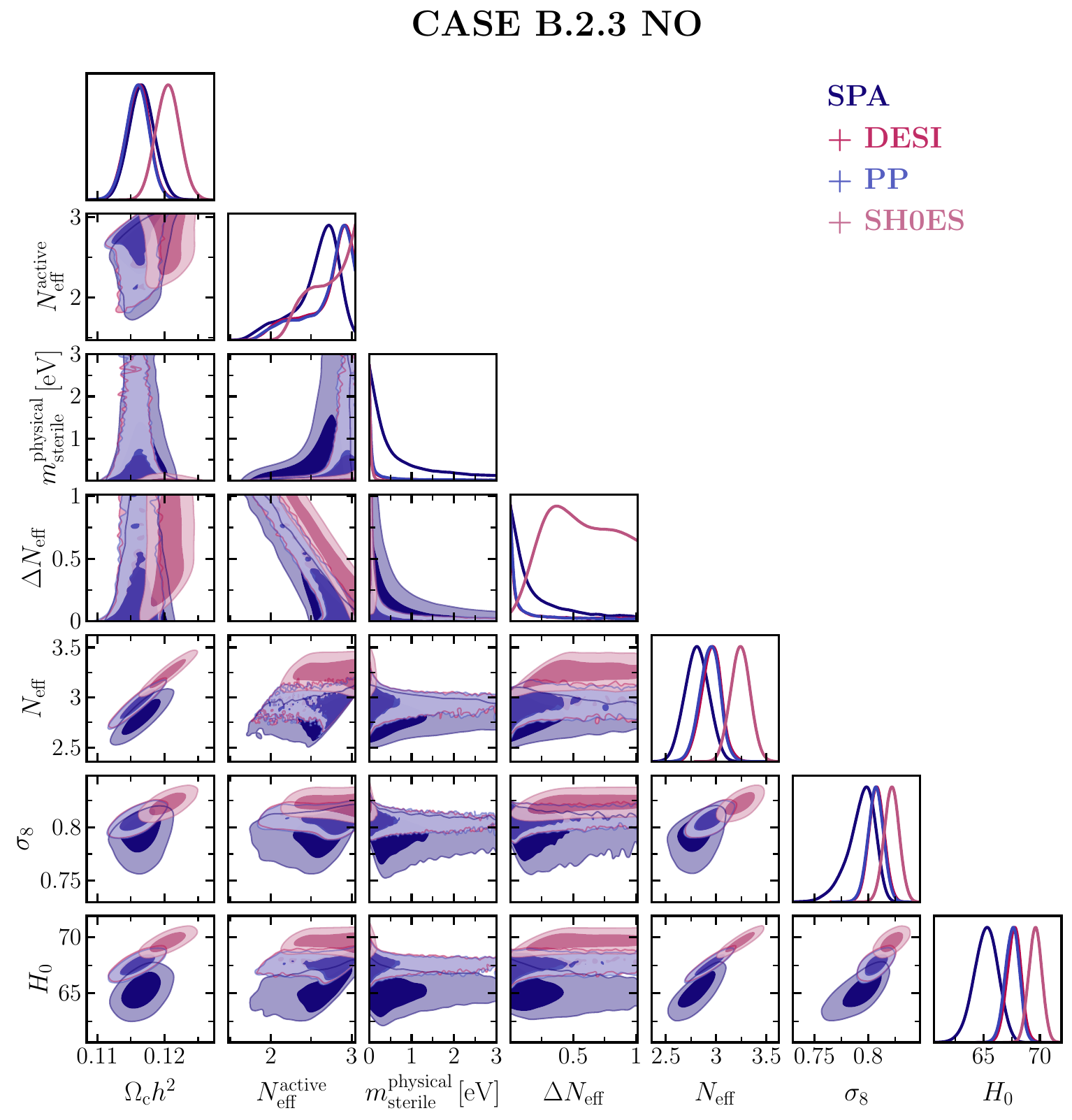}
    \caption{Marginalized posterior distributions and 68\% and 95\% CL contours for selected parameters in Case \textbf{2.3} of Scenario B, assuming NO for the active neutrino mass spectrum.}
    \label{fig:scenarioB_case3_NO}
\end{figure}

Figures~\ref{fig:scenarioB_B1} to~\ref{fig:scenarioB_case3_NO} and Tables~\ref{tab:scenarioB_B12} to~\ref{tab:scenarioB_case3} show the results for Scenario B in all the cases described in Sec.~\ref{sec:scenarios}, for the cumulative data combinations SPA, SPA + DESI, SPA + DESI + PP and SPA + DESI + PP + SH0ES. All constraints and bounds quoted below are at 95\% CL.

\paragraph{Case 1.1: massless active neutrinos, free active radiation.}

As in Case \textbf{1.1} of Scenario A, the active radiation component can compensate for the sterile contribution to $N_\mathrm{eff}$. The data combination SPA + DESI yields the constraints $N_\mathrm{eff}=2.94\pm0.21$ and $\Delta N_\mathrm{eff}<0.777$, while the limit on $m_\mathrm{sterile}^\mathrm{eff}$ improves from $0.212\,\mathrm{eV}$ (SPA) to $0.0635\,\mathrm{eV}$ (SPA + DESI). A sizable $\Delta N_\mathrm{eff}$ therefore remains allowed for a small physical mass. Interestingly, while the SPA + DESI constraint on $m_\mathrm{sterile}^\mathrm{eff}$ is very similar to that obtained in Case \textbf{1.1} of Scenario A, the upper bound on $\Delta N_\mathrm{eff}$ is more than twenty times weaker. This difference can be understood in terms of the prior-volume effects discussed in Sec.~\ref{sec:relation_scenarios}, since a flat prior on $T_\mathrm{sterile}$ in Scenario A induces a prior proportional to $(\Delta N_\mathrm{eff})^{-3/4}$, whereas a flat prior on $\chi_\mathrm{sterile}$ in Scenario B corresponds to a flat prior on $\Delta N_\mathrm{eff}$. Relative to SPA + DESI + PP, including the SH0ES calibration raises $H_0$ from $67.7\pm1.4$ to $69.8\pm1.1\,\mathrm{km\,s^{-1}\,Mpc^{-1}}$ and $N_\mathrm{eff}$ from $2.92\pm0.22$ to $3.23^{+0.19}_{-0.18}$. This shift is largely absorbed by the active sector, as the limit on $\Delta N_\mathrm{eff}$ tightens from $0.756$ to $0.695$. The compensation is not exact, since the sterile neutrinos become non-relativistic and affect CMB lensing at late times, while the massless active neutrinos do not.

In this case, the limits on $\Delta N_\mathrm{eff}$ are particularly sensitive to prior-volume effects. Since the active radiation contribution can compensate for changes in $\Delta N_\mathrm{eff}$, observations constrain the sterile species mainly through $m_\mathrm{sterile}^\mathrm{eff}=\Delta N_\mathrm{eff}\,m_\mathrm{sterile}^\mathrm{physical}$. A bound $m_\mathrm{sterile}^\mathrm{eff}<M$ then requires $m_\mathrm{sterile}^\mathrm{physical}<M/\Delta N_\mathrm{eff}$, so the allowed fraction of the flat prior on $m_\mathrm{sterile}^\mathrm{physical}$ shrinks as $1/\Delta N_\mathrm{eff}$ whenever this bound is more restrictive than the adopted upper prior limit, and large values of $\Delta N_\mathrm{eff}$ lose prior volume. This helps explain why the limit on $\Delta N_\mathrm{eff}$ changes by less than 10\% from SPA to SPA + DESI + PP, while that on $m_\mathrm{sterile}^\mathrm{eff}$ tightens by a factor of three.

With SPA alone, $N_\mathrm{eff}=2.81\pm0.24$ places the standard value of $3.044$ near the upper edge of the 95\%~CL interval. Larger values of $m_\mathrm{sterile}^\mathrm{eff}$ are associated with lower values of both $H_0$ and $\sigma_8$, through the geometric degeneracy and the suppression of clustering by free streaming. DESI suppresses this tail and raises the posterior mean of $\sigma_8$ from $0.801$ to $0.816$, while the mean value of $\Omega_\mathrm{m}$ drops from $0.323$ to $0.301$.

\paragraph{Case 1.2: massless active neutrinos, fixed active radiation.}

Fixing the active neutrino contribution to $3.044$ removes the compensation described above, and SPA + DESI yield the constraint $\Delta N_\mathrm{eff}<0.0878$, almost an order of magnitude tighter than in Case \textbf{1.1}. With DESI, the limit on $m_\mathrm{sterile}^\mathrm{eff}$ improves from $0.145$ to $0.0756\,\mathrm{eV}$, while $m_\mathrm{sterile}^\mathrm{physical}$ remains weakly constrained. As in Case \textbf{1.1}, the bound on $\Delta N_\mathrm{eff}$ is weaker than in the corresponding case of Scenario A ($\Delta N_\mathrm{eff}<0.0233$ for SPA + DESI), while the constraints on $m_\mathrm{sterile}^\mathrm{eff}$ are very similar. According to eq.~\eqref{eq:m_dNeff_dw_like}, the likelihood becomes insensitive to the physical mass as $\chi_\mathrm{sterile}\to0$, so the posterior of $m_\mathrm{sterile}^\mathrm{physical}$ is sensitive to the adopted prior range. With SH0ES, the limit relaxes to $\Delta N_\mathrm{eff}<0.286$, while $m_\mathrm{sterile}^\mathrm{eff}<0.0725\,\mathrm{eV}$, favoring the branch with lower physical masses and larger $\Delta N_\mathrm{eff}$, visible in figure~\ref{fig:scenarioB_B2}.

The upper limit on $\Delta N_\mathrm{eff}$ in Case \textbf{1.2} is well below the 95\%~CL uncertainty of about $0.21$ on $N_\mathrm{eff}$ in Case \textbf{1.1} for SPA + DESI. Since the data favor $N_\mathrm{eff}$ below $3.044$, the posterior of $N_\mathrm{eff}$ accumulates at its lower boundary, giving $N_\mathrm{eff}<3.13$ for SPA + DESI, and the prior-volume effect described for Case \textbf{1.1} further disfavors large values of $\Delta N_\mathrm{eff}$. Imposing $N_\mathrm{eff}\geq3.044$ also shifts the other parameters along their degeneracy directions with $N_\mathrm{eff}$. Compared with Case \textbf{1.1}, SPA gives $H_0=68.06^{+0.95}_{-0.91}$ instead of $65.7^{+2.2}_{-2.4}\,\mathrm{km\,s^{-1}\,Mpc^{-1}}$, $\Omega_\mathrm{c}h^2=0.1198^{+0.0023}_{-0.0021}$ instead of $0.1163\pm0.0038$, and $n_\mathrm{s}=0.9713^{+0.0073}_{-0.0070}$ instead of $0.958^{+0.013}_{-0.014}$.

Interestingly, we observe a change in the direction of the correlation between $\Omega_\mathrm{c}h^2$ and $H_0$ upon including SH0ES, as shown in figure~\ref{fig:scenarioB_B2}. While SPA alone favors a negative correlation, as in the corresponding case of Scenario A, the inclusion of SH0ES favors a positively correlated branch. This behavior is driven by the low-mass region of the sterile neutrino parameter space, since small sterile neutrino masses allow for a larger radiation contribution with little additional late-time matter density. Since the CMB tightly constrains the epoch of matter--radiation equality, the extra radiation must be compensated by a higher physical matter density, $\Omega_\mathrm{m}h^2$, mainly through an increase in $\Omega_\mathrm{c}h^2$. At the same time, the reduction in the sound horizon associated with the additional radiation favors higher values of $H_0$, explaining the positive correlation. The accompanying increase in $H_0$ largely compensates for the increase in the physical matter density, leaving $\Omega_\mathrm{m}$ approximately unchanged. Indeed, as shown in figure~\ref{fig:scenarioB_masscut} in the Appendix, for SPA + DESI + PP + SH0ES, restricting the samples to $m_\mathrm{sterile}^\mathrm{physical}>1\,\mathrm{eV}$ removes the positively correlated branch and restores the anticorrelation between $\Omega_\mathrm{c}h^2$ and $H_0$, while leaving the posterior of $\Omega_\mathrm{m}$ almost unaffected.

\begin{table}[t]
\centering\footnotesize\addtolength{\tabcolsep}{+0.5pt}
\def\arraystretch{1.25}
\resizebox{\textwidth}{!}{
\begin{tabular}{ccccc}
\multicolumn{5}{c}{\textbf{Case \textbf{B.1.1}}} \\ \hline
 & \textbf{SPA} & \textbf{SPA + DESI} & \makecell{\textbf{SPA + DESI +}\\\textbf{PP}} & \makecell{\textbf{SPA + DESI +}\\\textbf{PP + SH0ES}} \\
\hline
{\boldmath$\ln(10^{10} A_\mathrm{s})$} & $3.042^{+0.025}_{-0.024}$ & $3.054^{+0.024}_{-0.022}$ & $3.052^{+0.024}_{-0.023}$ & $3.067^{+0.023}_{-0.022}$\\
{\boldmath$n_\mathrm{s}$} & $0.958^{+0.013}_{-0.014}$ & $0.969\pm0.010$ & $0.968^{+0.010}_{-0.011}$ & $0.9810^{+0.0090}_{-0.0091}$\\
{\boldmath$100\theta_\mathrm{s}$} & $1.04211\pm0.00064$ & $1.04200\pm0.00062$ & $1.04203^{+0.00064}_{-0.00062}$ & $1.04146\pm0.00058$\\
{\boldmath$\Omega_\mathrm{b} h^2$} & $0.02218\pm0.00030$ & $0.02238^{+0.00025}_{-0.00024}$ & $0.02236\pm0.00024$ & $0.02264^{+0.00023}_{-0.00022}$\\
{\boldmath$\Omega_\mathrm{c} h^2$} & $0.1163\pm0.0038$ & $0.1162^{+0.0037}_{-0.0036}$ & $0.1161^{+0.0038}_{-0.0037}$ & $0.1207^{+0.0035}_{-0.0034}$\\
{\boldmath$\tau_\mathrm{reio}$} & $0.057^{+0.012}_{-0.011}$ & $0.062^{+0.012}_{-0.011}$ & $0.061^{+0.012}_{-0.011}$ & $0.063^{+0.013}_{-0.011}$\\
{\boldmath$m_\mathrm{sterile}^\mathrm{physical}\,[\mathrm{eV}]$} & --- & $< 2.51$ & $< 2.54$ & --- \\
{\boldmath$m_\mathrm{sterile}^\mathrm{eff}\,[\mathrm{eV}]$} & $< 0.212$ & $< 0.0635$ & $< 0.0683$ & $< 0.0825$\\
{\boldmath$\chi_\mathrm{sterile}$} & $< 0.815$ & $< 0.767$ & $< 0.746$ & $< 0.686$\\
{\boldmath$N_\mathrm{eff}^\mathrm{active}$} & $2.55^{+0.44}_{-0.64}$ & $2.77^{+0.38}_{-0.66}$ & $2.75^{+0.38}_{-0.67}$ & $3.07^{+0.35}_{-0.58}$\\
{\boldmath$\Delta N_\mathrm{eff}$} & $< 0.826$ & $< 0.777$ & $< 0.756$ & $< 0.695$\\
{\boldmath$N_\mathrm{eff}$} & $2.81\pm0.24$ & $2.94\pm0.21$ & $2.92\pm0.22$ & $3.23^{+0.19}_{-0.18}$\\
{\boldmath$\Omega_\mathrm{m}$} & $0.323^{+0.024}_{-0.021}$ & $0.3014^{+0.0077}_{-0.0075}$ & $0.3028^{+0.0076}_{-0.0074}$ & $0.2951^{+0.0067}_{-0.0065}$\\
{\boldmath$H_0\,[\mathrm{km\,s^{-1}\,Mpc^{-1}}]$} & $65.7^{+2.2}_{-2.4}$ & $67.9^{+1.3}_{-1.4}$ & $67.7\pm1.4$ & $69.8\pm1.1$\\
{\boldmath$\sigma_8$} & $0.801^{+0.025}_{-0.029}$ & $0.816\pm0.015$ & $0.814^{+0.015}_{-0.016}$ & $0.829^{+0.014}_{-0.016}$\\
\hline
\hline
\multicolumn{5}{c}{\textbf{Case \textbf{B.1.2}}} \\ \hline
{\boldmath$\ln(10^{10} A_\mathrm{s})$} & $3.054^{+0.022}_{-0.020}$ & $3.059^{+0.022}_{-0.020}$ & $3.058^{+0.023}_{-0.020}$ & $3.065^{+0.024}_{-0.022}$\\
{\boldmath$n_\mathrm{s}$} & $0.9713^{+0.0073}_{-0.0070}$ & $0.9741^{+0.0066}_{-0.0061}$ & $0.9738^{+0.0064}_{-0.0061}$ & $0.9785^{+0.0093}_{-0.0085}$\\
{\boldmath$100\theta_\mathrm{s}$} & $1.04161^{+0.00046}_{-0.00047}$ & $1.04172^{+0.00045}_{-0.00046}$ & $1.04171^{+0.00045}_{-0.00046}$ & $1.04161^{+0.00054}_{-0.00059}$\\
{\boldmath$\Omega_\mathrm{b} h^2$} & $0.02245^{+0.00020}_{-0.00019}$ & $0.02249\pm0.00019$ & $0.02248^{+0.00019}_{-0.00018}$ & $0.02259^{+0.00022}_{-0.00021}$\\
{\boldmath$\Omega_\mathrm{c} h^2$} & $0.1198^{+0.0023}_{-0.0021}$ & $0.1184^{+0.0016}_{-0.0015}$ & $0.1186\pm0.0015$ & $0.1194^{+0.0034}_{-0.0028}$\\
{\boldmath$\tau_\mathrm{reio}$} & $0.059^{+0.012}_{-0.011}$ & $0.062^{+0.012}_{-0.010}$ & $0.062^{+0.012}_{-0.011}$ & $0.064^{+0.013}_{-0.011}$\\
{\boldmath$m_\mathrm{sterile}^\mathrm{physical}\,[\mathrm{eV}]$} & --- & --- & --- & $< 2.23$\\
{\boldmath$m_\mathrm{sterile}^\mathrm{eff}\,[\mathrm{eV}]$} & $< 0.145$ & $< 0.0756$ & $< 0.0803$ & $< 0.0725$\\
{\boldmath$\chi_\mathrm{sterile}$} & $< 0.104$ & $< 0.0867$ & $< 0.0895$ & $< 0.282$\\
{\boldmath$\Delta N_\mathrm{eff}$} & $< 0.105$ & $< 0.0878$ & $< 0.0907$ & $< 0.286$\\
{\boldmath$N_\mathrm{eff}$} & $< 3.15$ & $< 3.13$ & $< 3.13$ & $< 3.33$\\
{\boldmath$\Omega_\mathrm{m}$} & $0.308^{+0.014}_{-0.013}$ & $0.2993^{+0.0069}_{-0.0067}$ & $0.3004^{+0.0070}_{-0.0067}$ & $0.2958^{+0.0066}_{-0.0067}$\\
{\boldmath$H_0\,[\mathrm{km\,s^{-1}\,Mpc^{-1}}]$} & $68.06^{+0.95}_{-0.91}$ & $68.67^{+0.60}_{-0.58}$ & $68.59\pm0.58$ & $69.4^{+1.1}_{-0.92}$\\
{\boldmath$\sigma_8$} & $0.820^{+0.014}_{-0.017}$ & $0.822\pm0.012$ & $0.822^{+0.012}_{-0.013}$ & $0.825\pm0.015$\\
\hline
\end{tabular}}
\caption{Marginalized 95\% CL constraints on the full set of parameters sampled in the MCMC for Case \textbf{1.1} and Case \textbf{1.2} of Scenario B. We also present constraints on selected derived parameters of interest. The symbol `---' denotes the absence of a 95\% CL bound within the adopted prior range.}
\label{tab:scenarioB_B12}
\end{table}

\paragraph{Case 2.1: massive active neutrinos, free active radiation.}

The measurements mainly constrain $3\chi_\mathrm{active}+\chi_\mathrm{sterile}$, which produces the anticorrelation between $N_\mathrm{eff}^{\mathrm{active}}$ and $\Delta N_\mathrm{eff}$ in figures~\ref{fig:scenarioB_case1_IO} and~\ref{fig:scenarioB_case1_NO}. The masses break this degeneracy only partially, and therefore $\chi_\mathrm{sterile}$ remains unconstrained at 95\% CL with SPA + DESI, while $m_\mathrm{sterile}^\mathrm{eff}$ is tightly constrained. As in Case \textbf{2.1} of Scenario A, DESI also removes much of the geometrical degeneracy associated with the neutrino masses. For NO, $H_0$ moves from $64.4^{+2.3}_{-2.5}$ to $67.7\pm1.3\,\mathrm{km\,s^{-1}\,Mpc^{-1}}$ and $\Omega_\mathrm{m}$ from $0.340^{+0.028}_{-0.025}$ to $0.3043^{+0.0075}_{-0.0076}$, and the limit on $m_\mathrm{sterile}^\mathrm{eff}$ tightens from $0.182$ to $0.0480\,\mathrm{eV}$ ($0.0387\,\mathrm{eV}$ for IO). With SH0ES, $N_\mathrm{eff}$ increases and $\chi_\mathrm{sterile}$ is pushed away from zero. Unlike in Scenario A, the prior $\chi_\mathrm{active}\leq1$ prevents the active sector from accommodating values of $N_\mathrm{eff}^\mathrm{active}$ above $3.044$, so that any additional radiation must be provided by the sterile sector. For IO, relative to SPA + DESI + PP, the limit on $m_\mathrm{sterile}^\mathrm{physical}$ tightens from $0.394$ to $0.0769\,\mathrm{eV}$, while that on $m_\mathrm{sterile}^\mathrm{eff}$ barely changes, from $0.0375$ to $0.0411\,\mathrm{eV}$, i.e., the data favor lighter and more abundant sterile particles. Since the late-time energy density of the active neutrinos scales as $\chi_\mathrm{active}\sum m_\mathrm{active}$, a value $\chi_\mathrm{active}<1$ can accommodate a larger $\sum m_\mathrm{active}$, which relaxes the mass bounds. In practice, this effect is small. With SPA + DESI, we find $\sum m_\mathrm{active}<0.108\,\mathrm{eV}$ (NO) and $<0.144\,\mathrm{eV}$ (IO), only about 5\% weaker than the bounds $\sum m_\mathrm{active}<0.102\,\mathrm{eV}$ and $<0.137\,\mathrm{eV}$ obtained with $\chi_\mathrm{active}=1$ in Case \textbf{2.2}.

Adding DESI also changes the shape of the posterior distributions. A second mode appears at $\chi_\mathrm{active}\simeq0.7$ together with large $\chi_\mathrm{sterile}$, most clearly for IO, where this corresponds to $N_\mathrm{eff}^{\mathrm{active}}\simeq2.1$ and large $\Delta N_\mathrm{eff}$, see figure~\ref{fig:scenarioB_case1_IO}. In this mode, the late-time active neutrino energy density, proportional to $\chi_\mathrm{active}\sum m_\mathrm{active}$, can fall below the minimum value implied by oscillation measurements for a standard neutrino abundance, while a light sterile species restores the radiation density. This is consistent with the preference of DESI combined with CMB data for small neutrino masses, $\sum m_\mathrm{active}<0.064\,\mathrm{eV}$ for standard neutrinos in $\Lambda$CDM~\cite{DESI:2025zgx}, which lies below the IO floor. Accordingly, the second mode is less pronounced for NO, whose floor is lower, and absent with SPA alone. Because the radiation data primarily constrain $3\chi_\mathrm{active}+\chi_\mathrm{sterile}$, this mode extends up to $\chi_\mathrm{sterile}=1$ and carries sufficient posterior probability near this boundary that no internal 95\% CL upper bound on $\chi_\mathrm{sterile}$ is obtained with SPA + DESI. For the same reason, the 95\% CL lower limit on $\chi_\mathrm{active}$ is $0.637$ for IO, close to the value at which $\chi_\mathrm{sterile}$ reaches unity for the preferred total radiation density, compared to $0.666$ for NO.

\begin{table}[t]
\centering\footnotesize\addtolength{\tabcolsep}{+0.5pt}
\def\arraystretch{1.25}
\resizebox{\textwidth}{!}{
\begin{tabular}{ccccc}
\multicolumn{5}{c}{\textbf{Case \textbf{B.2.1} IO}} \\ \hline
 & \textbf{SPA} & \textbf{SPA + DESI} & \makecell{\textbf{SPA + DESI +}\\\textbf{PP}} & \makecell{\textbf{SPA + DESI +}\\\textbf{PP + SH0ES}} \\
\hline
{\boldmath$\ln(10^{10} A_\mathrm{s})$} & $3.047^{+0.027}_{-0.025}$ & $3.067^{+0.027}_{-0.024}$ & $3.065^{+0.026}_{-0.025}$ & $3.081^{+0.026}_{-0.024}$\\
{\boldmath$n_\mathrm{s}$} & $0.955\pm0.013$ & $0.972^{+0.010}_{-0.011}$ & $0.971\pm0.010$ & $0.9849^{+0.0091}_{-0.0090}$\\
{\boldmath$100\theta_\mathrm{s}$} & $1.04210^{+0.00063}_{-0.00062}$ & $1.04199^{+0.00061}_{-0.00060}$ & $1.04199^{+0.00060}_{-0.00061}$ & $1.04142^{+0.00056}_{-0.00055}$\\
{\boldmath$\Omega_\mathrm{b} h^2$} & $0.02213\pm0.00028$ & $0.02243\pm0.00025$ & $0.02242^{+0.00025}_{-0.00024}$ & $0.02271\pm0.00022$\\
{\boldmath$\Omega_\mathrm{c} h^2$} & $0.1169^{+0.0039}_{-0.0038}$ & $0.1160^{+0.0037}_{-0.0036}$ & $0.1161^{+0.0035}_{-0.0036}$ & $0.1207^{+0.0035}_{-0.0034}$\\
{\boldmath$\tau_\mathrm{reio}$} & $0.059^{+0.013}_{-0.011}$ & $0.068^{+0.013}_{-0.012}$ & $0.067^{+0.013}_{-0.012}$ & $0.069^{+0.014}_{-0.013}$\\
{\boldmath$\sum m_\mathrm{active}\,[\mathrm{eV}]$} & $< 0.308$ & $< 0.144$ & $< 0.148$ & $< 0.145$\\
{\boldmath$m_\mathrm{sterile}^\mathrm{physical}\,[\mathrm{eV}]$} & $< 2.42$ & $< 1.23$ & $< 0.394$ & $< 0.0769$\\
{\boldmath$m_\mathrm{sterile}^\mathrm{eff}\,[\mathrm{eV}]$} & $< 0.175$ & $< 0.0387$ & $< 0.0375$ & $< 0.0411$\\
{\boldmath$\chi_\mathrm{active}$} & $0.83^{+0.15}_{-0.22}$ & $> 0.637$ & $> 0.637$ & $> 0.739$\\
{\boldmath$\chi_\mathrm{sterile}$} & $< 0.859$ & --- & --- & $> 0.256$\\
{\boldmath$N_\mathrm{eff}^\mathrm{active}$} & $2.52^{+0.45}_{-0.66}$ & $> 1.94$ & $> 1.94$ & $> 2.25$\\
{\boldmath$\Delta N_\mathrm{eff}$} & $< 0.870$ & --- & --- & $> 0.259$\\
{\boldmath$N_\mathrm{eff}$} & $2.78\pm0.23$ & $2.97\pm0.21$ & $2.96\pm0.21$ & $3.28^{+0.19}_{-0.18}$\\
{\boldmath$\Omega_\mathrm{m}$} & $0.344^{+0.027}_{-0.025}$ & $0.3055^{+0.0077}_{-0.0075}$ & $0.3067^{+0.0077}_{-0.0076}$ & $0.2986^{+0.0069}_{-0.0068}$\\
{\boldmath$H_0\,[\mathrm{km\,s^{-1}\,Mpc^{-1}}]$} & $64.1^{+2.2}_{-2.4}$ & $67.6\pm1.3$ & $67.5\pm1.3$ & $69.6\pm1.1$\\
{\boldmath$\sigma_8$} & $0.777^{+0.026}_{-0.030}$ & $0.801\pm0.015$ & $0.801\pm0.014$ & $0.816\pm0.014$\\
\hline
\hline
\multicolumn{5}{c}{\textbf{Case \textbf{B.2.1} NO}} \\ \hline
{\boldmath$\ln(10^{10} A_\mathrm{s})$} & $3.046^{+0.027}_{-0.025}$ & $3.061^{+0.026}_{-0.024}$ & $3.060^{+0.025}_{-0.024}$ & $3.076^{+0.026}_{-0.023}$\\
{\boldmath$n_\mathrm{s}$} & $0.955\pm0.013$ & $0.9707\pm0.0099$ & $0.970^{+0.010}_{-0.0099}$ & $0.9832^{+0.0093}_{-0.0091}$\\
{\boldmath$100\theta_\mathrm{s}$} & $1.04210^{+0.00066}_{-0.00064}$ & $1.04200^{+0.00060}_{-0.00058}$ & $1.04203^{+0.00061}_{-0.00059}$ & $1.04145\pm0.00057$\\
{\boldmath$\Omega_\mathrm{b} h^2$} & $0.02214\pm0.00029$ & $0.02241\pm0.00024$ & $0.02239^{+0.00024}_{-0.00025}$ & $0.02268\pm0.00023$\\
{\boldmath$\Omega_\mathrm{c} h^2$} & $0.1168^{+0.0039}_{-0.0038}$ & $0.1161\pm0.0035$ & $0.1160^{+0.0034}_{-0.0036}$ & $0.1206\pm0.0035$\\
{\boldmath$\tau_\mathrm{reio}$} & $0.058^{+0.012}_{-0.011}$ & $0.065^{+0.013}_{-0.012}$ & $0.065^{+0.013}_{-0.012}$ & $0.067^{+0.014}_{-0.012}$\\
{\boldmath$\sum m_\mathrm{active}\,[\mathrm{eV}]$} & $< 0.280$ & $< 0.108$ & $< 0.106$ & $< 0.111$\\
{\boldmath$m_\mathrm{sterile}^\mathrm{physical}\,[\mathrm{eV}]$} & $< 2.31$ & $< 2.28$ & --- & $< 0.123$\\
{\boldmath$m_\mathrm{sterile}^\mathrm{eff}\,[\mathrm{eV}]$} & $< 0.182$ & $< 0.0480$ & $< 0.0493$ & $< 0.0461$\\
{\boldmath$\chi_\mathrm{active}$} & $0.83^{+0.15}_{-0.21}$ & $> 0.666$ & $> 0.658$ & $> 0.742$\\
{\boldmath$\chi_\mathrm{sterile}$} & $< 0.841$ & --- & --- & $> 0.171$\\
{\boldmath$N_\mathrm{eff}^\mathrm{active}$} & $2.52^{+0.45}_{-0.65}$ & $> 2.03$ & $> 2.01$ & $> 2.26$\\
{\boldmath$\Delta N_\mathrm{eff}$} & $< 0.852$ & --- & --- & $> 0.174$\\
{\boldmath$N_\mathrm{eff}$} & $2.79^{+0.23}_{-0.24}$ & $2.96\pm0.20$ & $2.94^{+0.20}_{-0.21}$ & $3.25\pm0.19$\\
{\boldmath$\Omega_\mathrm{m}$} & $0.340^{+0.028}_{-0.025}$ & $0.3043^{+0.0075}_{-0.0076}$ & $0.3057^{+0.0075}_{-0.0074}$ & $0.2976^{+0.0071}_{-0.0069}$\\
{\boldmath$H_0\,[\mathrm{km\,s^{-1}\,Mpc^{-1}}]$} & $64.4^{+2.3}_{-2.5}$ & $67.7\pm1.3$ & $67.5^{+1.2}_{-1.3}$ & $69.6^{+1.2}_{-1.1}$\\
{\boldmath$\sigma_8$} & $0.782^{+0.028}_{-0.031}$ & $0.805\pm0.015$ & $0.805^{+0.014}_{-0.015}$ & $0.820^{+0.014}_{-0.015}$\\
\hline
\end{tabular}}
\caption{Marginalized 95\% CL constraints on the full set of parameters sampled in the MCMC for Case \textbf{2.1} of Scenario B, assuming both IO and NO cases. We also present constraints on selected derived parameters of interest. The symbol `---' denotes the absence of a 95\% CL bound within the adopted prior range.}
\label{tab:scenarioB_case1}
\end{table}

\paragraph{Case 2.2: massive active neutrinos, fixed active radiation.}

Fixing $\chi_\mathrm{active}=1$ removes the compensation, and SPA + DESI yield $\Delta N_\mathrm{eff}<0.120$ (IO) and $<0.0959$ (NO), together with $\sum m_\mathrm{active}<0.137$ and $<0.102\,\mathrm{eV}$, respectively. For IO, adding DESI relaxes the limit on $\Delta N_\mathrm{eff}$ from $0.0945$ to $0.120$ but tightens that on $m_\mathrm{sterile}^\mathrm{eff}$ from $0.128$ to $0.0462\,\mathrm{eV}$, so DESI constrains the joint distribution of mass, abundance and geometry rather than simply lowering the sterile abundance. With SH0ES, the limits broaden to $\Delta N_\mathrm{eff}<0.407$ (IO) and $<0.358$ (NO), and the posterior of $\Delta N_\mathrm{eff}$ develops a peak away from zero, while $m_\mathrm{sterile}^\mathrm{eff}$ remains below $0.0400$ and $0.0495\,\mathrm{eV}$, respectively.

Since Case 2.2 differs from Case 1.2 only in the treatment of the active neutrino masses, comparing the two isolates their effect. With SPA + DESI, the inclusion of massive active neutrinos lowers the posterior mean of $H_0$ from $68.67$ to $68.33$ (NO) and $68.16\,\mathrm{km\,s^{-1}\,Mpc^{-1}}$ (IO), along the geometrical degeneracy. It also raises the mean of $\tau_\mathrm{reio}$ from $0.062$ to $0.066$ (NO) and $0.068$ (IO), together with $\ln(10^{10}A_\mathrm{s})$, as discussed for Scenario A, Case \textbf{2.1}, see Sec.~\ref{subsec:scenarioA_results}. Since extra radiation raises the inferred value of $H_0$, a higher minimum mass sum favors a larger $\Delta N_\mathrm{eff}$ to accommodate the value of $H_0$ preferred by SH0ES. The upper limit on $\Delta N_\mathrm{eff}$ increases from $0.286$ in Case 1.2 to $0.358$ for NO and $0.407$ for IO,  
and the upper limit on $N_\mathrm{eff}$ increases from $3.33$ to $3.40$ (NO) and $3.45$ (IO). For IO, the posterior of $\Delta N_\mathrm{eff}$ peaks near $0.2$ and is suppressed towards zero, whereas for NO it is bimodal, see figures~\ref{fig:scenarioB_case2_IO} and~\ref{fig:scenarioB_case2_NO}).

As in Case \textbf{1.2}, and unlike in the corresponding case of Scenario A, the inclusion of SH0ES leads to a change in the direction of the correlation between $\Omega_\mathrm{c}h^2$ and $H_0$ for both mass orderings, accompanied by a significant broadening of the posterior of $\Omega_\mathrm{c}h^2$, while the uncertainty on $\Omega_\mathrm{m}$ remains approximately unchanged. This behavior can be understood in terms of the same physical mechanism discussed in Case \textbf{1.2}, with light sterile neutrinos allowing for a larger radiation contribution without significantly increasing the late-time matter density.

\begin{table}[t]
\centering\footnotesize\addtolength{\tabcolsep}{+0.5pt}
\def\arraystretch{1.25}
\resizebox{\textwidth}{!}{
\begin{tabular}{ccccc}
\multicolumn{5}{c}{\textbf{Case \textbf{B.2.2} IO}} \\ \hline
 & \textbf{SPA} & \textbf{SPA + DESI} & \makecell{\textbf{SPA + DESI +}\\\textbf{PP}} & \makecell{\textbf{SPA + DESI +}\\\textbf{PP + SH0ES}} \\
\hline
{\boldmath$\ln(10^{10} A_\mathrm{s})$} & $3.063^{+0.024}_{-0.022}$ & $3.072^{+0.025}_{-0.024}$ & $3.072^{+0.025}_{-0.023}$ & $3.083^{+0.026}_{-0.024}$\\
{\boldmath$n_\mathrm{s}$} & $0.9690^{+0.0075}_{-0.0073}$ & $0.9763^{+0.0072}_{-0.0064}$ & $0.9758\pm0.0066$ & $0.9850\pm0.0097$\\
{\boldmath$100\theta_\mathrm{s}$} & $1.04157^{+0.00047}_{-0.00048}$ & $1.04177^{+0.00048}_{-0.00049}$ & $1.04177^{+0.00045}_{-0.00046}$ & $1.04144\pm0.00060$\\
{\boldmath$\Omega_\mathrm{b} h^2$} & $0.02240\pm0.00020$ & $0.02252^{+0.00020}_{-0.00018}$ & $0.02251\pm0.00019$ & $0.02271\pm0.00023$\\
{\boldmath$\Omega_\mathrm{c} h^2$} & $0.1208^{+0.0025}_{-0.0024}$ & $0.1176^{+0.0019}_{-0.0017}$ & $0.1177^{+0.0017}_{-0.0016}$ & $0.1206^{+0.0037}_{-0.0039}$\\
{\boldmath$\tau_\mathrm{reio}$} & $0.061^{+0.013}_{-0.011}$ & $0.068^{+0.014}_{-0.012}$ & $0.068^{+0.013}_{-0.012}$ & $0.070^{+0.014}_{-0.013}$\\
{\boldmath$\sum m_\mathrm{active}\,[\mathrm{eV}]$} & $< 0.258$ & $< 0.137$ & $< 0.138$ & $< 0.136$\\
{\boldmath$m_\mathrm{sterile}^\mathrm{physical}\,[\mathrm{eV}]$} & --- & --- & $< 2.71$ & $< 0.329$\\
{\boldmath$m_\mathrm{sterile}^\mathrm{eff}\,[\mathrm{eV}]$} & $< 0.128$ & $< 0.0462$ & $< 0.0508$ & $< 0.0400$\\
{\boldmath$\chi_\mathrm{sterile}$} & $< 0.0933$ & $< 0.119$ & $< 0.102$ & $< 0.402$\\
{\boldmath$\Delta N_\mathrm{eff}$} & $< 0.0945$ & $< 0.120$ & $< 0.103$ & $< 0.407$\\
{\boldmath$N_\mathrm{eff}$} & $< 3.14$ & $< 3.16$ & $< 3.15$ & $< 3.45$\\
{\boldmath$\Omega_\mathrm{m}$} & $0.331^{+0.022}_{-0.020}$ & $0.3046^{+0.0073}_{-0.0072}$ & $0.3058^{+0.0072}_{-0.0069}$ & $0.2992^{+0.0069}_{-0.0068}$\\
{\boldmath$H_0\,[\mathrm{km\,s^{-1}\,Mpc^{-1}}]$} & $66.3^{+1.4}_{-1.6}$ & $68.16^{+0.72}_{-0.67}$ & $68.06\pm0.65$ & $69.5\pm1.2$\\
{\boldmath$\sigma_8$} & $0.793^{+0.020}_{-0.024}$ & $0.803\pm0.012$ & $0.803^{+0.012}_{-0.013}$ & $0.813\pm0.015$\\
\hline
\hline
\multicolumn{5}{c}{\textbf{Case \textbf{B.2.2} NO}} \\ \hline
{\boldmath$\ln(10^{10} A_\mathrm{s})$} & $3.061^{+0.024}_{-0.022}$ & $3.067^{+0.024}_{-0.022}$ & $3.066^{+0.025}_{-0.022}$ & $3.075^{+0.026}_{-0.023}$\\
{\boldmath$n_\mathrm{s}$} & $0.9694^{+0.0074}_{-0.0071}$ & $0.9753^{+0.0067}_{-0.0062}$ & $0.9751^{+0.0066}_{-0.0061}$ & $0.982^{+0.010}_{-0.0095}$\\
{\boldmath$100\theta_\mathrm{s}$} & $1.04157^{+0.00046}_{-0.00048}$ & $1.04176\pm0.00046$ & $1.04176^{+0.00044}_{-0.00046}$ & $1.04150^{+0.00059}_{-0.00060}$\\
{\boldmath$\Omega_\mathrm{b} h^2$} & $0.02241\pm0.00020$ & $0.02251\pm0.00019$ & $0.02250^{+0.00019}_{-0.00018}$ & $0.02266^{+0.00024}_{-0.00023}$\\
{\boldmath$\Omega_\mathrm{c} h^2$} & $0.1206^{+0.0024}_{-0.0022}$ & $0.1179^{+0.0017}_{-0.0016}$ & $0.1180^{+0.0017}_{-0.0016}$ & $0.1201\pm0.0036$\\
{\boldmath$\tau_\mathrm{reio}$} & $0.061^{+0.013}_{-0.011}$ & $0.066^{+0.013}_{-0.012}$ & $0.065^{+0.013}_{-0.012}$ & $0.067^{+0.013}_{-0.012}$\\
{\boldmath$\sum m_\mathrm{active}\,[\mathrm{eV}]$} & $< 0.240$ & $< 0.102$ & $< 0.108$ & $< 0.100$\\
{\boldmath$m_\mathrm{sterile}^\mathrm{physical}\,[\mathrm{eV}]$} & --- & $< 2.73$ & --- & $< 1.18$\\
{\boldmath$m_\mathrm{sterile}^\mathrm{eff}\,[\mathrm{eV}]$} & $< 0.129$ & $< 0.0560$ & $< 0.0592$ & $< 0.0495$\\
{\boldmath$\chi_\mathrm{sterile}$} & $< 0.0980$ & $< 0.0946$ & $< 0.0952$ & $< 0.354$\\
{\boldmath$\Delta N_\mathrm{eff}$} & $< 0.0993$ & $< 0.0959$ & $< 0.0965$ & $< 0.358$\\
{\boldmath$N_\mathrm{eff}$} & $< 3.14$ & $< 3.14$ & $< 3.14$ & $< 3.40$\\
{\boldmath$\Omega_\mathrm{m}$} & $0.326^{+0.023}_{-0.020}$ & $0.3028^{+0.0072}_{-0.0069}$ & $0.3039\pm0.0069$ & $0.2982^{+0.0068}_{-0.0067}$\\
{\boldmath$H_0\,[\mathrm{km\,s^{-1}\,Mpc^{-1}}]$} & $66.7^{+1.4}_{-1.7}$ & $68.33^{+0.64}_{-0.63}$ & $68.24^{+0.62}_{-0.61}$ & $69.4\pm1.2$\\
{\boldmath$\sigma_8$} & $0.799^{+0.021}_{-0.025}$ & $0.810^{+0.012}_{-0.013}$ & $0.809^{+0.012}_{-0.013}$ & $0.817\pm0.015$\\
\hline
\end{tabular}}
\caption{Marginalized 95\% CL constraints on the full set of parameters sampled in the MCMC for Case \textbf{2.2} of Scenario B, assuming both IO and NO cases. We also present constraints on selected derived parameters of interest. The symbol `---' denotes the absence of a 95\% CL bound within the adopted prior range.}
\label{tab:scenarioB_case2}
\end{table}

\paragraph{Case 2.3: Massive active neutrinos, fixed active mass.}

As in the corresponding case of Scenario A, fixing $\sum m_\mathrm{active}$ at the lower limit of each ordering gives results close to those of Case \textbf{2.1}. For SPA + DESI, we find 
$m_\mathrm{sterile}^\mathrm{eff}<0.0507\,\mathrm{eV}$ (NO) and $<0.0422\,\mathrm{eV}$ (IO), compared with $0.0480$ and $0.0387\,\mathrm{eV}$ in Case \textbf{2.1}, and $H_0=67.7^{+1.2}_{-1.3}$ (NO) and $67.6\pm1.3\,\mathrm{km\,s^{-1}\,Mpc^{-1}}$ (IO).

The second peak in the posterior of $\chi_\mathrm{active}$ found in Case \textbf{2.1} persists when $\sum m_\mathrm{active}$ is fixed, as seen in the linearly related $N_\mathrm{eff}^{\mathrm{active}}$ posteriors, see figures~\ref{fig:scenarioB_case3_IO} and~\ref{fig:scenarioB_case3_NO}, indicating that it does not originate solely from the prior volume associated with $\sum m_\mathrm{active}$. Since the IO floor lies further above the small neutrino masses preferred by DESI combined with CMB data, the second peak is more pronounced for IO, where $\chi_\mathrm{sterile}$ remains unconstrained at 95\% CL with SPA + DESI, than for NO, where SPA + DESI still yield $\chi_\mathrm{sterile}<0.887$. With SH0ES, the lower limit on $\chi_\mathrm{sterile}$ is again larger for IO than for NO, $0.217$ compared with $0.154$, as in Case \textbf{2.1}, where the corresponding limits are $0.256$ and $0.171$, respectively.

\begin{table}[t]
\centering\footnotesize\addtolength{\tabcolsep}{+0.5pt}
\def\arraystretch{1.25}
\resizebox{\textwidth}{!}{
\begin{tabular}{ccccc}
\multicolumn{5}{c}{\textbf{Case \textbf{B.2.3} IO}} \\ \hline
 & \textbf{SPA} & \textbf{SPA + DESI} & \makecell{\textbf{SPA + DESI +}\\\textbf{PP}} & \makecell{\textbf{SPA + DESI +}\\\textbf{PP + SH0ES}} \\
\hline
{\boldmath$\ln(10^{10} A_\mathrm{s})$} & $3.045^{+0.026}_{-0.024}$ & $3.065^{+0.026}_{-0.024}$ & $3.063^{+0.025}_{-0.023}$ & $3.079^{+0.025}_{-0.024}$\\
{\boldmath$n_\mathrm{s}$} & $0.956\pm0.013$ & $0.971\pm0.010$ & $0.9706^{+0.0098}_{-0.010}$ & $0.9841\pm0.0091$\\
{\boldmath$100\theta_\mathrm{s}$} & $1.04208\pm0.00063$ & $1.04200^{+0.00062}_{-0.00063}$ & $1.04200\pm0.00061$ & $1.04143^{+0.00058}_{-0.00056}$\\
{\boldmath$\Omega_\mathrm{b} h^2$} & $0.02216^{+0.00029}_{-0.00028}$ & $0.02243^{+0.00024}_{-0.00025}$ & $0.02240\pm0.00024$ & $0.02270^{+0.00022}_{-0.00023}$\\
{\boldmath$\Omega_\mathrm{c} h^2$} & $0.1167^{+0.0038}_{-0.0037}$ & $0.1160^{+0.0037}_{-0.0036}$ & $0.1161^{+0.0036}_{-0.0035}$ & $0.1207^{+0.0034}_{-0.0035}$\\
{\boldmath$\tau_\mathrm{reio}$} & $0.058^{+0.012}_{-0.011}$ & $0.067^{+0.013}_{-0.012}$ & $0.066^{+0.013}_{-0.012}$ & $0.068^{+0.014}_{-0.012}$\\
{\boldmath$m_\mathrm{sterile}^\mathrm{physical}\,[\mathrm{eV}]$} & $< 2.49$ & $< 2.01$ & $< 2.17$ & $< 0.0900$\\
{\boldmath$m_\mathrm{sterile}^\mathrm{eff}\,[\mathrm{eV}]$} & $< 0.197$ & $< 0.0422$ & $< 0.0442$ & $< 0.0415$\\
{\boldmath$\chi_\mathrm{active}$} & $0.83^{+0.15}_{-0.21}$ & $> 0.653$ & $> 0.654$ & $> 0.739$\\
{\boldmath$\chi_\mathrm{sterile}$} & $< 0.862$ & --- & --- & $> 0.217$\\
{\boldmath$N_\mathrm{eff}^\mathrm{active}$} & $2.54^{+0.45}_{-0.65}$ & $> 1.99$ & $> 1.99$ & $> 2.25$\\
{\boldmath$\Delta N_\mathrm{eff}$} & $< 0.873$ & --- & --- & $> 0.220$\\
{\boldmath$N_\mathrm{eff}$} & $2.80\pm0.23$ & $2.96\pm0.21$ & $2.96\pm0.20$ & $3.27\pm0.19$\\
{\boldmath$\Omega_\mathrm{m}$} & $0.335^{+0.022}_{-0.020}$ & $0.3052^{+0.0077}_{-0.0075}$ & $0.3064^{+0.0077}_{-0.0074}$ & $0.2983^{+0.0069}_{-0.0068}$\\
{\boldmath$H_0\,[\mathrm{km\,s^{-1}\,Mpc^{-1}}]$} & $64.8^{+2.0}_{-2.1}$ & $67.6\pm1.3$ & $67.5\pm1.3$ & $69.6\pm1.1$\\
{\boldmath$\sigma_8$} & $0.788^{+0.022}_{-0.026}$ & $0.803^{+0.015}_{-0.014}$ & $0.802\pm0.014$ & $0.818\pm0.014$\\
\hline
\hline
\multicolumn{5}{c}{\textbf{Case \textbf{B.2.3} NO}} \\ \hline
{\boldmath$\ln(10^{10} A_\mathrm{s})$} & $3.043^{+0.025}_{-0.024}$ & $3.060^{+0.025}_{-0.023}$ & $3.058^{+0.025}_{-0.023}$ & $3.073^{+0.024}_{-0.022}$\\
{\boldmath$n_\mathrm{s}$} & $0.957\pm0.013$ & $0.9702^{+0.0098}_{-0.010}$ & $0.9693^{+0.0095}_{-0.010}$ & $0.9824\pm0.0092$\\
{\boldmath$100\theta_\mathrm{s}$} & $1.04208^{+0.00065}_{-0.00063}$ & $1.04199^{+0.00062}_{-0.00058}$ & $1.04202^{+0.00062}_{-0.00059}$ & $1.04146^{+0.00059}_{-0.00057}$\\
{\boldmath$\Omega_\mathrm{b} h^2$} & $0.02218\pm0.00028$ & $0.02241\pm0.00024$ & $0.02238^{+0.00024}_{-0.00025}$ & $0.02267\pm0.00023$\\
{\boldmath$\Omega_\mathrm{c} h^2$} & $0.1166^{+0.0038}_{-0.0037}$ & $0.1160^{+0.0034}_{-0.0035}$ & $0.1160^{+0.0034}_{-0.0035}$ & $0.1205\pm0.0035$\\
{\boldmath$\tau_\mathrm{reio}$} & $0.058^{+0.012}_{-0.011}$ & $0.065\pm0.012$ & $0.064^{+0.013}_{-0.011}$ & $0.066^{+0.013}_{-0.012}$\\
{\boldmath$m_\mathrm{sterile}^\mathrm{physical}\,[\mathrm{eV}]$} & $< 2.48$ & $< 2.25$ & $< 2.33$ & $< 0.133$\\
{\boldmath$m_\mathrm{sterile}^\mathrm{eff}\,[\mathrm{eV}]$} & $< 0.210$ & $< 0.0507$ & $< 0.0545$ & $< 0.0489$\\
{\boldmath$\chi_\mathrm{active}$} & $0.84^{+0.14}_{-0.21}$ & $> 0.676$ & $> 0.677$ & $> 0.743$\\
{\boldmath$\chi_\mathrm{sterile}$} & $< 0.816$ & $< 0.887$ & --- & $> 0.154$\\
{\boldmath$N_\mathrm{eff}^\mathrm{active}$} & $2.56^{+0.44}_{-0.62}$ & $> 2.06$ & $> 2.06$ & $> 2.26$\\
{\boldmath$\Delta N_\mathrm{eff}$} & $< 0.827$ & $< 0.898$ & --- & $> 0.156$\\
{\boldmath$N_\mathrm{eff}$} & $2.81\pm0.23$ & $2.95\pm0.20$ & $2.94^{+0.19}_{-0.20}$ & $3.24\pm0.19$\\
{\boldmath$\Omega_\mathrm{m}$} & $0.330^{+0.022}_{-0.020}$ & $0.3037^{+0.0076}_{-0.0073}$ & $0.3050^{+0.0076}_{-0.0073}$ & $0.2971\pm0.0067$\\
{\boldmath$H_0\,[\mathrm{km\,s^{-1}\,Mpc^{-1}}]$} & $65.2^{+2.0}_{-2.2}$ & $67.7^{+1.2}_{-1.3}$ & $67.5^{+1.2}_{-1.3}$ & $69.6^{+1.2}_{-1.1}$\\
{\boldmath$\sigma_8$} & $0.793^{+0.023}_{-0.027}$ & $0.808\pm0.014$ & $0.807^{+0.014}_{-0.015}$ & $0.822\pm0.014$\\
\hline
\end{tabular}}
\caption{Marginalized 95\% CL constraints on the full set of parameters sampled in the MCMC for Case \textbf{2.3} of Scenario B, assuming both IO and NO cases. We also present constraints on selected derived parameters of interest. The symbol `---' denotes the absence of a 95\% CL bound within the adopted prior range.}
\label{tab:scenarioB_case3}
\end{table}

\paragraph{Summary of Scenario B.}

In all cases, the data constrain $m_\mathrm{sterile}^\mathrm{eff}$ much better than $\Delta N_\mathrm{eff}$ or $m_\mathrm{sterile}^\mathrm{physical}$. With SPA + DESI, the upper bounds on $m_\mathrm{sterile}^\mathrm{eff}$ lie between $0.039$ and $0.076\,\mathrm{eV}$, whereas $\Delta N_\mathrm{eff}$ is bounded at the level of $0.1$ only when the active radiation background is fixed (Cases \textbf{1.2} and \textbf{2.2}). For a sterile neutrino with a physical mass of about $1\,\mathrm{eV}$, these limits on $m_\mathrm{sterile}^\mathrm{eff}$ would correspond roughly to upper limits on $\Delta N_\mathrm{eff}$ between $0.04$ and $0.08$, that is, to a population far from thermalization. When the active radiation is free, $N_\mathrm{eff}$ is well determined but its split between active and sterile species is not.

Interestingly, allowing the active neutrino abundance to vary can also weaken the cosmological preference for NO over IO when DESI is included. This can be understood in terms of the freedom to reduce the late-time active neutrino energy density through $\chi_\mathrm{active}<1$, partially compensating for the larger minimum mass sum required by IO, as discussed in Case \textbf{2.1}.

Adding SH0ES shifts $N_\mathrm{eff}$, $\Omega_\mathrm{c}h^2$ and $H_0$ towards higher values. This shift and the associated increase in $n_\mathrm{s}$ follow the pattern discussed for Scenario A, Case \textbf{1.1}, in Sec.~\ref{subsec:scenarioA_results} (see also ref.~\cite{Planck:2018vyg}). When the active radiation contribution is fixed (Cases \textbf{1.2} and \textbf{2.2}), the inclusion of SH0ES favors a positively correlated branch in the $\Omega_\mathrm{c}h^2$--$H_0$ plane, approximately doubling the uncertainty on $\Omega_\mathrm{c}h^2$ while leaving that on $\Omega_\mathrm{m}$ almost unchanged. When the active radiation contribution is free, the positive correlation is already present, and the posterior of $\Omega_\mathrm{c}h^2$ shifts towards higher values with little change in its width.

In Scenario B, $\Omega_\mathrm{b}h^2$ also increases with $N_\mathrm{eff}$. In Case \textbf{1.1}, adding SH0ES raises $n_\mathrm{s}$ from $0.968^{+0.010}_{-0.011}$ to $0.9810^{+0.0090}_{-0.0091}$, and with SPA alone the posterior means of $n_\mathrm{s}$ in Cases \textbf{1.1} and \textbf{1.2} differ by about $0.013$, although their 95\% CL intervals overlap. With SPA alone, the posterior mean of $\sigma_8$ ranges from $0.777$ to $0.820$, with lower values of $\sigma_8$ generally accompanied by higher values of $\Omega_\mathrm{m}$.

The limits on $m_\mathrm{sterile}^\mathrm{eff}$ and $\sum m_\mathrm{active}$ change by at most about 20\% when SH0ES is added, indicating that the higher value of $H_0$ is accommodated primarily by extra radiation. Even so, the posterior mean of $H_0$ lies between $69.4$ and $69.8\,\mathrm{km\,s^{-1}\,Mpc^{-1}}$ in all cases, below the SH0ES value $H_0=73.04\pm1.04\,\mathrm{km\,s^{-1}\,Mpc^{-1}}$~\cite{Riess:2021jrx}, so that the extra radiation only partially alleviates the $H_0$ tension. Where SH0ES pushes $\chi_\mathrm{sterile}$ away from zero (Cases \textbf{2.1} and \textbf{2.3}), we obtain upper bounds on $m_\mathrm{sterile}^\mathrm{physical}$ between $0.077$ and $0.13\,\mathrm{eV}$, implying that this extra radiation must be carried by sterile neutrinos much lighter than the eV scale.

In Cases \textbf{2.1} and \textbf{2.3}, the prior $\chi_\mathrm{active}\leq1$ caps the active contribution at $N_\mathrm{eff}^\mathrm{SM}=3.044$, so that $\Delta N_\mathrm{eff}\geq N_\mathrm{eff}-3.044$. The lower limits on $\chi_\mathrm{sterile}$ obtained with SH0ES therefore depend on this prior and do not constitute a detection. Finally, as discussed in Sec.~\ref{sec:relation_scenarios}, flat priors on $\chi_\mathrm{sterile}$ and $m_\mathrm{sterile}^\mathrm{physical}$ weight the $(\Delta N_\mathrm{eff},m_\mathrm{sterile}^\mathrm{eff})$ plane differently from the thermal case of Scenario A, and a common upper bound on the physical mass does not imply a common prior range for $m_\mathrm{sterile}^\mathrm{eff}$~\cite{Planck:2013pxb}. These bounds alone should therefore not be interpreted as identifying the production mechanism.

\section{Conclusions}\label{conclusions}

In this work, we have studied the cosmological signatures of a light sterile neutrino under different assumptions about the active neutrino sector. Our analysis is motivated by the fact that recent combinations of CMB measurements favor values of $N_\mathrm{eff}$ slightly below the SM prediction of $N_\mathrm{eff}^\mathrm{SM}=3.044$, although still statistically consistent with it. In conventional cosmological analyses of sterile neutrinos, fixing the active contribution to its standard value imposes a lower bound on the total relativistic energy density, $N_\mathrm{eff}\geq3.044$, thereby restricting the allowed contribution of any additional species. However, the existence of three active neutrinos does not necessarily imply that their cosmological abundance must be the standard one. A reduced active neutrino contribution could therefore accommodate an additional sterile population even for a total $N_\mathrm{eff}$ below the SM prediction.

To investigate this possibility, we have performed, to our knowledge, the first systematic cosmological analysis allowing the abundances of the active neutrinos and a massive sterile neutrino to vary independently for both thermal and DW-like distributions. We parametrized the total relativistic energy density by explicitly separating the active and sterile contributions, $N_\mathrm{eff}=N_\mathrm{eff}^\mathrm{active}+\Delta N_\mathrm{eff}$. We considered two distinct descriptions of the sterile population: a thermal relic with a variable temperature (Scenario A) and a DW-like distribution (Scenario B). In both scenarios, while always considering a massive sterile species, we considered both massless and massive active neutrinos (including the two mass orderings in the massive case), with their contribution to $N_\mathrm{eff}$ either fixed to the SM prediction or free to vary. We tested these models against recent CMB measurements from {\it Planck}, ACT and SPT (SPA), combined with late-time probes, such as BAO measurements from DESI DR2 and the Pantheon+ Type Ia supernova sample. Finally, we studied the impact of including the SH0ES calibration.

Our results show that the cosmological constraints on the sterile neutrino abundance can depend strongly on the assumptions made about the active sector. Although cosmological observations tightly constrain the total $N_\mathrm{eff}$, their ability to distinguish the active contribution from the sterile one is limited, particularly when the sterile neutrino is sufficiently light. Consequently, relaxing the assumption of a standard active neutrino abundance can substantially increase the allowed contribution of the sterile species to the radiation density.

For a thermal relic (Scenario A), the 95\% CL upper bounds on $\Delta N_\mathrm{eff}$ range from $0.0165$ to $0.150$, depending on the dataset and the case considered, implying that a thermal state must be significantly colder than standard active neutrinos ($\Delta N_\mathrm{eff}^\mathrm{A}\propto T_\mathrm{sterile}^4$). Therefore, a fully thermalized species at the standard neutrino temperature is strongly disfavored by current data under the adopted priors, even when the active radiation contribution is allowed to vary. Moreover, the physical mass remains unconstrained within the prior adopted here.

For a DW-like distribution (Scenario B), the impact of relaxing the standard active neutrino abundance is particularly evident. For instance, with SPA + DESI and massless active neutrinos, allowing the active contribution to vary weakens the 95\% CL upper bound on $\Delta N_\mathrm{eff}$ by almost an order of magnitude, from $0.0878$ (Case \textbf{1.2}) to $0.777$ (Case \textbf{1.1}), despite the preference for a total $N_\mathrm{eff}=2.94\pm0.21$ in the latter case. When massive active neutrinos are considered, the ability to constrain $\Delta N_\mathrm{eff}$ is almost completely lost in several cases once the active contribution is allowed to vary, with the entire prior range becoming accessible. Conversely, when the active contribution is fixed to its standard value, SPA + DESI constrain $\Delta N_\mathrm{eff}$ at the level of $0.1$.

Nevertheless, the effective sterile neutrino mass remains tightly constrained across both scenarios, particularly when DESI is included. For SPA + DESI, the 95\% CL upper bounds on $m_\mathrm{sterile}^\mathrm{eff}$ range from $0.039$ to $0.076\,\mathrm{eV}$ across all the cases considered. This reflects the sensitivity of cosmological observations to the relativistic and non-relativistic energy densities of the neutrino sector and the more limited information they provide on the underlying momentum distributions. As discussed in Sec.~\ref{sec:relation_scenarios}, the different priors adopted on the physical parameters of the two scenarios induce different prior-volume effects in the $(\Delta N_\mathrm{eff},m_\mathrm{sterile}^\mathrm{eff})$ plane, which must be taken into account when interpreting the differences between the resulting constraints.

For both scenarios, when leaving the active contribution free and excluding the SH0ES calibration, we generally find values of $N_\mathrm{eff}^\mathrm{active}$ that are consistent with (or, for CMB-only measurements, slightly lower than) the SM prediction. For both mass orderings, the inclusion of DESI data leads to a significant tightening of the bounds on $\sum m_\mathrm{active}$. The possibility of reducing the active neutrino abundance is particularly interesting in light of the increasingly stringent cosmological bounds on the neutrino mass sum, which in some cases fall below the minimum values allowed by oscillation experiments. Although a reduced abundance can accommodate larger physical masses for a given late-time neutrino energy density, we find that the relaxation of the active neutrino mass bounds is generally modest. Overall, we find no robust statistical evidence for a non-standard active sector.

The inclusion of the SH0ES calibration raises $H_0$ in both scenarios, as expected, with a corresponding increase in the total $N_\mathrm{eff}$, given the positive correlation between the two parameters. However, the origin of this additional radiation differs between the two scenarios. In Scenario A, when the active contribution is free, the increase in $N_\mathrm{eff}$ is accommodated primarily by the active sector, while the sterile abundance remains tightly constrained. In Scenario B, when the active neutrinos are massive and their abundance is allowed to vary (Case \textbf{2.1} and Case \textbf{2.3}), the prior $\chi_\mathrm{active}\leq1$ prevents their contribution from exceeding the standard value, favoring a light and more abundant sterile population. The resulting lower bounds on the sterile abundance therefore depend on the assumed prior on the active sector and should not be interpreted as evidence for a sterile neutrino. None of the cases considered here provides a solution to the longstanding $H_0$ tension, although a partial alleviation is possible.

Overall, our results show that cosmological constraints on a sterile species strongly depend on the assumptions made about the active sector, together with the assumed momentum distribution and the choice of priors. In particular, a measurement of $N_\mathrm{eff}$ close to or even below the SM prediction does not necessarily exclude a sizable contribution from additional relativistic species. This highlights the importance of relaxing the assumption of a standard active neutrino abundance when assessing the cosmological viability of sterile neutrinos. Future observations sensitive to the small-scale matter power spectrum, such as Lyman-$\alpha$ forest or 21 cm cosmological measurements, could provide complementary information about the free-streaming properties of active and sterile neutrinos. These observations may help determine whether cosmological data can distinguish the two contributions and place more robust constraints on the properties of a light sterile neutrino.

\clearpage
\appendix
\section{Dependence of the $\Omega_\mathrm{c}h^2$--$H_0$ correlation on the sterile neutrino mass in Case B.1.2}

\begin{figure}[ht]
    \centering
    \includegraphics[width=\linewidth]{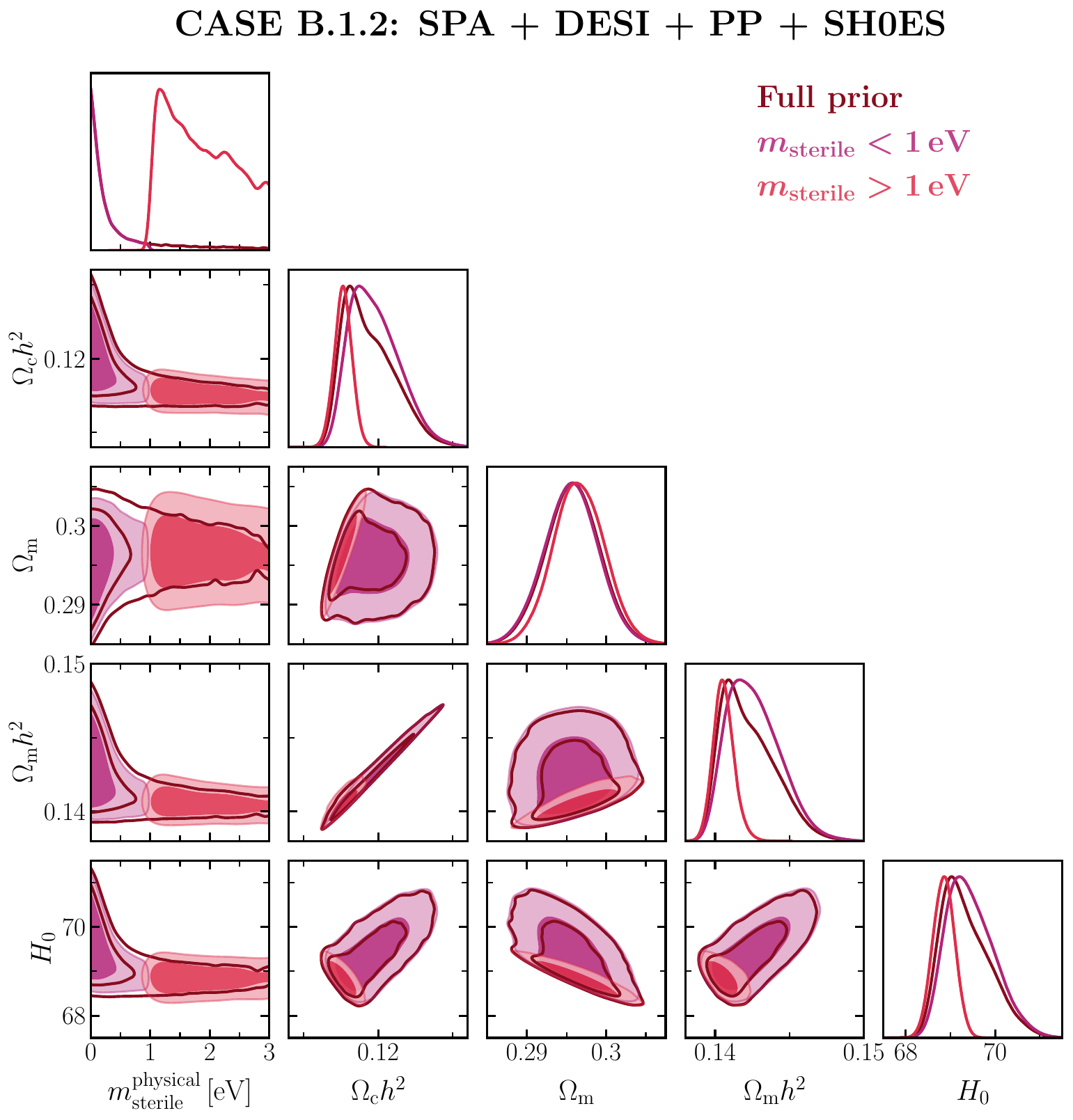}
    \caption{Marginalized posterior distributions and 68\% and 95\% CL contours for selected parameters in Case \textbf{1.2} of Scenario B, for SPA + DESI + PP + SH0ES. We compare the full posterior with those obtained by restricting the samples to $m_\mathrm{sterile}^\mathrm{physical}<1\,\mathrm{eV}$ and $m_\mathrm{sterile}^\mathrm{physical}>1\,\mathrm{eV}$, highlighting the origin of the change in the correlation between $\Omega_\mathrm{c}h^2$ and $H_0$.}
    \label{fig:scenarioB_masscut}
\end{figure}

In section~\ref{subsec:scenarioB_results}, for Case \textbf{B.1.2}, we showed that including the SH0ES calibration changes the sign of the correlation between $\Omega_\mathrm{c}h^2$ and $H_0$, and we attributed this to the low-mass region of the sterile neutrino parameter space. Here we test this explanation directly. In figure~\ref{fig:scenarioB_masscut}, we compare the full posterior for SPA + DESI + PP + SH0ES with the posteriors obtained by splitting the full sample into a low-mass region, $m_\mathrm{sterile}^\mathrm{physical}<1\,\mathrm{eV}$, and a high-mass region, $m_\mathrm{sterile}^\mathrm{physical}>1\,\mathrm{eV}$. We additionally show both $\Omega_\mathrm{m}$ and $\Omega_\mathrm{m}h^2$ to highlight the impact of restricting the sterile neutrino mass range.

The two subsets behave quite differently, explaining the change in correlation when the SH0ES calibration is included. The low-mass sample is indeed responsible for the positive correlation in the $\Omega_\mathrm{c}h^2$--$H_0$ plane. Small sterile neutrino masses allow for a larger radiation contribution with little additional late-time matter density. Since the CMB tightly constrains the epoch of matter--radiation equality, the extra radiation must be compensated by a higher physical matter density, mainly through an increase in $\Omega_\mathrm{c}h^2$, while the smaller sound horizon favors higher values of $H_0$. Interestingly, the accompanying increase in $H_0$ largely compensates for the increase in $\Omega_\mathrm{m}h^2$, leaving the posterior of $\Omega_\mathrm{m}$ almost unchanged.

The high-mass subset instead shows the negative correlation between $\Omega_\mathrm{c}h^2$ and $H_0$, as seen for the data combinations not including SH0ES and for Case \textbf{A.1.2}. The full posterior is the weighted superposition of the two, with the positively correlated branch arising from the low-mass region, where a larger sterile abundance is compatible with the stringent upper bound on $m_\mathrm{sterile}^\mathrm{eff}$.

\acknowledgments
H.C.\ is supported by the T.D.\ Lee Scholarship. H.C.\ also acknowledges support from COST Action CA21136 (CosmoVerse) through a Short-Term Scientific Mission (STSM) grant for his visit to the Instituto de F\'isica Corpuscular (IFIC) in Valencia, Spain. EDV is supported by a Royal Society Dorothy Hodgkin Research Fellowship. PG\ is supported by the SO project CEX2023-001292-S funded by the programme 
MCIU/AEI/10.13039/501100011033. This work is also supported by the grant PID2023-148162NB-C22 (OM, PG) and it has received funding from the European Union’s Horizon Europe programme under Marie Skłodowska-Curie Actions – Staff Exchanges (SE) grant agreement No 101086085 -ASYMMETRY (OM, PG). LV\ is supported by the Istituto Nazionale di Fisica Nucleare (INFN) through the Commissione Scientifica Nazionale 4 Iniziativa Specifica ``Quantum Universe'' (QGSKY), and Commissione Scientifica Nazionale 2 through QUAX and Einstein Telescope. This article is based upon work from COST Action CA21136 ``Addressing observational tensions in cosmology with systematics and fundamental physics'' (CosmoVerse), supported by COST (European Cooperation in Science and Technology). The authors acknowledge the use of High-Performance Computing resources from the IT Services at the University of Sheffield. PG\ would like to thank CERN, the University of Sheffield and the University of Southampton for their hospitality during the realization of this work. 

%++++++++++++++++++++++++++++++++
\bibliographystyle{JHEP}
\bibliography{biblio}

\providecommand{\href}[2]{#2}\begingroup\raggedright\begin{thebibliography}{100}

\bibitem{Lesgourgues:2006nd}
J.~Lesgourgues and S.~Pastor, \emph{{Massive neutrinos and cosmology}},
  \href{https://doi.org/10.1016/j.physrep.2006.04.001}{\emph{Phys. Rept.}
  {\bfseries 429} (2006) 307}
  [\href{https://arxiv.org/abs/astro-ph/0603494}{{\ttfamily
  astro-ph/0603494}}].

\bibitem{Wong:2011ip}
Y.Y.Y.~Wong, \emph{{Neutrino mass in cosmology: status and prospects}},
  \href{https://doi.org/10.1146/annurev-nucl-102010-130252}{\emph{Ann. Rev.
  Nucl. Part. Sci.} {\bfseries 61} (2011) 69}
  [\href{https://arxiv.org/abs/1111.1436}{{\ttfamily 1111.1436}}].

\bibitem{Archidiacono:2013fha}
M.~Archidiacono, E.~Giusarma, S.~Hannestad and O.~Mena, \emph{{Cosmic dark
  radiation and neutrinos}},
  \href{https://doi.org/10.1155/2013/191047}{\emph{Adv. High Energy Phys.}
  {\bfseries 2013} (2013) 191047}
  [\href{https://arxiv.org/abs/1307.0637}{{\ttfamily 1307.0637}}].

\bibitem{Lesgourgues:2014zoa}
J.~Lesgourgues and S.~Pastor, \emph{{Neutrino cosmology and Planck}},
  \href{https://doi.org/10.1088/1367-2630/16/6/065002}{\emph{New J. Phys.}
  {\bfseries 16} (2014) 065002}
  [\href{https://arxiv.org/abs/1404.1740}{{\ttfamily 1404.1740}}].

\bibitem{Lattanzi:2017ubx}
M.~Lattanzi and M.~Gerbino, \emph{{Status of neutrino properties and future
  prospects - Cosmological and astrophysical constraints}},
  \href{https://doi.org/10.3389/fphy.2017.00070}{\emph{Front. in Phys.}
  {\bfseries 5} (2018) 70} [\href{https://arxiv.org/abs/1712.07109}{{\ttfamily
  1712.07109}}].

\bibitem{DiValentino:2024xsv}
E.~Di~Valentino, S.~Gariazzo and O.~Mena, \emph{{Neutrinos in Cosmology}},
  \href{https://arxiv.org/abs/2404.19322}{{\ttfamily 2404.19322}}.

\bibitem{Giusarma:2014zza}
E.~Giusarma, E.~Di~Valentino, M.~Lattanzi, A.~Melchiorri and O.~Mena,
  \emph{{Relic Neutrinos, thermal axions and cosmology in early 2014}},
  \href{https://doi.org/10.1103/PhysRevD.90.043507}{\emph{Phys. Rev. D}
  {\bfseries 90} (2014) 043507}
  [\href{https://arxiv.org/abs/1403.4852}{{\ttfamily 1403.4852}}].

\bibitem{Gerbino:2016ehw}
M.~Gerbino, M.~Lattanzi, O.~Mena and K.~Freese, \emph{{A novel approach to
  quantifying the sensitivity of current and future cosmological datasets to
  the neutrino mass ordering through Bayesian hierarchical modeling}},
  \href{https://doi.org/10.1016/j.physletb.2017.10.052}{\emph{Phys. Lett. B}
  {\bfseries 775} (2017) 239}
  [\href{https://arxiv.org/abs/1611.07847}{{\ttfamily 1611.07847}}].

\bibitem{Vagnozzi:2017ovm}
S.~Vagnozzi, E.~Giusarma, O.~Mena, K.~Freese, M.~Gerbino, S.~Ho et~al.,
  \emph{{Unveiling $\nu$ secrets with cosmological data: neutrino masses and
  mass hierarchy}},
  \href{https://doi.org/10.1103/PhysRevD.96.123503}{\emph{Phys. Rev. D}
  {\bfseries 96} (2017) 123503}
  [\href{https://arxiv.org/abs/1701.08172}{{\ttfamily 1701.08172}}].

\bibitem{Archidiacono:2020dvx}
M.~Archidiacono, S.~Hannestad and J.~Lesgourgues, \emph{{What will it take to
  measure individual neutrino mass states using cosmology?}},
  \href{https://doi.org/10.1088/1475-7516/2020/09/021}{\emph{JCAP} {\bfseries
  09} (2020) 021} [\href{https://arxiv.org/abs/2003.03354}{{\ttfamily
  2003.03354}}].

\bibitem{Lattanzi:2020iik}
M.~Lattanzi, M.~Gerbino, K.~Freese, G.~Kane and J.W.F.~Valle, \emph{{Cornering
  (quasi) degenerate neutrinos with cosmology}},
  \href{https://doi.org/10.1007/JHEP10(2020)213}{\emph{JHEP} {\bfseries 10}
  (2020) 213} [\href{https://arxiv.org/abs/2007.01650}{{\ttfamily
  2007.01650}}].

\bibitem{DiValentino:2021hoh}
E.~Di~Valentino, S.~Gariazzo and O.~Mena, \emph{{Most constraining cosmological
  neutrino mass bounds}},
  \href{https://doi.org/10.1103/PhysRevD.104.083504}{\emph{Phys. Rev. D}
  {\bfseries 104} (2021) 083504}
  [\href{https://arxiv.org/abs/2106.15267}{{\ttfamily 2106.15267}}].

\bibitem{DiValentino:2021imh}
E.~Di~Valentino and A.~Melchiorri, \emph{{Neutrino Mass Bounds in the Era of
  Tension Cosmology}},
  \href{https://doi.org/10.3847/2041-8213/ac6ef5}{\emph{Astrophys. J. Lett.}
  {\bfseries 931} (2022) L18}
  [\href{https://arxiv.org/abs/2112.02993}{{\ttfamily 2112.02993}}].

\bibitem{Jimenez:2022dkn}
R.~Jimenez, C.~Pena-Garay, K.~Short, F.~Simpson and L.~Verde, \emph{{Neutrino
  masses and mass hierarchy: evidence for the normal hierarchy}},
  \href{https://doi.org/10.1088/1475-7516/2022/09/006}{\emph{JCAP} {\bfseries
  09} (2022) 006} [\href{https://arxiv.org/abs/2203.14247}{{\ttfamily
  2203.14247}}].

\bibitem{Tanseri:2022zfe}
I.~Tanseri, S.~Hagstotz, S.~Vagnozzi, E.~Giusarma and K.~Freese, \emph{{Updated
  neutrino mass constraints from galaxy clustering and CMB lensing-galaxy
  cross-correlation measurements}},
  \href{https://doi.org/10.1016/j.jheap.2022.07.002}{\emph{JHEAp} {\bfseries
  36} (2022) 1} [\href{https://arxiv.org/abs/2207.01913}{{\ttfamily
  2207.01913}}].

\bibitem{diValentino:2022njd}
E.~di~Valentino, S.~Gariazzo and O.~Mena, \emph{{Model marginalized constraints
  on neutrino properties from cosmology}},
  \href{https://doi.org/10.1103/PhysRevD.106.043540}{\emph{Phys. Rev. D}
  {\bfseries 106} (2022) 043540}
  [\href{https://arxiv.org/abs/2207.05167}{{\ttfamily 2207.05167}}].

\bibitem{DiValentino:2023fei}
E.~Di~Valentino, S.~Gariazzo, W.~Giar{\`e} and O.~Mena, \emph{{Impact of the
  damping tail on neutrino mass constraints}},
  \href{https://doi.org/10.1103/PhysRevD.108.083509}{\emph{Phys. Rev. D}
  {\bfseries 108} (2023) 083509}
  [\href{https://arxiv.org/abs/2305.12989}{{\ttfamily 2305.12989}}].

\bibitem{Safi:2024bta}
S.~Safi, M.~Farhang, O.~Mena and E.~Di~Valentino, \emph{{Semiblind
  reconstruction of the history of effective number of neutrinos using CMB
  data}}, \href{https://doi.org/10.1103/PhysRevD.110.103513}{\emph{Phys. Rev.
  D} {\bfseries 110} (2024) 103513}
  [\href{https://arxiv.org/abs/2404.01457}{{\ttfamily 2404.01457}}].

\bibitem{Jiang:2024viw}
J.-Q.~Jiang, W.~Giar{\`e}, S.~Gariazzo, M.G.~Dainotti, E.~Di~Valentino, O.~Mena
  et~al., \emph{{Neutrino cosmology after DESI: tightest mass upper limits,
  preference for the normal ordering, and tension with terrestrial
  observations}},
  \href{https://doi.org/10.1088/1475-7516/2025/01/153}{\emph{JCAP} {\bfseries
  01} (2025) 153} [\href{https://arxiv.org/abs/2407.18047}{{\ttfamily
  2407.18047}}].

\bibitem{RoyChoudhury:2024wri}
S.~Roy~Choudhury and T.~Okumura, \emph{{Updated Cosmological Constraints in
  Extended Parameter Space with Planck PR4, DESI Baryon Acoustic Oscillations,
  and Supernovae: Dynamical Dark Energy, Neutrino Masses, Lensing Anomaly, and
  the Hubble Tension}},
  \href{https://doi.org/10.3847/2041-8213/ad8c26}{\emph{Astrophys. J. Lett.}
  {\bfseries 976} (2024) L11}
  [\href{https://arxiv.org/abs/2409.13022}{{\ttfamily 2409.13022}}].

\bibitem{Reboucas:2024smm}
J.~Rebou{\c{c}}as, D.H.F.~de~Souza, K.~Zhong, V.~Miranda and R.~Rosenfeld,
  \emph{{Investigating late-time dark energy and massive neutrinos in light of
  DESI Y1 BAO}},
  \href{https://doi.org/10.1088/1475-7516/2025/02/024}{\emph{JCAP} {\bfseries
  02} (2025) 024} [\href{https://arxiv.org/abs/2408.14628}{{\ttfamily
  2408.14628}}].

\bibitem{Loverde:2024nfi}
M.~Loverde and Z.J.~Weiner, \emph{{Massive neutrinos and cosmic composition}},
  \href{https://doi.org/10.1088/1475-7516/2024/12/048}{\emph{JCAP} {\bfseries
  12} (2024) 048} [\href{https://arxiv.org/abs/2410.00090}{{\ttfamily
  2410.00090}}].

\bibitem{Wang:2025ker}
D.~Wang, O.~Mena, E.~Di~Valentino and S.~Gariazzo, \emph{{Scale and redshift
  dependent limits on cosmic neutrino properties}},
  \href{https://doi.org/10.1103/6m5f-xn8r}{\emph{Phys. Rev. D} {\bfseries 112}
  (2025) 063555} [\href{https://arxiv.org/abs/2503.18745}{{\ttfamily
  2503.18745}}].

\bibitem{Ladeira:2026jne}
A.~Ladeira, R.C.~Nunes, S.~Pan and W.~Yang, \emph{{Joint constraints on
  neutrinos and dynamical dark energy in minimally modified gravity}},
  \href{https://doi.org/10.1103/q1ng-2xvp}{\emph{Phys. Rev. D} {\bfseries 113}
  (2026) 083503} [\href{https://arxiv.org/abs/2601.02077}{{\ttfamily
  2601.02077}}].

\bibitem{Montandon:2026vuc}
T.~Montandon, V.~Poulin, T.~Rink and T.~Schwetz, \emph{{Neutrino mass limits
  and decaying dark matter: background evolution versus perturbations}},
  \href{https://doi.org/10.1088/1475-7516/2026/06/022}{\emph{JCAP} {\bfseries
  06} (2026) 022} [\href{https://arxiv.org/abs/2603.03284}{{\ttfamily
  2603.03284}}].

\bibitem{Akita:2020szl}
K.~Akita and M.~Yamaguchi, \emph{{A precision calculation of relic neutrino
  decoupling}},
  \href{https://doi.org/10.1088/1475-7516/2020/08/012}{\emph{JCAP} {\bfseries
  08} (2020) 012} [\href{https://arxiv.org/abs/2005.07047}{{\ttfamily
  2005.07047}}].

\bibitem{Bennett:2020zkv}
J.J.~Bennett, G.~Buldgen, P.F.~De~Salas, M.~Drewes, S.~Gariazzo, S.~Pastor
  et~al., \emph{{Towards a precision calculation of $N_{\rm eff}$ in the
  Standard Model II: Neutrino decoupling in the presence of flavour
  oscillations and finite-temperature QED}},
  \href{https://doi.org/10.1088/1475-7516/2021/04/073}{\emph{JCAP} {\bfseries
  04} (2021) 073} [\href{https://arxiv.org/abs/2012.02726}{{\ttfamily
  2012.02726}}].

\bibitem{Cielo:2023bqp}
M.~Cielo, M.~Escudero, G.~Mangano and O.~Pisanti, \emph{{Neff in the Standard
  Model at NLO is 3.043}},
  \href{https://doi.org/10.1103/PhysRevD.108.L121301}{\emph{Phys. Rev. D}
  {\bfseries 108} (2023) L121301}
  [\href{https://arxiv.org/abs/2306.05460}{{\ttfamily 2306.05460}}].

\bibitem{Froustey:2020mcq}
J.~Froustey, C.~Pitrou and M.C.~Volpe, \emph{{Neutrino decoupling including
  flavour oscillations and primordial nucleosynthesis}},
  \href{https://doi.org/10.1088/1475-7516/2020/12/015}{\emph{JCAP} {\bfseries
  12} (2020) 015} [\href{https://arxiv.org/abs/2008.01074}{{\ttfamily
  2008.01074}}].

\bibitem{Escudero:2025kej}
M.~Escudero, G.~Jackson, M.~Laine and S.~Sandner, \emph{{Fast and flexible
  neutrino decoupling. Part I. The~Standard~Model}},
  \href{https://doi.org/10.1088/1475-7516/2026/02/046}{\emph{JCAP} {\bfseries
  02} (2026) 046} [\href{https://arxiv.org/abs/2511.04747}{{\ttfamily
  2511.04747}}].

\bibitem{Bennett:2019ewm}
J.J.~Bennett, G.~Buldgen, M.~Drewes and Y.Y.Y.~Wong, \emph{{Towards a precision
  calculation of the effective number of neutrinos $N_{\rm eff}$ in the
  Standard Model I: the QED equation of state}},
  \href{https://doi.org/10.1088/1475-7516/2020/03/003}{\emph{JCAP} {\bfseries
  03} (2020) 003} [\href{https://arxiv.org/abs/1911.04504}{{\ttfamily
  1911.04504}}].

\bibitem{Drewes:2024wbw}
M.~Drewes, Y.~Georis, M.~Klasen, L.P.~Wiggering and Y.Y.Y.~Wong, \emph{{Towards
  a precision calculation of N $_{eff}$ in the Standard Model. Part III.
  Improved estimate of NLO contributions to the collision integral}},
  \href{https://doi.org/10.1088/1475-7516/2024/06/032}{\emph{JCAP} {\bfseries
  06} (2024) 032} [\href{https://arxiv.org/abs/2402.18481}{{\ttfamily
  2402.18481}}].

\bibitem{Binder:2024vmy}
T.~Binder, M.~Drewes, Y.~Georis, M.~Klasen, G.~Pierobon and Y.Y.Y.~Wong,
  \emph{{Towards a precision calculation of N $_{eff}$ in the Standard Model
  IV: Estimating the impact of positronium formation}},
  \href{https://doi.org/10.1088/1475-7516/2025/10/069}{\emph{JCAP} {\bfseries
  10} (2025) 069} [\href{https://arxiv.org/abs/2411.14091}{{\ttfamily
  2411.14091}}].

\bibitem{Planck:2018vyg}
{\scshape Planck} collaboration, \emph{{Planck 2018 results. VI. Cosmological
  parameters}},
  \href{https://doi.org/10.1051/0004-6361/201833910}{\emph{Astron. Astrophys.}
  {\bfseries 641} (2020) A6}
  [\href{https://arxiv.org/abs/1807.06209}{{\ttfamily 1807.06209}}].

\bibitem{AtacamaCosmologyTelescope:2025nti}
{\scshape Atacama Cosmology Telescope} collaboration, \emph{{The Atacama
  Cosmology Telescope: DR6 constraints on extended cosmological models}},
  \href{https://doi.org/10.1088/1475-7516/2025/11/063}{\emph{JCAP} {\bfseries
  11} (2025) 063} [\href{https://arxiv.org/abs/2503.14454}{{\ttfamily
  2503.14454}}].

\bibitem{SPT-3G:2025bzu}
{\scshape SPT-3G} collaboration, \emph{{SPT-3G D1: CMB temperature and
  polarization power spectra and cosmology from 2019 and 2020 observations of
  the SPT-3G main field}}, \href{https://doi.org/10.1103/7wt3-9v2y}{\emph{Phys.
  Rev. D} {\bfseries 113} (2026) 083504}
  [\href{https://arxiv.org/abs/2506.20707}{{\ttfamily 2506.20707}}].

\bibitem{Hannestad:2003ye}
S.~Hannestad and G.~Raffelt, \emph{{Cosmological mass limits on neutrinos,
  axions, and other light particles}},
  \href{https://doi.org/10.1088/1475-7516/2004/04/008}{\emph{JCAP} {\bfseries
  04} (2004) 008} [\href{https://arxiv.org/abs/hep-ph/0312154}{{\ttfamily
  hep-ph/0312154}}].

\bibitem{Acero:2008rh}
M.A.~Acero and J.~Lesgourgues, \emph{{Cosmological constraints on a light
  non-thermal sterile neutrino}},
  \href{https://doi.org/10.1103/PhysRevD.79.045026}{\emph{Phys. Rev. D}
  {\bfseries 79} (2009) 045026}
  [\href{https://arxiv.org/abs/0812.2249}{{\ttfamily 0812.2249}}].

\bibitem{Giusarma:2011ex}
E.~Giusarma, M.~Corsi, M.~Archidiacono, R.~de~Putter, A.~Melchiorri, O.~Mena
  et~al., \emph{{Constraints on massive sterile neutrino species from current
  and future cosmological data}},
  \href{https://doi.org/10.1103/PhysRevD.83.115023}{\emph{Phys. Rev. D}
  {\bfseries 83} (2011) 115023}
  [\href{https://arxiv.org/abs/1102.4774}{{\ttfamily 1102.4774}}].

\bibitem{Hamann:2011ge}
J.~Hamann, S.~Hannestad, G.G.~Raffelt and Y.Y.Y.~Wong, \emph{{Sterile neutrinos
  with eV masses in cosmology: How disfavoured exactly?}},
  \href{https://doi.org/10.1088/1475-7516/2011/09/034}{\emph{JCAP} {\bfseries
  09} (2011) 034} [\href{https://arxiv.org/abs/1108.4136}{{\ttfamily
  1108.4136}}].

\bibitem{Hagstotz:2020ukm}
S.~Hagstotz, P.F.~de~Salas, S.~Gariazzo, M.~Gerbino, M.~Lattanzi, S.~Vagnozzi
  et~al., \emph{{Bounds on light sterile neutrino mass and mixing from
  cosmology and laboratory searches}},
  \href{https://doi.org/10.1103/PhysRevD.104.123524}{\emph{Phys. Rev. D}
  {\bfseries 104} (2021) 123524}
  [\href{https://arxiv.org/abs/2003.02289}{{\ttfamily 2003.02289}}].

\bibitem{DiValentino:2021rjj}
E.~Di~Valentino, S.~Gariazzo, C.~Giunti, O.~Mena, S.~Pan and W.~Yang,
  \emph{{Minimal dark energy: Key to sterile neutrino and Hubble constant
  tensions?}}, \href{https://doi.org/10.1103/PhysRevD.105.103511}{\emph{Phys.
  Rev. D} {\bfseries 105} (2022) 103511}
  [\href{https://arxiv.org/abs/2110.03990}{{\ttfamily 2110.03990}}].

\bibitem{Dasgupta:2021ies}
B.~Dasgupta and J.~Kopp, \emph{{Sterile Neutrinos}},
  \href{https://doi.org/10.1016/j.physrep.2021.06.002}{\emph{Phys. Rept.}
  {\bfseries 928} (2021) 1} [\href{https://arxiv.org/abs/2106.05913}{{\ttfamily
  2106.05913}}].

\bibitem{Archidiacono:2022ich}
M.~Archidiacono and S.~Gariazzo, \emph{{Two Sides of the Same Coin: Sterile
  Neutrinos and Dark Radiation, Status and Perspectives}},
  \href{https://doi.org/10.3390/universe8030175}{\emph{Universe} {\bfseries 8}
  (2022) 175} [\href{https://arxiv.org/abs/2201.10319}{{\ttfamily
  2201.10319}}].

\bibitem{Pan:2023frx}
S.~Pan, O.~Seto, T.~Takahashi and Y.~Toda, \emph{{Constraints on sterile
  neutrinos and the cosmological tensions}},
  \href{https://doi.org/10.1103/PhysRevD.110.083524}{\emph{Phys. Rev. D}
  {\bfseries 110} (2024) 083524}
  [\href{https://arxiv.org/abs/2312.15435}{{\ttfamily 2312.15435}}].

\bibitem{Ladeira:2026pck}
A.~Ladeira, R.C.~Nunes, E.~Di~Valentino and S.~Gariazzo, \emph{{Are
  cosmological data excluding sterile neutrinos or only the fully thermalized
  limit?}}, \href{https://doi.org/10.1103/5p7m-l2yd}{\emph{Phys. Rev. D}
  {\bfseries 114} (2026) 043511}
  [\href{https://arxiv.org/abs/2606.21518}{{\ttfamily 2606.21518}}].

\bibitem{Silva:2026ine}
E.~Silva, A.~Ladeira, R.C.~Nunes and E.~Di~Valentino, \emph{{Hunting Thermal
  Relics in the DESI DR1 Lya Forest}},
  \href{https://arxiv.org/abs/2609.22581}{{\ttfamily 2609.22581}}.

\bibitem{Kashyap:2026zsn}
G.~Kashyap and K.L.~Pandey, \emph{{Partially Thermalized eV-Scale Sterile
  Neutrinos in Dynamical Dark Energy and Non-Flat Cosmologies}},
  \href{https://arxiv.org/abs/2610.10585}{{\ttfamily 2610.10585}}.

\bibitem{Dodelson:1993je}
S.~Dodelson and L.M.~Widrow, \emph{{Sterile-neutrinos as dark matter}},
  \href{https://doi.org/10.1103/PhysRevLett.72.17}{\emph{Phys. Rev. Lett.}
  {\bfseries 72} (1994) 17}
  [\href{https://arxiv.org/abs/hep-ph/9303287}{{\ttfamily hep-ph/9303287}}].

\bibitem{Capozzi:2017ipn}
F.~Capozzi, E.~Di~Valentino, E.~Lisi, A.~Marrone, A.~Melchiorri and A.~Palazzo,
  \emph{{Global constraints on absolute neutrino masses and their ordering}},
  \href{https://doi.org/10.1103/PhysRevD.95.096014}{\emph{Phys. Rev. D}
  {\bfseries 95} (2017) 096014}
  [\href{https://arxiv.org/abs/1703.04471}{{\ttfamily 1703.04471}}].

\bibitem{Capozzi:2021fjo}
F.~Capozzi, E.~Di~Valentino, E.~Lisi, A.~Marrone, A.~Melchiorri and A.~Palazzo,
  \emph{{Unfinished fabric of the three neutrino paradigm}},
  \href{https://doi.org/10.1103/PhysRevD.104.083031}{\emph{Phys. Rev. D}
  {\bfseries 104} (2021) 083031}
  [\href{https://arxiv.org/abs/2107.00532}{{\ttfamily 2107.00532}}].

\bibitem{Esteban:2024eli}
I.~Esteban, M.C.~Gonzalez-Garcia, M.~Maltoni, I.~Martinez-Soler, J.P.~Pinheiro
  and T.~Schwetz, \emph{{NuFit-6.0: updated global analysis of three-flavor
  neutrino oscillations}},
  \href{https://doi.org/10.1007/JHEP12(2024)216}{\emph{JHEP} {\bfseries 12}
  (2024) 216} [\href{https://arxiv.org/abs/2410.05380}{{\ttfamily
  2410.05380}}].

\bibitem{Capozzi:2025wyn}
F.~Capozzi, W.~Giar{\`e}, E.~Lisi, A.~Marrone, A.~Melchiorri and A.~Palazzo,
  \emph{{Neutrino masses and mixing: Entering the era of subpercent
  precision}}, \href{https://doi.org/10.1103/PhysRevD.111.093006}{\emph{Phys.
  Rev. D} {\bfseries 111} (2025) 093006}
  [\href{https://arxiv.org/abs/2503.07752}{{\ttfamily 2503.07752}}].

\bibitem{Couchot:2017pvz}
F.~Couchot, S.~Henrot-Versill{\'e}, O.~Perdereau, S.~Plaszczynski,
  B.~Rouill{\'e}~d'Orfeuil, M.~Spinelli et~al., \emph{{Cosmological constraints
  on the neutrino mass including systematic uncertainties}},
  \href{https://doi.org/10.1051/0004-6361/201730927}{\emph{Astron. Astrophys.}
  {\bfseries 606} (2017) A104}
  [\href{https://arxiv.org/abs/1703.10829}{{\ttfamily 1703.10829}}].

\bibitem{Palanque-Delabrouille:2019iyz}
N.~Palanque-Delabrouille, C.~Y{\`e}che, N.~Sch{\"o}neberg, J.~Lesgourgues,
  M.~Walther, S.~Chabanier et~al., \emph{{Hints, neutrino bounds and WDM
  constraints from SDSS DR14 Lyman-$\alpha$ and Planck full-survey data}},
  \href{https://doi.org/10.1088/1475-7516/2020/04/038}{\emph{JCAP} {\bfseries
  04} (2020) 038} [\href{https://arxiv.org/abs/1911.09073}{{\ttfamily
  1911.09073}}].

\bibitem{eBOSS:2020yzd}
{\scshape eBOSS} collaboration, \emph{{Completed SDSS-IV extended Baryon
  Oscillation Spectroscopic Survey: Cosmological implications from two decades
  of spectroscopic surveys at the Apache Point Observatory}},
  \href{https://doi.org/10.1103/PhysRevD.103.083533}{\emph{Phys. Rev. D}
  {\bfseries 103} (2021) 083533}
  [\href{https://arxiv.org/abs/2007.08991}{{\ttfamily 2007.08991}}].

\bibitem{Wang:2024hen}
D.~Wang, O.~Mena, E.~Di~Valentino and S.~Gariazzo, \emph{{Updating neutrino
  mass constraints with background measurements}},
  \href{https://doi.org/10.1103/PhysRevD.110.103536}{\emph{Phys. Rev. D}
  {\bfseries 110} (2024) 103536}
  [\href{https://arxiv.org/abs/2405.03368}{{\ttfamily 2405.03368}}].

\bibitem{DESI:2025zgx}
{\scshape DESI} collaboration, \emph{{DESI DR2 results. II. Measurements of
  baryon acoustic oscillations and cosmological constraints}},
  \href{https://doi.org/10.1103/tr6y-kpc6}{\emph{Phys. Rev. D} {\bfseries 112}
  (2025) 083515} [\href{https://arxiv.org/abs/2503.14738}{{\ttfamily
  2503.14738}}].

\bibitem{Elbers:2025vlz}
W.~Elbers et~al., \emph{{Constraints on neutrino physics from DESI DR2 BAO and
  DR1 full shape}}, \href{https://doi.org/10.1103/w9pk-xsk7}{\emph{Phys. Rev.
  D} {\bfseries 112} (2025) 083513}
  [\href{https://arxiv.org/abs/2503.14744}{{\ttfamily 2503.14744}}].

\bibitem{Jimenez:2026ycn}
R.~Jimenez, C.~Pe{\~n}a~Garay, F.~Simpson and L.~Verde, \emph{{From Evidence to
  Evident: Decisive Cosmological Evidence for the Normal Neutrino Mass
  Hierarchy}},  \href{https://arxiv.org/abs/2606.18987}{{\ttfamily
  2606.18987}}.

\bibitem{Craig:2024tky}
N.~Craig, D.~Green, J.~Meyers and S.~Rajendran, \emph{{No {\ensuremath{\nu}}s
  is Good News}}, \href{https://doi.org/10.1007/JHEP09(2024)097}{\emph{JHEP}
  {\bfseries 09} (2024) 097}
  [\href{https://arxiv.org/abs/2405.00836}{{\ttfamily 2405.00836}}].

\bibitem{Green:2024xbb}
D.~Green and J.~Meyers, \emph{{Cosmological preference for a negative neutrino
  mass}}, \href{https://doi.org/10.1103/PhysRevD.111.083507}{\emph{Phys. Rev.
  D} {\bfseries 111} (2025) 083507}
  [\href{https://arxiv.org/abs/2407.07878}{{\ttfamily 2407.07878}}].

\bibitem{Naredo-Tuero:2024sgf}
D.~Naredo-Tuero, M.~Escudero, E.~Fern{\'a}ndez-Mart{\'\i}nez, X.~Marcano and
  V.~Poulin, \emph{{Critical look at the cosmological neutrino mass bound}},
  \href{https://doi.org/10.1103/PhysRevD.110.123537}{\emph{Phys. Rev. D}
  {\bfseries 110} (2024) 123537}
  [\href{https://arxiv.org/abs/2407.13831}{{\ttfamily 2407.13831}}].

\bibitem{Elbers:2024sha}
W.~Elbers, C.S.~Frenk, A.~Jenkins, B.~Li and S.~Pascoli, \emph{{Negative
  neutrino masses as a mirage of dark energy}},
  \href{https://doi.org/10.1103/PhysRevD.111.063534}{\emph{Phys. Rev. D}
  {\bfseries 111} (2025) 063534}
  [\href{https://arxiv.org/abs/2407.10965}{{\ttfamily 2407.10965}}].

\bibitem{Graham:2025dqn}
P.W.~Graham, D.~Green and J.~Meyers, \emph{{New interpretations of the
  cosmological preference for a negative neutrino mass}},
  \href{https://doi.org/10.1103/1bqb-qlrj}{\emph{Phys. Rev. D} {\bfseries 113}
  (2026) 043514} [\href{https://arxiv.org/abs/2508.20999}{{\ttfamily
  2508.20999}}].

\bibitem{Giare:2026ndf}
W.~Giar{\`e}, T.-N.~Li, E.~Di~Valentino, G.-H.~Du, J.~Sakstein and X.~Zhang,
  \emph{{Back to Positive Neutrino Mass at Higher $H_0$?}},
  \href{https://arxiv.org/abs/2612.25025}{{\ttfamily 2612.25025}}.

\bibitem{Gariazzo:2018pei}
S.~Gariazzo, M.~Archidiacono, P.F.~de~Salas, O.~Mena, C.A.~Ternes and
  M.~T{\'o}rtola, \emph{{Neutrino masses and their ordering: Global Data,
  Priors and Models}},
  \href{https://doi.org/10.1088/1475-7516/2018/03/011}{\emph{JCAP} {\bfseries
  03} (2018) 011} [\href{https://arxiv.org/abs/1801.04946}{{\ttfamily
  1801.04946}}].

\bibitem{Vagnozzi:2018pwo}
S.~Vagnozzi, T.~Brinckmann, M.~Archidiacono, K.~Freese, M.~Gerbino,
  J.~Lesgourgues et~al., \emph{{Bias due to neutrinos must not uncorrect'd
  go}}, \href{https://doi.org/10.1088/1475-7516/2018/09/001}{\emph{JCAP}
  {\bfseries 09} (2018) 001}
  [\href{https://arxiv.org/abs/1807.04672}{{\ttfamily 1807.04672}}].

\bibitem{Sharma:2025iux}
R.K.~Sharma and J.~Lesgourgues, \emph{{Constraints on neutrino mass and dark
  energy agnostic to the sound horizon}},
  \href{https://doi.org/10.1088/1475-7516/2026/02/034}{\emph{JCAP} {\bfseries
  02} (2026) 034} [\href{https://arxiv.org/abs/2510.15835}{{\ttfamily
  2510.15835}}].

\bibitem{Cozzumbo:2025ewt}
A.~Cozzumbo, M.~Atzori~Corona, R.~Murgia, M.~Archidiacono and M.~Cadeddu,
  \emph{{A short blanket for cosmology: the CMB lensing anomaly behind the
  preference for a negative neutrino mass}},
  \href{https://arxiv.org/abs/2511.01967}{{\ttfamily 2511.01967}}.

\bibitem{Gorbunov:2026sly}
D.~Gorbunov and N.~Nedelko, \emph{{Changing constraints on
  {\ensuremath{\sum}}m{\ensuremath{\nu}} from SPT-3G 2018 to D1 in the context
  of DESI DR2}},
  \href{https://doi.org/10.1016/j.physletb.2026.140659}{\emph{Phys. Lett. B}
  {\bfseries 879} (2026) 140659}
  [\href{https://arxiv.org/abs/2601.16277}{{\ttfamily 2601.16277}}].

\bibitem{Cheng:2026ncb}
H.~Cheng, E.~Di~Valentino, L.A.~Anchordoqui and J.~Chluba, \emph{{A Varying
  Electron-Mass Solution to the $H_0$ and Neutrino-Mass Tensions}},
  \href{https://arxiv.org/abs/2612.25042}{{\ttfamily 2612.25042}}.

\bibitem{Giare:2025ath}
W.~Giar{\`e}, O.~Mena, E.~Specogna and E.~Di~Valentino, \emph{{Neutrino mass
  tension or suppressed growth rate of matter perturbations?}},
  \href{https://doi.org/10.1103/njfc-pd1w}{\emph{Phys. Rev. D} {\bfseries 112}
  (2025) 103520} [\href{https://arxiv.org/abs/2507.01848}{{\ttfamily
  2507.01848}}].

\bibitem{Kibris:2026cqq}
C.~K{\i}br{\i}s, W.~Elbers, {\"O}.~Akarsu and E.~Di~Valentino, \emph{{Negative
  neutrino mass or negative dark energy?}},
  \href{https://arxiv.org/abs/2605.21456}{{\ttfamily 2605.21456}}.

\bibitem{Yang:2026yaq}
W.~Yang, E.~Di~Valentino, E.V.~Linder, S.~Zhang and S.~Pan, \emph{{When
  one-parameter dark energy makes neutrinos physical again}},
  \href{https://doi.org/10.1103/41tc-5ffp}{\emph{Phys. Rev. D} {\bfseries 114}
  (2026) 063515} [\href{https://arxiv.org/abs/2603.15422}{{\ttfamily
  2603.15422}}].

\bibitem{Li:2026mbh}
T.-N.~Li, W.~Giar{\`e}, G.-H.~Du, E.~Di~Valentino, L.A.~Anchordoqui, S.-J.~Wang
  et~al., \emph{{A Positive Turn: Coupled Quintessence and Cosmological
  Neutrino Masses}},  \href{https://arxiv.org/abs/2611.14584}{{\ttfamily
  2611.14584}}.

\bibitem{Beacom:2004yd}
J.F.~Beacom, N.F.~Bell and S.~Dodelson, \emph{{Neutrinoless universe}},
  \href{https://doi.org/10.1103/PhysRevLett.93.121302}{\emph{Phys. Rev. Lett.}
  {\bfseries 93} (2004) 121302}
  [\href{https://arxiv.org/abs/astro-ph/0404585}{{\ttfamily
  astro-ph/0404585}}].

\bibitem{FrancoAbellan:2026ori}
G.~Franco~Abell{\'a}n, \emph{{Neutrino decays as a natural explanation of the
  neutrino mass tension}}, \href{https://doi.org/10.1103/lwdv-qrcc}{\emph{Phys.
  Rev. D} {\bfseries 113} (2026) 123527}
  [\href{https://arxiv.org/abs/2601.04312}{{\ttfamily 2601.04312}}].

\bibitem{Hannestad:2026hed}
S.~Hannestad and T.~Tram, \emph{{Neutrino decay in cosmology: full solution and
  constraints}},  \href{https://arxiv.org/abs/2612.22228}{{\ttfamily
  2612.22228}}.

\bibitem{Figueroa:2026jah}
S.J.~Figueroa, A.C.~Sobotka and A.L.~Erickcek, \emph{{Less isn't more:
  Cosmological bounds on the neutrino masses are robust to changes in the
  neutrino abundance}},  \href{https://arxiv.org/abs/2609.15970}{{\ttfamily
  2609.15970}}.

\bibitem{Cuoco:2005qr}
A.~Cuoco, J.~Lesgourgues, G.~Mangano and S.~Pastor, \emph{{Do observations
  prove that cosmological neutrinos are thermally distributed?}},
  \href{https://doi.org/10.1103/PhysRevD.71.123501}{\emph{Phys. Rev. D}
  {\bfseries 71} (2005) 123501}
  [\href{https://arxiv.org/abs/astro-ph/0502465}{{\ttfamily
  astro-ph/0502465}}].

\bibitem{Oldengott:2019lke}
I.M.~Oldengott, G.~Barenboim, S.~Kahlen, J.~Salvado and D.J.~Schwarz,
  \emph{{How to relax the cosmological neutrino mass bound}},
  \href{https://doi.org/10.1088/1475-7516/2019/04/049}{\emph{JCAP} {\bfseries
  04} (2019) 049} [\href{https://arxiv.org/abs/1901.04352}{{\ttfamily
  1901.04352}}].

\bibitem{GAMBITCosmologyWorkgroup:2020htv}
{\scshape GAMBIT Cosmology Workgroup} collaboration, \emph{{CosmoBit: A GAMBIT
  module for computing cosmological observables and likelihoods}},
  \href{https://doi.org/10.1088/1475-7516/2021/02/022}{\emph{JCAP} {\bfseries
  02} (2021) 022} [\href{https://arxiv.org/abs/2009.03286}{{\ttfamily
  2009.03286}}].

\bibitem{Alvey:2021sji}
J.~Alvey, M.~Escudero and N.~Sabti, \emph{{What can CMB observations tell us
  about the neutrino distribution function?}},
  \href{https://doi.org/10.1088/1475-7516/2022/02/037}{\emph{JCAP} {\bfseries
  02} (2022) 037} [\href{https://arxiv.org/abs/2111.12726}{{\ttfamily
  2111.12726}}].

\bibitem{DePorzio:2020wcz}
N.~DePorzio, W.L.~Xu, J.B.~Mu{\~n}oz and C.~Dvorkin, \emph{{Finding eV-scale
  light relics with cosmological observables}},
  \href{https://doi.org/10.1103/PhysRevD.103.023504}{\emph{Phys. Rev. D}
  {\bfseries 103} (2021) 023504}
  [\href{https://arxiv.org/abs/2006.09380}{{\ttfamily 2006.09380}}].

\bibitem{Xu:2021rwg}
W.L.~Xu, J.B.~Mu{\~n}oz and C.~Dvorkin, \emph{{Cosmological constraints on
  light but massive relics}},
  \href{https://doi.org/10.1103/PhysRevD.105.095029}{\emph{Phys. Rev. D}
  {\bfseries 105} (2022) 095029}
  [\href{https://arxiv.org/abs/2107.09664}{{\ttfamily 2107.09664}}].

\bibitem{Caloni:2022uya}
L.~Caloni, M.~Gerbino, M.~Lattanzi and L.~Visinelli, \emph{{Novel cosmological
  bounds on thermally-produced axion-like particles}},
  \href{https://doi.org/10.1088/1475-7516/2022/09/021}{\emph{JCAP} {\bfseries
  09} (2022) 021} [\href{https://arxiv.org/abs/2205.01637}{{\ttfamily
  2205.01637}}].

\bibitem{DEramo:2024jhn}
F.~D'Eramo and A.~Lenoci, \emph{{Back to the phase space: Thermal axion dark
  radiation via couplings to standard model fermions}},
  \href{https://doi.org/10.1103/PhysRevD.110.116028}{\emph{Phys. Rev. D}
  {\bfseries 110} (2024) 116028}
  [\href{https://arxiv.org/abs/2410.21253}{{\ttfamily 2410.21253}}].

\bibitem{Barbieri:2026ewj}
N.~Barbieri, L.~Caloni, M.~Gerbino, M.~Lattanzi and L.~Visinelli, \emph{{Beyond
  thermal approximations: precise cosmological bounds on axion-like
  particles}}, \href{https://doi.org/10.1088/1475-7516/2026/07/099}{\emph{JCAP}
  {\bfseries 07} (2026) 099}
  [\href{https://arxiv.org/abs/2602.11100}{{\ttfamily 2602.11100}}].

\bibitem{Impavido:2026baf}
R.~Impavido, N.~Barbieri, L.~Caloni, M.~Lattanzi and L.~Visinelli,
  \emph{{Cosmological Bounds on Free-Streaming Axion-like Particles from Cosmic
  Strings}},  \href{https://arxiv.org/abs/2611.37611}{{\ttfamily 2611.37611}}.

\bibitem{deSalas:2015glj}
P.F.~de~Salas, M.~Lattanzi, G.~Mangano, G.~Miele, S.~Pastor and O.~Pisanti,
  \emph{{Bounds on very low reheating scenarios after Planck}},
  \href{https://doi.org/10.1103/PhysRevD.92.123534}{\emph{Phys. Rev. D}
  {\bfseries 92} (2015) 123534}
  [\href{https://arxiv.org/abs/1511.00672}{{\ttfamily 1511.00672}}].

\bibitem{Hasegawa:2020ctq}
T.~Hasegawa, N.~Hiroshima, K.~Kohri, R.S.L.~Hansen, T.~Tram and S.~Hannestad,
  \emph{{MeV-scale reheating temperature and cosmological production of light
  sterile neutrinos}},
  \href{https://doi.org/10.1088/1475-7516/2020/08/015}{\emph{JCAP} {\bfseries
  08} (2020) 015} [\href{https://arxiv.org/abs/2003.13302}{{\ttfamily
  2003.13302}}].

\bibitem{Barbieri:2025moq}
N.~Barbieri, T.~Brinckmann, S.~Gariazzo, M.~Lattanzi, S.~Pastor and O.~Pisanti,
  \emph{{Current Constraints on Cosmological Scenarios with Very Low Reheating
  Temperatures}}, \href{https://doi.org/10.1103/j5rj-dz1k}{\emph{Phys. Rev.
  Lett.} {\bfseries 135} (2025) 181003}
  [\href{https://arxiv.org/abs/2501.01369}{{\ttfamily 2501.01369}}].

\bibitem{Farzan:2015pca}
Y.~Farzan and S.~Hannestad, \emph{{Neutrinos secretly converting to lighter
  particles to please both KATRIN and the cosmos}},
  \href{https://doi.org/10.1088/1475-7516/2016/02/058}{\emph{JCAP} {\bfseries
  02} (2016) 058} [\href{https://arxiv.org/abs/1510.02201}{{\ttfamily
  1510.02201}}].

\bibitem{Escudero:2022gez}
M.~Escudero, T.~Schwetz and J.~Terol-Calvo, \emph{{A seesaw model for large
  neutrino masses in concordance with cosmology}},
  \href{https://doi.org/10.1007/JHEP02(2023)142}{\emph{JHEP} {\bfseries 02}
  (2023) 142} [\href{https://arxiv.org/abs/2211.01729}{{\ttfamily
  2211.01729}}].

\bibitem{Benso:2024qrg}
C.~Benso, T.~Schwetz and D.~Vatsyayan, \emph{{Large neutrino mass in cosmology
  and keV sterile neutrino dark matter from a dark sector}},
  \href{https://doi.org/10.1088/1475-7516/2025/04/054}{\emph{JCAP} {\bfseries
  04} (2025) 054} [\href{https://arxiv.org/abs/2410.23926}{{\ttfamily
  2410.23926}}].

\bibitem{Lesgourgues:2011re}
J.~Lesgourgues, \emph{{The Cosmic Linear Anisotropy Solving System (CLASS) I:
  Overview}},  \href{https://arxiv.org/abs/1104.2932}{{\ttfamily 1104.2932}}.

\bibitem{Blas:2011rf}
D.~Blas, J.~Lesgourgues and T.~Tram, \emph{{The Cosmic Linear Anisotropy
  Solving System (CLASS) II: Approximation schemes}},
  \href{https://doi.org/10.1088/1475-7516/2011/07/034}{\emph{JCAP} {\bfseries
  07} (2011) 034} [\href{https://arxiv.org/abs/1104.2933}{{\ttfamily
  1104.2933}}].

\bibitem{Lesgourgues:2011rh}
J.~Lesgourgues and T.~Tram, \emph{{The Cosmic Linear Anisotropy Solving System
  (CLASS) IV: efficient implementation of non-cold relics}},
  \href{https://doi.org/10.1088/1475-7516/2011/09/032}{\emph{JCAP} {\bfseries
  09} (2011) 032} [\href{https://arxiv.org/abs/1104.2935}{{\ttfamily
  1104.2935}}].

\bibitem{Planck:2019nip}
{\scshape Planck} collaboration, \emph{{Planck 2018 results. V. CMB power
  spectra and likelihoods}},
  \href{https://doi.org/10.1051/0004-6361/201936386}{\emph{Astron. Astrophys.}
  {\bfseries 641} (2020) A5}
  [\href{https://arxiv.org/abs/1907.12875}{{\ttfamily 1907.12875}}].

\bibitem{Delouis:2019bub}
J.M.~Delouis, L.~Pagano, S.~Mottet, J.L.~Puget and L.~Vibert, \emph{{SRoll2: an
  improved mapmaking approach to reduce large-scale systematic effects in the
  Planck High Frequency Instrument legacy maps}},
  \href{https://doi.org/10.1051/0004-6361/201834882}{\emph{Astron. Astrophys.}
  {\bfseries 629} (2019) A38}
  [\href{https://arxiv.org/abs/1901.11386}{{\ttfamily 1901.11386}}].

\bibitem{Pagano:2019tci}
L.~Pagano, J.M.~Delouis, S.~Mottet, J.L.~Puget and L.~Vibert,
  \emph{{Reionization optical depth determination from Planck HFI data with ten
  percent accuracy}},
  \href{https://doi.org/10.1051/0004-6361/201936630}{\emph{Astron. Astrophys.}
  {\bfseries 635} (2020) A99}
  [\href{https://arxiv.org/abs/1908.09856}{{\ttfamily 1908.09856}}].

\bibitem{AtacamaCosmologyTelescope:2025blo}
{\scshape Atacama Cosmology Telescope} collaboration, \emph{{The Atacama
  Cosmology Telescope: DR6 power spectra, likelihoods and
  {\ensuremath{\Lambda}}CDM parameters}},
  \href{https://doi.org/10.1088/1475-7516/2025/11/062}{\emph{JCAP} {\bfseries
  11} (2025) 062} [\href{https://arxiv.org/abs/2503.14452}{{\ttfamily
  2503.14452}}].

\bibitem{Balkenhol:2024sbv}
L.~Balkenhol, C.~Trendafilova, K.~Benabed and S.~Galli, \emph{{candl: cosmic
  microwave background analysis with a differentiable likelihood}},
  \href{https://doi.org/10.1051/0004-6361/202449432}{\emph{Astron. Astrophys.}
  {\bfseries 686} (2024) A10}
  [\href{https://arxiv.org/abs/2401.13433}{{\ttfamily 2401.13433}}].

\bibitem{Carron:2022eyg}
J.~Carron, M.~Mirmelstein and A.~Lewis, \emph{{CMB lensing from Planck
  PR4~maps}}, \href{https://doi.org/10.1088/1475-7516/2022/09/039}{\emph{JCAP}
  {\bfseries 09} (2022) 039}
  [\href{https://arxiv.org/abs/2206.07773}{{\ttfamily 2206.07773}}].

\bibitem{ACT:2023kun}
{\scshape ACT} collaboration, \emph{{The Atacama Cosmology Telescope: DR6
  Gravitational Lensing Map and Cosmological Parameters}},
  \href{https://doi.org/10.3847/1538-4357/acff5f}{\emph{Astrophys. J.}
  {\bfseries 962} (2024) 113}
  [\href{https://arxiv.org/abs/2304.05203}{{\ttfamily 2304.05203}}].

\bibitem{ACT:2023dou}
{\scshape ACT} collaboration, \emph{{The Atacama Cosmology Telescope: A
  Measurement of the DR6 CMB Lensing Power Spectrum and Its Implications for
  Structure Growth}},
  \href{https://doi.org/10.3847/1538-4357/acfe06}{\emph{Astrophys. J.}
  {\bfseries 962} (2024) 112}
  [\href{https://arxiv.org/abs/2304.05202}{{\ttfamily 2304.05202}}].

\bibitem{ACT:2023ubw}
{\scshape ACT} collaboration, \emph{{The Atacama Cosmology Telescope:
  Mitigating the Impact of Extragalactic Foregrounds for the DR6 Cosmic
  Microwave Background Lensing Analysis}},
  \href{https://doi.org/10.3847/1538-4357/ad2610}{\emph{Astrophys. J.}
  {\bfseries 966} (2024) 138}
  [\href{https://arxiv.org/abs/2304.05196}{{\ttfamily 2304.05196}}].

\bibitem{Scolnic:2021amr}
D.~Scolnic et~al., \emph{{The Pantheon+ Analysis: The Full Data Set and
  Light-curve Release}},
  \href{https://doi.org/10.3847/1538-4357/ac8b7a}{\emph{Astrophys. J.}
  {\bfseries 938} (2022) 113}
  [\href{https://arxiv.org/abs/2112.03863}{{\ttfamily 2112.03863}}].

\bibitem{Brout:2022vxf}
D.~Brout et~al., \emph{{The Pantheon+ Analysis: Cosmological Constraints}},
  \href{https://doi.org/10.3847/1538-4357/ac8e04}{\emph{Astrophys. J.}
  {\bfseries 938} (2022) 110}
  [\href{https://arxiv.org/abs/2202.04077}{{\ttfamily 2202.04077}}].

\bibitem{Riess:2021jrx}
A.G.~Riess et~al., \emph{{A Comprehensive Measurement of the Local Value of the
  Hubble Constant with 1 km/s/Mpc Uncertainty from the Hubble Space Telescope
  and the SH0ES Team}},
  \href{https://doi.org/10.3847/2041-8213/ac5c5b}{\emph{Astrophys. J. Lett.}
  {\bfseries 934} (2022) L7}
  [\href{https://arxiv.org/abs/2112.04510}{{\ttfamily 2112.04510}}].

\bibitem{DiValentino:2021izs}
E.~Di~Valentino, O.~Mena, S.~Pan, L.~Visinelli, W.~Yang, A.~Melchiorri et~al.,
  \emph{{In the realm of the Hubble tension{\textemdash}a review of
  solutions}}, \href{https://doi.org/10.1088/1361-6382/ac086d}{\emph{Class.
  Quant. Grav.} {\bfseries 38} (2021) 153001}
  [\href{https://arxiv.org/abs/2103.01183}{{\ttfamily 2103.01183}}].

\bibitem{Abdalla:2022yfr}
E.~Abdalla et~al., \emph{{Cosmology intertwined: A review of the particle
  physics, astrophysics, and cosmology associated with the cosmological
  tensions and anomalies}},
  \href{https://doi.org/10.1016/j.jheap.2022.04.002}{\emph{JHEAp} {\bfseries
  34} (2022) 49} [\href{https://arxiv.org/abs/2203.06142}{{\ttfamily
  2203.06142}}].

\bibitem{Kamionkowski:2022pkx}
M.~Kamionkowski and A.G.~Riess, \emph{{The Hubble Tension and Early Dark
  Energy}},
  \href{https://doi.org/10.1146/annurev-nucl-111422-024107}{\emph{Ann. Rev.
  Nucl. Part. Sci.} {\bfseries 73} (2023) 153}
  [\href{https://arxiv.org/abs/2211.04492}{{\ttfamily 2211.04492}}].

\bibitem{Verde:2023lmm}
L.~Verde, N.~Sch{\"o}neberg and H.~Gil-Mar{\'\i}n, \emph{{A Tale of Many H0}},
  \href{https://doi.org/10.1146/annurev-astro-052622-033813}{\emph{Ann. Rev.
  Astron. Astrophys.} {\bfseries 62} (2024) 287}
  [\href{https://arxiv.org/abs/2311.13305}{{\ttfamily 2311.13305}}].

\bibitem{DiValentino:2024yew}
E.~Di~Valentino and D.~Brout, eds., \emph{{The Hubble Constant Tension}},
  Springer Series in Astrophysics and Cosmology, Springer (2024),
  \href{https://doi.org/10.1007/978-981-99-0177-7}{10.1007/978-981-99-0177-7}.

\bibitem{CosmoVerseNetwork:2025alb}
{\scshape CosmoVerse Network} collaboration, \emph{{The CosmoVerse White Paper:
  Addressing observational tensions in cosmology with systematics and
  fundamental physics}},
  \href{https://doi.org/10.1016/j.dark.2025.101965}{\emph{Phys. Dark Univ.}
  {\bfseries 49} (2025) 101965}
  [\href{https://arxiv.org/abs/2504.01669}{{\ttfamily 2504.01669}}].

\bibitem{H0DN:2025lyy}
{\scshape H0DN} collaboration, \emph{{The Local Distance Network: A community
  consensus report on the measurement of the Hubble constant at
  {\ensuremath{\sim}}1{\%} precision}},
  \href{https://doi.org/10.1051/0004-6361/202557993}{\emph{Astron. Astrophys.}
  {\bfseries 708} (2026) A166}
  [\href{https://arxiv.org/abs/2510.23823}{{\ttfamily 2510.23823}}].

\bibitem{Planck:2013pxb}
{\scshape Planck} collaboration, \emph{{Planck 2013 results. XVI. Cosmological
  parameters}},
  \href{https://doi.org/10.1051/0004-6361/201321591}{\emph{Astron. Astrophys.}
  {\bfseries 571} (2014) A16}
  [\href{https://arxiv.org/abs/1303.5076}{{\ttfamily 1303.5076}}].

\bibitem{Planck:2015fie}
{\scshape Planck} collaboration, \emph{{Planck 2015 results. XIII. Cosmological
  parameters}},
  \href{https://doi.org/10.1051/0004-6361/201525830}{\emph{Astron. Astrophys.}
  {\bfseries 594} (2016) A13}
  [\href{https://arxiv.org/abs/1502.01589}{{\ttfamily 1502.01589}}].

\bibitem{Torrado:2020dgo}
J.~Torrado and A.~Lewis, \emph{{Cobaya: Code for Bayesian Analysis of
  hierarchical physical models}},
  \href{https://doi.org/10.1088/1475-7516/2021/05/057}{\emph{JCAP} {\bfseries
  05} (2021) 057} [\href{https://arxiv.org/abs/2005.05290}{{\ttfamily
  2005.05290}}].

\bibitem{Gelman:1992zz}
A.~Gelman and D.B.~Rubin, \emph{{Inference from Iterative Simulation Using
  Multiple Sequences}},
  \href{https://doi.org/10.1214/ss/1177011136}{\emph{Statist. Sci.} {\bfseries
  7} (1992) 457}.

\bibitem{Lewis:2019xzd}
A.~Lewis, \emph{{GetDist: a Python package for analysing Monte Carlo samples}},
  \href{https://doi.org/10.1088/1475-7516/2025/08/025}{\emph{JCAP} {\bfseries
  08} (2025) 025} [\href{https://arxiv.org/abs/1910.13970}{{\ttfamily
  1910.13970}}].

\end{thebibliography}\endgroup
%++++++++++++++++++++++++++++++++
\end{document}